%% file: 0-main.tex
\documentclass{ieeeaccess}

\input{00-packages}
\input{000-macros}

\renewcommand{\cblue}{}

\renewcommand{\calgblue}{}
\renewcommand{\cfloatblue}{}
\newcommand{\preprintnotice}{%
  \normalfont\sffamily\fontsize{8.5}{10}\selectfont\color{black}%
  This work has been submitted to the IEEE for possible publication. Copyright may be transferred without notice, after which this version may no longer be accessible.}
\renewcommand{\headerlogo}{%
  \makebox[0pt][l]{\raisebox{-36pt}[0pt][0pt]{%
    \parbox{\textwidth}{\raggedright\preprintnotice}}}%
  \makebox[\dimexpr\textwidth-2pt\relax][r]{\textsf{\small AUTHOR PREPRINT}}}
\renewcommand{\headerlogoall}{\textsf{\small PREPRINT}}
\begin{document}

\history{}
\doi{}

\title{Resource-Efficient Distributed Quantum Computing
with Adaptive Encoding, Re-mapping, and Risk-Aware Allocation}

\author{\uppercase{Beig Rajibul Hasan,
Ranjani Sundaram, and Himanshu Gupta}}

\address{Stony Brook University,
Stony Brook, NY, USA
(email: bhasan@cs.stonybrook.edu;
rasundaram@cs.stonybrook.edu;
hgupta@cs.stonybrook.edu)}

\corresp{Corresponding author: Beig Rajibul Hasan
(email: bhasan@cs.stonybrook.edu;
ORCID: \href{https://orcid.org/0009-0007-9352-5509}
{0009-0007-9352-5509}).}

\tfootnote{This work was supported in part by the
National Science Foundation under Award FET-2106447
and Award CNS-2504621.}

\markboth
{Hasan \headeretal: Resource-Efficient Distributed Quantum Computing}
{Hasan \headeretal: Resource-Efficient Distributed Quantum Computing}

\begin{abstract}
{\cblue
Distributing quantum circuits across heterogeneous
processors offers a path toward scaling fault-tolerant
quantum computing.}
However, managing physical qubit overhead while satisfying
strict logical error targets remains a critical bottleneck.
We introduce
the \textbf{Error-Aware Distributed Quantum Computing
} problem, a unified framework for minimizing the
physical footprint of distributed circuits under global
error and per-processor capacity constraints.
\cblue
An \textit{aggregation model} frames single-qubit
allocation as a structured
\textbf{Generalized Assignment Problem}.
Within this model, we establish optimality in several
hardware-specific cases for an allocation algorithm
that prioritizes processors with lower physical
error rates.
\cblack
We also consider the generalized setting of
\textbf{multi-qubit block-encodings}, which introduce
\textit{sub-additive costs} and non-monotonic scaling
that break standard assignment frameworks, necessitating
a density-aware algorithm to exploit synergistic
resource efficiencies.
\cblue
For both single- and multi-qubit encoding, we develop
dynamic re-encoding and re-mapping across execution
windows, accounting for transition costs.
We evaluate our framework on synthetic circuits and
benchmarks for the quantum Fourier transform,
quantum phase estimation, and
Greenberger--Horne--Zeilinger state preparation
across heterogeneous network topologies.
Across benchmarks, mean reductions in time-averaged
physical-qubit occupancy are $20.2\%$ for single-qubit
encoding and $5.9\%$ for multi-qubit encoding, relative to corresponding
idle-aware static references.
The framework connects quantum error correction
with classical resource optimization.
\cblack
\end{abstract}


\maketitle

\input{1-Introduction}

\input{2-Background}
\input{3-Problem}

\input{4-Model}

\input{5-BPF}

\input{6-others}

\input{7-multiQubit}

\input{Dynamic_Extension}

\input{Dynamic_EA_DQC_revised}
\input{Dynamic_ERA_DQC_v3}
\input{8-Evaluation-mod}
\input{9-Conclusion}

\appendices
\input{Appendix-Evaluation}

\cblack
\section*{Acknowledgment}
\cblue
We used OpenAI Codex for editorial assistance,
code generation and debugging for the experiments
in Section~\ref{sec:eval} and
Appendices~\ref{app:experimental-details}--\ref{app:additional-experiments},
and drafting and checking mathematical arguments in
Section~\ref{sec:proofs} and Appendix~\ref{app:proofs}.
The authors retain responsibility for the final
methods, proofs, code, and reported results. \cblack

\patchcmd{\thebibliography}{\addcontentsline}{\phantomsection\addcontentsline}{}{}
\input{0-main.bbl}

\EOD
\end{document}

%% file: 00-packages.tex
\usepackage{amsmath,amssymb,amsfonts}
\usepackage{mathtools}
\usepackage{stmaryrd}

\usepackage{graphicx}
\usepackage{booktabs}
\usepackage{array}
\usepackage{multirow}

\usepackage{subcaption}

\DeclareCaptionFont{tqecaption}{\figcapfont}
\DeclareCaptionFont{tqelabel}{\figcapheadfont\color{accessblue}}
\DeclareCaptionFont{tqepanel}{%
  \normalfont\rmfamily\fontsize{8}{9.6}\selectfont}
\usepackage{algorithm}
\usepackage{algorithmic}

\newenvironment{proof}[1][Proof]
  {\begin{IEEEproof}[#1]}
  {\end{IEEEproof}}

\usepackage[shortlabels]{enumitem}
\usepackage{xspace}
\usepackage{textcomp}
\usepackage[normalem]{ulem}

\usepackage{cite}
\usepackage[hidelinks]{hyperref}

\providecommand{\Description}[2][]{}

\usepackage{etoolbox}
\makeatletter
\patchcmd{\@maketitle}
  {Digital Object Identifier\space\@doi}
  {}{}{}

\newcommand{\TQEclearSampleVolume}[1]{%
  \patchcmd{#1}{VOLUME\ \thevol, 2016}{}{}{}%
  \patchcmd{#1}{VOLUME\ \thevol, 2016}{}{}{}%
}
\TQEclearSampleVolume{\ps@titlepage}
\TQEclearSampleVolume{\ps@headings}
\makeatother
\renewcommand{\thetable}{\Roman{table}}
\patchcmd{\subsection}{\uppercase}{\MakeUppercase}{}{}

\patchcmd{\bodyfont}
  {\fontseries{n}}{\fontseries{m}}{}{}
\patchcmd{\referencefont}
  {\fontseries{n}}{\fontseries{m}}{}{}
\patchcmd{\appendices}
  {\def\thesectiondis{APPENDIX \Alph{section}}.}
  {\def\thesectiondis{APPENDIX \Alph{section}}}
  {}{}

%% file: 000-macros.tex
\newcommand{\calgblue}{%
  \captionsetup{
    labelfont+={color=blue},
    textfont+={color=blue}
  }\cblue}

\newcommand{\eat}[1]{}

\newcommand{\cblue}{\color{blue}}
\newcommand{\cblack}{\color{black}}

\newcommand{\para}[1]{\smallskip \noindent {\bf #1}}
\newcommand{\softpara}[1]{%
  \smallskip\noindent{\normalfont\itshape #1}}

\newcommand{\showOutline}{s}
\newcommand{\hide}[1]{}

\definecolor{darkgreen}{rgb}{0,0.5,0}
\definecolor{darkblue}{rgb}{0,0,0.5}

\newcommand{\outline}[2]{\if#1\showOutline {\color{darkgreen}#2} \fi}
\newcommand{\detailedoutline}[2]{\if#1\showOutline {\color{darkblue}#2} \fi}

\newcommand{\todo}[2]{\if#1\showOutline {#2} \fi}

\newcommand{\purp}[1]{} %

\def\blackbox{\hfill {\vrule height6pt width6pt depth0pt}}
\newcommand{\vsplem}{\vspace{0.025in}}

\newcounter{packednmbr}

\newcommand{\EP}{EPR\xspace}

\newcommand{\EPs}{EPRs\xspace}

\newcommand{\per}{\mbox{$\zeta$}}

\newcommand{\dqc}{{\tt DQC}\xspace}

\newcommand{\eadqc}{{\tt EA-DQC}\xspace}
\newcommand{\eradqc}{{\tt ERA-DQC}\xspace}

\newcommand{\cheapFull}{{\tt Best Processor First}\xspace}
\newcommand{\cheap}{{\tt BPF}\xspace}
\newcommand{\bcfFull}{{\tt Best Combination First}\xspace}
\newcommand{\bcf}{{\tt BCF}\xspace}
\newcommand{\dpf}{{\tt DPF}\xspace}
\newcommand{\dpfFull}{{\tt Densest Processor First}\xspace}

\newcommand{\multiFull}{{\tt Best Set-Combination First}\xspace}
\newcommand{\multi}{{\tt BCF-Set}\xspace}

\newtheorem{defin}{Definition}

\newtheorem{lem}{Lemma}
\newtheorem{thm}{Theorem}
\newtheorem{obv}{Observation}

\newenvironment{lem-wo-prf}{\begin{lem} \nopagebreak}{{\hfill$\blackbox$} \end{lem}}
\newenvironment{lem-w-prf}{\begin{lem} \nopagebreak}{\end{lem}}
\newenvironment{thm-w-prf}{\begin{thm} \nopagebreak}{\end{thm}}
\newenvironment{thm-wo-prf}{\begin{thm} \nopagebreak}{\end{thm}}
\newenvironment{prf}{\begin{proof}}{\end{proof}}
\newtheorem{repeatedthm}{Theorem}
\newtheorem{repeatedlem}{Lemma}

\newenvironment{restatedthm}[1]
  {\renewcommand{\therepeatedthm}{\ref{#1}}%
   \begin{repeatedthm}[restated]\nopagebreak}
  {\end{repeatedthm}}

\newenvironment{restatedlem}[1]
  {\renewcommand{\therepeatedlem}{\ref{#1}}%
   \begin{repeatedlem}[restated]\nopagebreak}
  {\end{repeatedlem}}
\newcommand{\cfloatblue}{%
  \color{blue}%
  \captionsetup{
    labelfont+={color=blue},
    textfont+={color=blue}
  }%
}

%% file: 1-Introduction.tex
\section{Introduction}
\label{sec:intro}

\PARstart{Q}{uantum} computing promises to solve specialized computational problems that are fundamentally intractable for classical systems. However, realizing this potential requires executing circuits with millions of high-fidelity logical operations. A significant hurdle remains: current physical error rates are several orders of magnitude too high for reliable computation, necessitating Quantum Error Correction (QEC). While QEC can suppress physical error to a tolerable logical error rate, it imposes a massive resource burden—a single logical qubit may require thousands of physical qubits to achieve the necessary reliability. Distributed Quantum Computing (DQC), which links multiple quantum processors (QPUs) into a unified network, provides a modular and scalable approach to achieving the required number of physical qubits.
The primary bottleneck to achieving practical DQC is the simultaneous management of physical-qubit overhead and the aggregate circuit error rate. These metrics dictate the economic and practical feasibility of any quantum architecture: the physical qubit count drives the massive hardware and cooling costs, while the total circuit error determines whether the output of a computation can be trusted. 

Realizing error-aware DQC requires navigating a fundamental resource-error trade-off: higher error suppression demands more physical qubits, while minimizing resource usage risks exceeding the error threshold required for a successful computation. This challenge is compounded in distributed environments, where executing remote gates (operations spanning multiple QPUs) necessitates high-fidelity entanglement pairs (\EPs) generated over noisy, lossy channels. 
In this work, we address this trade-off by introducing a framework that treats
the target circuit error as a strict constraint rather than a secondary metric.
The optimization objective is then to minimize the total physical qubit
overhead across the network required to satisfy this error budget. We present a formal definition of the 
Error-Aware Distributed Quantum Computing (\eadqc)
problem and develop a suite of algorithms designed to minimize
resource overhead in heterogeneous quantum networks while strictly adhering
to error-budget constraints.

\cblue
The static \eadqc\ formulation fixes processor
assignments and protection levels throughout
execution. As qubit activity and interaction patterns
change, this may leave qubits overprotected or
placements poorly matched to later gates.
We therefore develop dynamic variants of \eadqc\
and Error- and Risk-Aware Distributed Quantum
Computing (\eradqc) that adapt encoding and placement
across execution windows.
In \eradqc, multiple logical qubits share a code
block, so allocation must also account for
block-collapse risk. Its dynamic variant preserves
block membership.
\cblack

\para{Prior Work.} Existing research in DQC has largely focused on algorithmic efficiency and communication minimization. Previous objectives have centered on reducing the number of required \EPs~\cite{dqc-gen, sundaram2023distributing, g2021efficient, Andres-MartinezH:19, Daei2020OptimizedQC} or minimizing total circuit execution time~\cite{Caleffi, dqc-tqc, sundaram2025qcnc}. \cblue These studies primarily optimize communication and timing,
leaving the joint selection of processor assignments and
encoding distances outside their main objectives. \cblack
Complementary efforts have focused on error-correction methods for DQC, proposing schemes such as hierarchical surface codes~\cite{Li2016} or distributed QEC architectures to mitigate noise~\cite{Shahram25}.
\cblue
Our formulation complements these architectures by jointly
selecting processor assignments and encoding distances
for a given circuit. \cblack

\para{Our Contributions.}
In this paper, we formally define and address the challenge of error-aware
distribution of quantum circuits over heterogeneous networks, focusing on
minimizing the total physical qubit footprint while satisfying the prescribed
error, risk, and processor-capacity constraints. Our specific contributions
include:

\begin{enumerate}
    \item \emph{Formal Problem Characterization:}
    We present a generalized formulation of the \eadqc\ problem. Our framework
    is intentionally agnostic to specific hardware noise models and QEC code
    families, ensuring its applicability across a wide range of emerging
    fault-tolerant protocols and hardware modalities.

    \item \emph{Aggregation Model as a Design Driver:}
    We propose a streamlined circuit-error estimation model based on the
    \textit{aggregation} of local qubit budgets. This model serves as the
    theoretical foundation for our optimization techniques, enabling us to
    bridge the gap between gate-level physics and combinatorial resource
    allocation.

    \item \emph{Algorithms and Optimality Proofs:}
    We develop a suite of combinatorial heuristics---Best
Processor First (\cheap), Densest Processor First (\dpf),
and Best Combination First (\bcf)---that leverage hardware
noise hierarchies to optimize qubit placement.
    \cblue
    Under the stated analytical assumptions, we prove that
    \cheap\ yields an optimal solution for two-processor networks
    and for the variant with minimal capacity extensions.
    We additionally establish an interchange property
under balanced processor capacities that supports
the processor ordering used by \cheap.
    \cblack
    \item \emph{Multi-Qubit Synergistic Encodings:}
    We extend our framework to accommodate the complex regime of multi-qubit
    block-encodings, which introduce sub-additive physical costs and non-monotonic
    scaling that extend beyond standard linear assignment models, necessitating
    our density-aware Best Set-Combination First (\multi)
algorithm to exploit synergistic efficiencies.
    \cblue
    We further introduce a size-aware block-collapse model and show that its local
    constraints are sufficient for the static circuit-wide risk budget.
    \item \emph{Dynamic Re-encoding and Re-mapping:}
We develop dynamic allocation methods for both variants,
accounting for gate, idle, and transition exposure.
The framework retains the lowest-occupancy feasible
schedule found without exceeding the total steady
provisioning of the idle-aware static reference.
    \cblack
    \item \emph{Comprehensive Evaluation:}
    We evaluate our algorithms on synthetic circuits and benchmarks
for the quantum Fourier transform (QFT), quantum phase
estimation (QPE), and Greenberger--Horne--Zeilinger (GHZ)
state preparation across heterogeneous network topologies.
    \cblue
    We quantify occupancy savings relative to idle-aware
static references and attribute them to re-encoding
and re-mapping.
We also compare against certified joint static optima
on small single-qubit instances and assess finite
capacity, sensitivity to risk and transition models,
optimization cost, and variability across network draws.
    \cblack
\end{enumerate}

%% file: 2-Background.tex
\section{Background}
\label{sec:back}

\para{Basics of Quantum Computing.} The basic unit of information in quantum computing is called a \emph{qubit}, which, unlike a classical bit, can exist in a superposition of states, $|0\rangle$ and $|1\rangle$. In general, a qubit is represented as a state vector $|\psi\rangle = \alpha|0\rangle + \beta|1\rangle$ within a two-dimensional complex Hilbert space, $\mathbb{C}^2$, satisfying $|\alpha|^2 + |\beta|^2 = 1$. \emph{Measurement} (in the computational basis) is an operation on a qubit that collapses its state to either $|0\rangle$ or $|1\rangle$ with probabilities $|\alpha|^2$ and $|\beta|^2$, respectively. Similar to Boolean gates in classical computing, quantum \emph{gates} are unitary operations applied to qubits to change their state. In general, a quantum computation can be represented as a sequence of gates and measurements over a set of qubits. When multiple qubits interact, they can become \emph{entangled}, meaning their measurement outcomes exhibit correlations that cannot be explained by treating the qubits independently. 
In particular, the maximally entangled \emph{EPR} (also known as a \emph{Bell pair}) is represented by $\frac{1}{\sqrt{2}} (|00\rangle + |11\rangle)$ and is widely used as a resource in quantum communication.

\para{Quantum Network and Communication.} We model a quantum network (QN) as a connected graph where nodes represent quantum processors and edges represent communication links. Each processor $P_i$ is characterized by a physical qubit capacity $c_i$ and a set of native physical (gate) error rates (PERs) $\{\zeta_{i, g}\}$. Quantum communication between remote processors $P_i$ and $P_j$ relies on the generation of high-fidelity EPR pairs. 
An \EP over a pair of ``remote'' nodes $A$ and $B$ is created by first generating \EPs over network {\em links} along a path connecting $A$ and $B$, followed by a sequence of entanglement swapping operations.
The stochastic nature of entanglement swapping and the noise inherent in optical links mean that \EP generation incurs latency and results in finite \emph{\EP fidelity}. This fidelity directly impacts the error rate of any remote operation that consumes the \EP.

\para{Quantum Error Correction (QEC) and Resource Overhead.} QEC is essential for suppressing physical noise to levels required for fault-tolerant computation. By encoding one {\em logical qubit} into a \emph{logical block} of {\em physical qubits} using a QEC code (e.g., Surface or LDPC codes), we can exponentially reduce the logical error rate. 
The protection level is quantified by the code distance ($d$); a larger $d$ provides higher resilience but requires significantly more physical qubits ($s_q \propto d^2$ for surface codes). In this work, we assume logical qubits may utilize different protection levels (distances) to balance the trade-off between their physical footprint and their contribution to the total circuit error rate.

\para{Executing Gates over Encoded Qubits.} The distribution of a circuit involves mapping logical qubits to processors, encoding them using an appropriate QEC code family and protection level (code distance $d$), and executing the circuit gates fault-tolerantly. The specific method of gate execution over these encoded qubits determines the resulting error contribution:
\begin{itemize}
    \item \emph{Unary Gates:} Often implemented transversally (physically applied to each qubit in a block), these are generally the lowest-error operations. The logical error rate is primarily determined by the code distance and the processor's native physical (gate) error rate.
    \item \emph{Local Binary Gates:} These gates are between two qubits on the same processor. Whether implemented transversally or via gate teleportation/lattice surgery, the error rate depends on the physical gate fidelities of the host processor and the code distances of both operand qubits.
    \item \emph{Remote Binary Gates:} Executed between logical qubits on different processors, these operations require consuming a distributed \EP~\cite{tqe-22, ghaderibaneh2023generation, fan2025optimized} via gate teleportation. The net error of a remote gate is significantly higher than a local one, as it aggregates errors from: (i) entanglement generation and link fidelity, (ii) local operations at both nodes, and (iii) classical communication (feedforward) latency.
\end{itemize}

\para{Defining the Net Circuit Error Rate.} The cumulative error rate of a distributed quantum circuit is an aggregate of the logical errors of all constituent operations. Crucially, this error is a function of: 
(i) the {\em qubit-to-processor mapping}, which determines which binary gates become high-error remote operations; 
(ii) the {\em processor characteristics}, which define local gate noise; and 
(iii) the {\em chosen code distances}, which determine the degree of error suppression for each qubit at the cost of physical usage. 
The \eadqc\ problem, addressed in this paper, seeks to optimize these parameters to meet a total error budget $\epsilon$ with minimal total physical qubits $\sum s_q$.                                                                                                                                                                                                                                                                                                                                                                                                                                                                                                                                                                                                                                                                                                       

%% file: 3-Problem.tex
\section{Problem Formulation and Related Work}
\label{sec:problem}

In this section, we establish the necessary terminology
and mathematical framework before formally defining
the \eadqc\ problem.

\para{Quantum Circuits and Qubit-Allocation Function.} We model an abstract quantum circuit $\mathcal{C}$ defined over a set of qubits $\mathcal{Q}=\{q_1, q_2, \dots\}$ as a sequence of gates $\langle g_1, g_2, \dots \rangle$, where each gate $g_t$ is either unary or binary. Executing  $\mathcal{C}$ across a quantum network requires two key determinations: (i) a qubit allocation function $\eta:\mathcal{Q}\rightarrow\{P_1,\ldots,P_k\}$ that maps each logical qubit to a specific processor, and (ii) a choice of encoding for each logical qubit that defines its physical logical block. Both the allocation function and the selected encodings must satisfy the constraint that the total physical qubit count at any individual processor does not exceed its physical capacity.

\begin{figure}[t]
\centering
\includegraphics[width=0.48\textwidth]{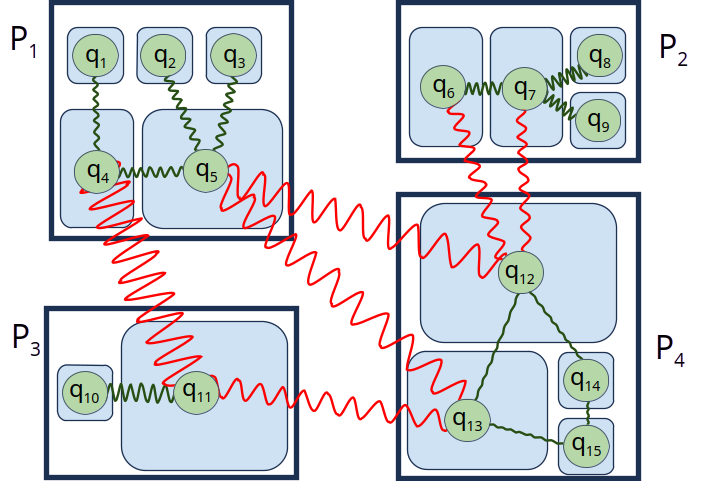}
\caption{An illustration of the \eadqc\ problem as a qubit allocation task with heterogeneous physical costs and global error constraints. Logical qubits (green circles) are mapped to processors (black rectangles). The physical footprint (blue blocks) of each qubit represents the resource overhead (code distance) required to protect it against noise from local gates (green lines) and higher-error remote gates (red lines); larger wavy-line amplitudes denote increased physical error rates. The network-wide protection levels must ``orchestrate'' to keep the \textit{aggregate} circuit error within the given budget while minimizing the total physical footprint. Source:~\cite{eadqc_icdcs}.}
\label{fig:eadqc}
\Description{Four processors contain 15 logical qubits.
Each qubit occupies a separate encoding region whose
size represents its physical footprint. These regions
vary substantially in size. Gate connections occur
both within processors and between processors,
illustrating how placement and protection requirements
jointly determine resource use.}
\end{figure}

\para{Error-Aware DQC (\eadqc) Problem Formulation.} Given a quantum circuit $\mathcal{C}$, a quantum network $\mathcal{N}$, and an error budget $\epsilon$, the goal of the \eadqc problem is to: 
\begin{enumerate}
    \item distribute the qubits of $\mathcal{C}$ across $\mathcal{N}$ by determining the qubit allocation function, and 
    \item determine the encoding (QEC code family and protection level) for each circuit qubit.
\end{enumerate} 
The objective is to minimize the total number of physical qubits across the network while ensuring that: (i) the cumulative circuit error rate does not exceed $\epsilon$, and (ii) the physical qubit count on each processor remains within its specific capacity. See Fig.~\ref{fig:eadqc}

\cblue
More formally, let $s_q$ denote the physical
footprint of qubit $q$ under its selected encoding.
The assignment $\eta$ and the selected encodings
must satisfy the circuit error budget $\epsilon$
and the capacity constraints
\begin{equation}
\sum_{q:\eta(q)=P_i}s_q \le c_i
\qquad\text{for every }P_i\in\mathcal{N}.
\end{equation}
\cblack
This formulation is intentionally general, remaining agnostic to specific error models and QEC implementations.

\para{Performance Metrics and Optimization Challenges.}
The primary metrics for distributed quantum circuits
are execution time, physical qubit overhead, and
circuit error. In this work, we assume
\cblue a common QEC-cycle duration across processors.
Total execution time can still depend on qubit
placement and code distances.
\cblack
Our optimization objective is to minimize the
total physical footprint while strictly adhering
to a logical-error target and per-processor capacity
limits. This focus is motivated by the fact that
minimizing circuit error alone can lead to extreme
resource inefficiency for marginal gains in accuracy.
Notably, minimizing the physical footprint
can reduce the number of remote gates, as
these gates typically require higher protection
(and thus more physical qubits) to mitigate their
higher error rates.

\cblue The \eadqc\ problem is NP-hard under the surface-code
footprint and gate-error model with finite processor
capacities. Appendix~\ref{app:ea-hardness} establishes
this result through a polynomial-time reduction from
an NP-hard restriction of the Generalized Assignment
Problem (GAP). \cblack
In a standard GAP, fixed assignment costs are given; however, in \eadqc, the physical costs (assignment costs in GAP) are not natively well-defined for individual qubits. Instead, they are highly interdependent: the error budget and physical footprint of a single qubit depend on the global distribution and the requirements of remote gates. \cblue
Consequently, evaluating the circuit error and total
footprint requires both the processor assignments
and the selected encodings.
\cblack 
Our overall strategy is to leverage a simplified error model to drive algorithm design and performance guarantees, and subsequently extend these algorithms to arbitrary noise profiles and the synergistic complexities of multi-qubit block-encodings that further reduce physical overhead.

A complete specification of the \eadqc\ problem thus necessitates a well-defined model for estimating circuit error as a function of the distribution and encoding parameters, which we discuss in the following section.

\begin{figure}[t]
\centering
\includegraphics[width=\linewidth]{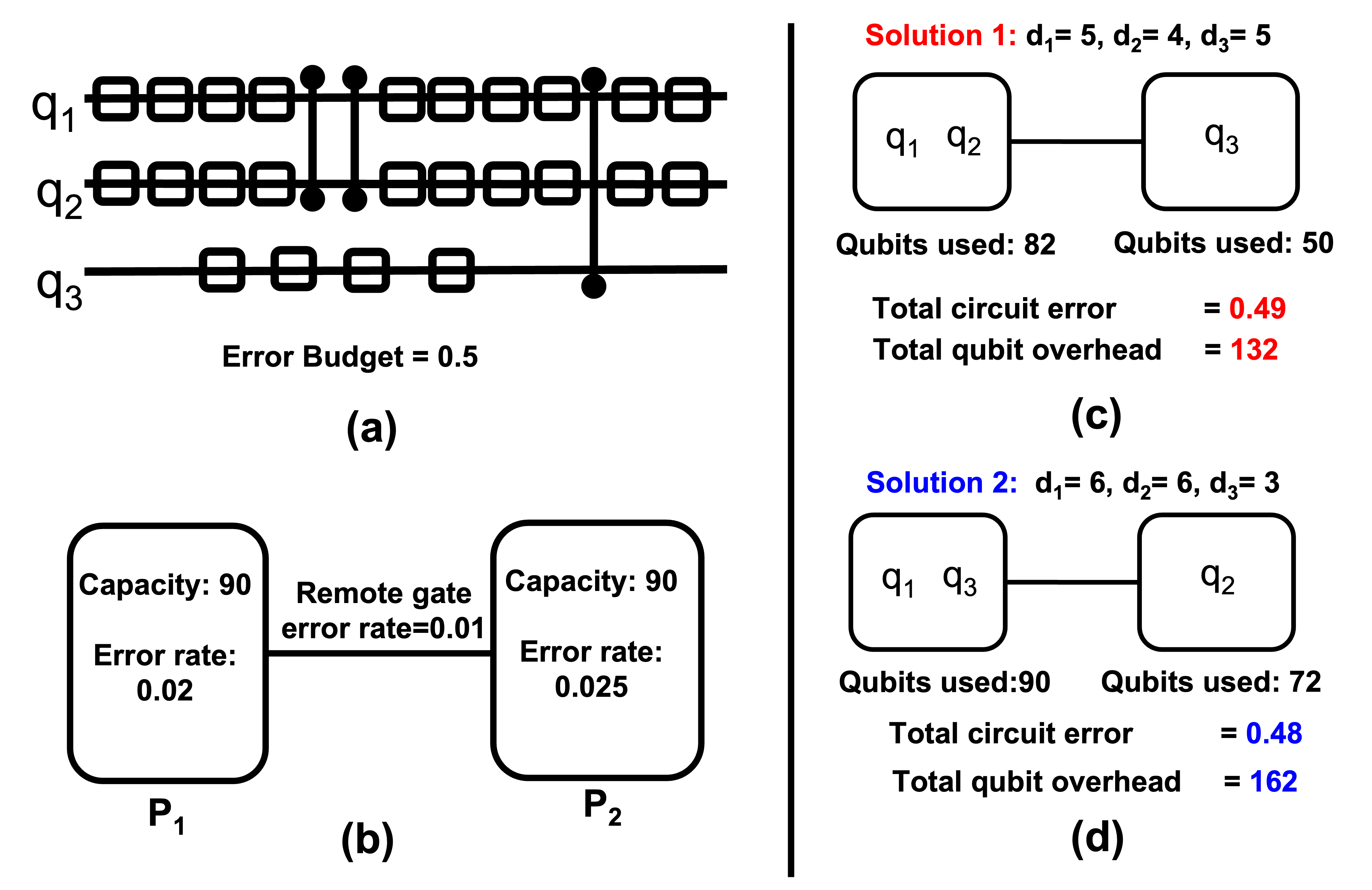}
\caption{\eadqc Problem Example~1. {\bf (a)} A quantum circuit with error budget $\epsilon = 0.5$, (b) A quantum network with two connected processors, (c) and (d) present two solutions to the problem instance. Source:~\cite{eadqc_icdcs}.}
\label{fig:EA_DQCExample}
\Description{A three-qubit circuit is allocated to two
processors, each with capacity 90 physical qubits.
The first allocation places q1 and q2 on P1 and q3 on P2,
using distances 5, 4, and 5 and a total footprint of 132.
The second places q1 and q3 on P1 and q2 on P2,
using distances 6, 6, and 3 and a total footprint of 162.
The displayed circuit-error estimates are 0.49 and 0.48,
respectively, against an error budget of 0.5.}
\end{figure}

\para{Example.} Fig.~\ref{fig:EA_DQCExample} shows an instance and solution of the \eadqc problem. We are given a quantum circuit with an error budget of $0.5$ and a quantum network comprising two processors, $P_1$ and $P_2$, each with a capacity of 90. Additionally, local gates in $P_1$ and $P_2$ incur error rates of 0.02 and 0.025, respectively, and remote
gates executed across the processors incur an error rate of $0.01$.  
Fig.~\ref{fig:EA_DQCExample}(c) and (d) present two solutions.
The first solution assigns $q_1$ and $q_2$ to $P_1$, and $q_3$ to $P_2$, with code distances ($d_i$ values) of $5$, $4$, and $5$ to $q_1, q_2$, $q_3$ respectively.
The second solution assigns $q_1$ and $q_3$ to
$P_1$, and $q_2$ to $P_2$, with code distances
$(d_1,d_2,d_3)=(6,6,3)$. We observe that although the second allocation yields lower total error, it also incurs a significantly higher physical cost (i.e., the number of physical qubits used). (We approximate the number of physical qubits corresponding to code distance of $d$ as $2d^2$, consistent with surface code scaling for $d$.)

\subsection{Related Work}
\label{sec:related}

\para{Distribution of Quantum Circuits (DQC).} The \dqc\ problem involves mapping a quantum circuit onto a distributed network to optimize a specific performance objective. Existing literature broadly falls into two categories based on the optimization target. The first category~\cite{Andres-MartinezH:19, sundaram2023distributing, dqc-gen, g2021efficient,Daei2020OptimizedQC, Nikahd_2021, MaoProbability} focuses on minimizing communication overhead, typically by reducing the weighted number of \EPs required for remote gate execution. The second category~\cite{Caleffi, Ferrari-etal-2021, dqc-tqc, sundaram2025qcnc} prioritizes minimizing the total circuit execution time (makespan) by accounting for entanglement generation latency and operation scheduling. 
\cblue
Our formulation additionally treats encoding distance as
an allocation variable and minimizes physical-qubit
footprint subject to a circuit error budget. \cblack

\para{Error Correction in Distributed Architectures.} Achieving fault tolerance in a network requires hardware-aware error correction strategies. Recent research has introduced specialized protocols for this environment; for instance, recent work on distributed QEC~\cite{Shahram25} investigates the use of physical qubits from multiple QPUs to form a single logical qubit, enabling processors with limited individual capacity to participate in error correction. Other architectural approaches, such as hierarchical surface codes~\cite{Li2016}, propose connecting small, modular quantum processing units (QPUs) into a larger unified system to achieve scalability.
\cblue
These studies address QEC architecture and protocol design;
our focus is circuit allocation with selectable encoding distances. \cblack

\para{Quantum Resource Allocation and Assignment Problems.} From a combinatorial perspective, the mapping of logical qubits to a heterogeneous network of capacity-constrained processors shares similarities with GAP~\cite{gap1, gap2}. As discussed before, while traditional GAP research focuses on static costs and linear constraints, the \eadqc\ domain introduces unique challenges: assignment costs are derived from gate-level noise models, \cblue global error targets couple encoding decisions across qubits, \cblack and the multi-qubit setting moves the optimization beyond standard linear or quadratic assignment models into the realm of sub-additive, density-driven clustering. Prior work in quantum \textit{routing and mapping}~\cite{Siraichi, Cowtan2019} has primarily focused on minimizing SWAP gate overhead in monolithic chips; our work shifts this focus to the physical resource overhead of error-corrected computation and communication in distributed topologies.

\cblue
\para{Optimization in Quantum Compilers.}
Recent compilers incorporate optimization to reduce
execution and resource costs.
AdaptDQC~\cite{xiang2025adaptdqc} combines circuit
partitioning, performance estimation, and mapping
optimization for distributed execution.
For surface-code architectures,
DASCOT~\cite{molavi2025dascot} optimizes qubit mapping
and gate routing using circuit dependencies, while
Sharma and Murali~\cite{sharma2026spacetime} optimize
qubit layouts and movements to reduce ancillary and
routing resources.
Our framework addresses the joint selection of code
distances and processor assignments across execution
windows
to reduce physical-qubit occupancy under the applicable
error, risk, and capacity constraints.

\para{Preliminary Conference Version.}
A preliminary version of this work appeared in the IEEE International Conference on Distributed Computing Systems (ICDCS)~\cite{eadqc_icdcs}. That paper formulated the static \eadqc\ and \eradqc\ problems and developed their corresponding allocation methods. The present journal article extends that foundation by reformulating the multi-qubit risk model using size-aware collapse thresholds and establishing a circuit-wide risk guarantee. It also develops window-based dynamic variants that adapt protection and placement during execution. The evaluation is expanded accordingly to examine these dynamic mechanisms.
\cblack

%% file: 4-Model.tex
\section{Modeling Circuit Error and Physical Resource Usage}
\label{sec:modeling}

The \eadqc\ problem formulation assumes the existence of an error-estimation function defined as follows:
\begin{itemize}
    \item Given a qubit allocation function $\eta$ and the specific encoding of each logical qubit, the function $E(\eta, \text{enc})$ returns the estimated \emph{circuit error rate} incurred during execution.
\end{itemize}
This function can also be utilized in reverse to determine the specific qubit encodings required to satisfy a target error threshold. In this work, we leverage the simplified model described below to drive algorithm design, then extend these solutions to more general error models; we subsequently discuss the general model.

\para{Aggregation Model for Error and Usage Estimation.} 
The \emph{Aggregation Model} provides a streamlined estimation by approximating the total circuit error rate as the sum of individual logical qubit error rates. We estimate the error rate of a single logical qubit as the sum of the error rates of all gates applied to it, with two key simplifying assumptions: 
(i) to avoid double-counting, we attribute one-half of a binary gate's error rate to each of its participating qubits; and (ii) we initially treat all binary gates as local gates to eliminate the circular dependency between a qubit's error rate and its network-wide allocation. 

Formally, the estimated error rate $E(\mathcal{C})$ of a circuit $\mathcal{C}$ is:
\begin{equation}
\label{eq:error_static}
E(\mathcal{C}) = \sum_{q \in \mathcal{Q}} \left( \sum_{g \in U(q)} E(g) + \frac{1}{2} \sum_{g \in B(q)} E(g) \right)
\end{equation}
where $\mathcal{Q}$ is the set of qubits in $\mathcal{C}$, $U(q)$ is the set of unary gates on qubit $q$, and $B(q)$ is the set of binary gates involving $q$. This model relies on the assumption that gate failure probabilities are sufficiently low and independent, such that the probability of simultaneous multi-gate failures is negligible.

Under this model, for a given qubit-processor pair $(q,P_i)$, we determine the optimal encoding and the resulting physical resource usage through the following process:
\begin{enumerate}
    \item \emph{Error Budget Distribution:} The total circuit error budget $\epsilon$ is partitioned across all logical qubits. This allocation can be non-uniform, allowing more sensitive qubits a larger share of the budget.
    
    \item \emph{Determining Encoding:} For a qubit $q$, with an assigned budget $\epsilon_q$, being mapped to processor $P_i$, we identify the optimal encoding (minimizing physical usage) that ensures $q$'s error rate remains below $\epsilon_q$. This is informed by the specific noise characteristics of processor $P_i$, and achieved as discussed in the next paragraph.
    
    \item \emph{Allocation and Refinement:}
These parameters inform the global qubit allocation
algorithm. Any remaining error budget violations
at the circuit or qubit level are
\cblue addressed \cblack
via a post-processing step that selectively
increases the protection levels for the affected
qubits.
\end{enumerate}

\softpara{Determining Encoding from Qubit Error Budgets.} 
We consider two strategies for mapping a qubit's error budget to a physical encoding:
\begin{enumerate}
    \item \emph{Holistic Code Selection (No-Split):} For a given qubit $q$, we identify the QEC code family and protection level (distance $d$) that satisfy the total qubit error budget $\epsilon_q$ with the minimum physical footprint. \cblue
The qubit's error contribution is evaluated using
the corresponding term in \eqref{eq:error_static},
including the half-weight assigned to binary gates.
Gate errors follow the chosen code model
(e.g., \eqref{eqn:surface} for surface codes).
\cblack
    \item \emph{Gate-Level Budget Partitioning (Split):} In this method, the qubit's budget $\epsilon_q$ is distributed among its constituent gates. Assuming binary gates are local, the budget is partitioned proportionally based on the native gate error rates of the processor. The required protection level for the qubit is then determined by the gate that requires the greatest distance to remain within its sub-budget.
\end{enumerate}

\cblue
\softpara{Split Strategy and Generalized Assignment Problem.}
Under fixed per-qubit error budgets and the local-gate
approximation, the \textit{Split} allocation subproblem
can be formulated as a structured instance of GAP.
Each qubit is a task whose assignment to a processor
has a fixed physical cost, which contributes
both to the objective and to processor-capacity usage.
This formulation motivates our assignment heuristics;
the hardness reduction for static \eadqc\ with
remote-gate errors is established separately in
Appendix~\ref{app:ea-hardness}.
Our primary heuristic, \cheap~(\S\ref{sec:bpf}),
exploits domain-specific hardware rankings by
prioritizing processors according to their native
physical error rates.
\cblack

\para{General Model for Circuit Error Estimation.}
In a general setting, the net circuit error rate
\cblue $E(\eta,\text{enc})$ \cblack
is a complex function of:
(i) the qubit mapping \cblue $\eta(\cdot)$, \cblack
which dictates the ratio of local to remote
(teleported) gates;
(ii) the chosen QEC code and protection-level
for each logical qubit; and
(iii) the heterogeneous error parameters of the
processors and network links.
Our high-level approach to solving the \eadqc\
problem within this general model follows a
two-step procedure:
\begin{enumerate}
    \item First, we solve the problem instance using
    \cblue allocation heuristics derived from \cblack
    the \emph{Aggregation Model}
    \cblue with costs updated for local and remote
    gate errors \cblack
    to establish a baseline solution.

    \item Second, we apply a comprehensive circuit
    error estimation function to the baseline solution.
    If the resulting error exceeds the
    \cblue budget \cblack $\epsilon$, we perform a
    post-processing refinement
    (see Section~\ref{sec:gen}) to
    \cblue address \cblack the violation while
    \cblue limiting \cblack the additional
    physical-qubit overhead.
\end{enumerate}

%% file: 5-BPF.tex
\section{Best Processor First (BPF) Algorithm}
\label{sec:bpf}

In this section, we describe our main proposed algorithm, referred to as \cheapFull (\cheap), and show its performance guarantees in several special cases.

\para{The \cheap\ Algorithm.} 
The fundamental intuition behind the \cheapFull\ (\cheap) algorithm is that a logical qubit $q$, given a fixed error budget $\epsilon_q$, will incur the minimum physical qubit overhead when mapped to the processor with the lowest native physical error rate (PER). Building on this, \cheap\ adopts a greedy strategy by populating processors in increasing order of their PERs. 

To maximize resource efficiency, the algorithm seeks to utilize each processor's physical capacity as fully as possible. Consequently, \cheap\ iteratively employs a
{\cblue\emph{0--1 knapsack}} dynamic programming
approach~{\cblue\cite{Kellerer2004SubsetSum}}
to optimally fill the current processor's capacity
$c_i$ before moving to the next. Conceptually, this mirrors the process of allocating high-reliability memory blocks in classical computing before utilizing noisier regions.
\begin{algorithm}[htbp]
\caption{\cheap Algorithm}
\begin{algorithmic}[1]
\STATE \textbf{Input:} Circuit $(\mathcal{Q}, \mathcal{G})$, Network $\mathcal{N}$, Error Budget $\epsilon_{total}$
\STATE \textbf{Output:} Qubit allocation $\eta$, Code distances $\{d_q\}$
\STATE Sort processors $\mathcal{N}=\{P_1 \dots P_k\}$ in increasing order of their (binary gate)\textsuperscript{\ref{fn:split_strategy}} PERs, i.e., $\zeta_1 \leq \zeta_2 \leq \dots \leq \zeta_k$
\STATE Let $U$ be the set of unassigned qubits, initially equal to the set of all circuit qubits.
\FOR{$j = 1$ to $k$}
    \STATE Let $S \subseteq U$ be a subset of qubits that maximizes the number of physical qubits used in $j$, while satisfying $P_j$'s capacity constraints.\footnotemark
    \STATE For all $q \in S$, set $\eta(q) = P_j$.
    \STATE $U \gets U \setminus S$
\ENDFOR
\RETURN Qubit allocation function $\eta,$ Encodings $\{d_q\}$
\end{algorithmic}
\end{algorithm}
\footnotetext{This can be solved optimally
{\cblue for integer costs}
using the pseudo-polynomial dynamic programming algorithm
for the {\cblue 0--1 knapsack} problem.}

\subsection{Provable Optimality in Special Cases}
\label{sec:proofs}

Under the \emph{Aggregation Model}, the physical resource cost of a logical qubit can be evaluated independently of others by distributing binary gate errors equally among operands. In this context, \cblue under the analytical assumptions below, \cblack we demonstrate that \cheap\ is {\bf \textit{optimal}} (minimizes total physical qubits) in the following scenarios:
\begin{itemize}
    \item \emph{Two-Processor Networks:} When the network $\mathcal{N}$ consists of exactly two processors.
    \item \emph{Minimal Capacity Extension:} When capacities can be minimally extended to accommodate the physical footprint of a single qubit (while also granting the same extensions to the optimal).
\end{itemize}

\cblue In addition, under \emph{balanced capacities},
which are inversely proportional to the processors'
deflation rates, we establish an interchange property
supporting the processor ordering used by \cheap. \cblack

To establish these results, we first prove a fundamental lemma regarding the scalability of physical costs across different processors. We assume that the 
qubit encodings are determined via the \emph{Split} method (see Section~\ref{sec:modeling}).

\begin{lem-w-prf}
\label{lem:deflation}
Let $m_{ir}$ denote the physical cost of mapping qubit $q_i$ (with a given error budget $\epsilon_i$) to processor $P_r$. 
\cblue Under the leading-order approximation $(d+1)/2 \approx d/2$
in \eqref{eqn:surface},\footnote{The approximation replaces
$C(\per_r/\tau)^{(d+1)/2}$ by
$C(\per_r/\tau)^{d/2}$. Since $\per_r<\tau$, the latter is a
conservative surrogate at any fixed $d$. The corresponding continuous
distance differs from that obtained from \eqref{eqn:surface} by exactly
one, so the relative discrepancy vanishes as $d$ grows. We also treat
the code distance as a continuous variable in this analytical result,
i.e., we omit distance quantization.}
\cblack for any two circuit qubits $q_i, q_j$ and any two processors $P_r, P_s$, the ratio of their physical costs is invariant of the qubit identity:
\begin{equation}
\frac{m_{ir}}{m_{is}} = \frac{m_{jr}}{m_{js}}.
\end{equation}
\end{lem-w-prf}
\begin{prf}
\cblue 
The proof follows from the adopted surface-code
scaling model under the stated analytical assumptions.
\cblack
\begin{enumerate}
    \item Using the \emph{Split} method, the qubit error budget
    $\epsilon_i$ is partitioned into fixed gate-level budgets
    $b_i$ (binary) and $u_i$ (unary), which are independent
    of the target processor.

    \item 
    \cblue
        For the surface-code scaling model adopted
    here, the logical gate error is approximated by
    \cblack
    \begin{equation}
    E_L \approx C \cdot (\per_r/\tau)^{(d+1)/2},
    \label{eqn:surface}
    \end{equation}
    where $\per_r$ is the native PER of processor $P_r$,
    $d$ is the code distance, and $\tau$ is an error threshold
    specific to a code family. \cblue Under the Lemma's assumption, \cblack 
    solving for the required distance $d_{ir}$ to satisfy
    (binary)\footnote{\label{fn:split_strategy}
    We assume the error budget partitioning for $q_i$ is structured
    such that the binary gate budget $b_i$ dictates the required code
    distance and consequently, the physical cost of $q_i$ over any
    processor; thus, \cblue \cheap\cblack uses binary PERs to determine
    the processor order.}
    budget $b_i$ of a qubit $q_i$, we find
    \[
    d_{ir} =
    2\frac{\log(b_i/C)}{\log(\per_r/\tau)}.
    \]

    \item \cblue Since the physical cost scales as $m_{ir}=\kappa d_{ir}^2$
    (for the surface-code model used here, $\kappa=2$),
    \begin{equation}
m_{ir}
=
\underbrace{4\kappa\log^2(b_i/C)}_{f(q_i)}
\underbrace{\frac{1}{\log^2(\per_r/\tau)}}_{g(P_r)}.
\end{equation}
    Thus $m_{ir}=f(q_i)g(P_r)$, and hence
    \[
        \frac{m_{ir}}{m_{is}}
        =
        \frac{g(P_r)}{g(P_s)},
    \]
    which is independent of $q_i$. \cblack
\end{enumerate}
\end{prf}

\para{Special Case 1: Two-Processor Networks.} We demonstrate that the \cheap\ algorithm is optimal for a network consisting of two processors, $P_1$ and $P_2$, where $P_1$ denotes the higher-efficiency (lower-error) processor.

\begin{thm-w-prf}
\label{thm:two_processor}
Given a circuit $(\mathcal{Q},\mathcal{G})$ and a
two-processor network $\mathcal{N}=\{P_1,P_2\}$,
the \cheap\ algorithm returns a qubit allocation
$\eta$ that minimizes the total physical qubit count
\cblue whenever a feasible allocation exists. \cblack
\end{thm-w-prf}
\cblue 
\begin{prf} 
By Lemma~\ref{lem:deflation}, there exists a constant $x\ge 1$
such that $m_{q2}=x m_{q1}$ for every qubit $q\in\mathcal{Q}$.
Let $c_r(S)=\sum_{q\in S}m_{qr}$ denote the physical cost of
a set $S$ on processor $P_r$, and let $A=c_1(\mathcal{Q})$.

Assigning a subset $S$ to $P_1$ and the remaining qubits to
$P_2$ gives total cost
\[
C(S)
= c_1(S)+x\bigl(A-c_1(S)\bigr)
= xA-(x-1)c_1(S).
\]
Since $x\ge 1$, this cost is non-increasing in $c_1(S)$.
BPF selects a subset $G_1$ maximizing $c_1(G_1)$ subject
to $P_1$'s capacity, and thus minimizes this expression.

It remains to show that the remaining qubits fit on $P_2$.
Suppose a feasible allocation $(O_1,O_2)$ exists.
Since $O_1$ fits on $P_1$, \cheap's maximum-load choice satisfies
$c_1(G_1)\ge c_1(O_1)$. Consequently,
\[
\begin{aligned}
c_2(\mathcal{Q}\setminus G_1)
&= x\bigl(A-c_1(G_1)\bigr)\\
&\le x\bigl(A-c_1(O_1)\bigr)\\
&= c_2(O_2)\le c_2.
\end{aligned}
\]
Thus, \cheap's allocation is feasible whenever a feasible allocation
exists, and it minimizes the total physical cost.
\end{prf}
\cblack

\cblack
\para{Special Case 2: Minimal Capacity Overflows.}
We now consider a scenario where we possess the flexibility
to exceed the physical capacity
\cblue
of a processor by at most the physical cost of one
logical qubit.
\cblack
In this setting, \cheap's Knapsack-based selection is replaced
by a simple greedy strategy
\cblue
that visits $P_1,\ldots,P_{k}$ in order and fills each
processor $P_i$
\cblack
arbitrarily until it utilizes at least its given capacity
$c_i$ or all qubits have been assigned.
\cblue
\cblack
Below, we prove that this modified \cheap\ algorithm
is optimal,
\cblue
provided  the optimal
solution receives the same capacities.
\cblack

\begin{thm-w-prf}
\label{thm:capacity_overflow}
Consider the \eadqc\ problem where processor capacities may be extended minimally \cblue(in particular, with at most the physical cost of some logical qubit). \cblack Given an input circuit $(\mathcal{Q},\mathcal{G})$ and a network $\mathcal{N}=\{P_1, \dots, P_k\}$, the modified \cheap\ algorithm yields a total physical qubit count equal to that of an optimal solution, granted the same capacity extensions. 
\end{thm-w-prf}

\begin{prf}
\cblack
\cblue We first assume that (i) $P_k$ has sufficient capacity to
accommodate all remaining qubits, and (ii) the modified
\cheap\ algorithm fills each processor $P_1,\ldots,P_{k-1}$
to at least its original capacity. We remove these temporary
assumptions at the end of the proof. \cblack

We compare the total cost of the assignment generated by the \cheap\ algorithm against a theoretical optimal assignment. For each qubit $q$, let $m_{qk}$ represent its physical cost when mapped to the least efficient (highest-error) processor $P_k$. For every other processor $P_i$, we define the \emph{deflation rate} $x_i$ as the ratio of physical costs between $P_k$ and $P_i$:
\begin{equation}
x_i = \frac{m_{qk}}{m_{qi}}.
\end{equation}
Note that $x_i \geq 1$ for all $i < k$, and by Lemma~\ref{lem:deflation}, $x_i$ is invariant of the qubit $q$.

Let $c'_1, c'_2, \dots, c'_{k-1}$ be the total physical qubits utilized in the first $k-1$ processors by the \cheap\ algorithm (where $c'_i \geq c_i$). The total physical cost of the \cheap\ solution is the sum of the costs on the efficient processors and the cost of the remaining qubits on $P_k$:
\begin{equation}
C_{\cheap} = \sum_{i=1}^{k-1} c'_i + \left( \sum_{q \in \mathcal{Q}} m_{qk} - \sum_{i=1}^{k-1} x_i c'_i \right).
\end{equation}

Now, consider an arbitrary optimal solution $O$ that utilizes $c''_i$ capacity on processor $P_i$, such that $c''_i \leq c'_i$ for $1 \leq i \leq k-1$. The total cost of $O$ is:
\begin{align*}
C_{opt} &= \sum_{i=1}^{k-1} c''_i + \left( \sum_{q \in \mathcal{Q}} m_{qk} - \sum_{i=1}^{k-1} x_i c''_i \right) \\
&= \sum_{q \in \mathcal{Q}} m_{qk} + \sum_{i=1}^{k-1} c''_i (1 - x_i).
\end{align*}
Since $x_i \geq 1$, the term $(1 - x_i)$ is non-positive. Because the \cheap\ algorithm fills the efficient processors \cblue at least as much as \cblack the optimal solution ($c'_i \geq c''_i$), it follows that:
\begin{equation}
\sum_{i=1}^{k-1} c''_i (1 - x_i) \geq \sum_{i=1}^{k-1} c'_i (1 - x_i).
\end{equation}
Therefore, $C_{opt} \geq C_{\cheap}$.
\cblue
Since $C_{opt}$ is the minimum feasible cost and
the \cheap\ allocation is feasible under the same
capacities, we also have $C_{opt}\le C_{\cheap}$.
Hence, the two costs are equal, and \cheap\ is optimal.
\cblack

\cblue
\para{Relaxing the Assumptions.}
We now remove the temporary assumptions. First, suppose that
\cheap\ assigns all qubits to processor $P_m$, where $m<k$.
Every earlier processor reaches at least its original capacity,
so its resulting capacity is $c_i'$ and $c_i''\le c_i'$ for
$i<m$. Any qubit assigned by the optimal solution to $P_m$
or a later processor costs at least $m_{qm}$. Since
$m_{qm}/m_{qi}=x_i/x_m$, the same cost comparison gives
\[
\begin{aligned}
C_{\mathrm{opt}}
&\ge \sum_{q\in\mathcal Q}m_{qm}
 + \sum_{i=1}^{m-1}c_i''
   \left(1-\frac{x_i}{x_m}\right)\\
&\ge \sum_{q\in\mathcal Q}m_{qm}
 + \sum_{i=1}^{m-1}c_i'
   \left(1-\frac{x_i}{x_m}\right)\\
&=C_{\cheap}.
\end{aligned}
\]
The second inequality follows from $x_i\ge x_m$ and
$c_i''\le c_i'$ for $i<m$. Since the \cheap\ allocation is
feasible under the resulting capacities, it is optimal.

Finally, $P_k$ need not be assumed to have sufficient capacity.
Let $\bar c_k$ denote its granted capacity, including any
extension. If the remaining qubits fit on $P_k$, the preceding
optimality argument applies. Otherwise, all earlier processors
have reached their resulting capacities $c_i'$, and the cost
of the remaining qubits on $P_k$ is
\[
R=\sum_{q\in\mathcal Q}m_{qk}
  -\sum_{i=1}^{k-1}x_i c_i' > \bar c_k.
\]
Any hypothetical feasible allocation under the same capacities,
with processor loads $c_i''$, must satisfy $c_i''\le c_i'$
for $i<k$. Its load on $P_k$ would therefore satisfy
\[
c_k''
=\sum_{q\in\mathcal Q}m_{qk}
 -\sum_{i=1}^{k-1}x_i c_i''
\ge R>\bar c_k,
\]
contradicting feasibility. Thus, if \cheap\ cannot complete
the allocation, no feasible allocation exists under those
same capacity extensions.
\end{prf}
\cblack

\cblue
\para{Special Case 3: Balanced Capacities.}
A particularly illustrative case occurs when processor capacities are
inversely proportional to their \emph{deflation rates}. Specifically, let
$x_i=m_{qk}/m_{qi}$ denote the deflation rate of processor $P_i$ relative
to the least efficient processor $P_k$, which is independent of $q$ by
Lemma~\ref{lem:deflation}, and suppose
\begin{equation}
    c_i=\frac{\alpha}{x_i}
\end{equation}
for some constant $\alpha>0$.
Thus, more error-efficient processors require fewer physical qubits per
logical workload but have proportionally smaller physical capacities.
Under this condition, all processors have the same capacity when measured
in a common, processor-independent cost scale. The following theorem shows
that this structure induces an interchange property: larger logical
workloads should be assigned to more efficient processors. This provides a
formal justification for the processor ordering used by BPF, although it
does not imply that BPF's sequential packing decisions are globally optimal.

\begin{thm-w-prf}
\label{thm:interchange}
Let processors be ordered such that
$x_1\ge x_2\ge\cdots\ge x_k$, and suppose
$c_i=\alpha/x_i$ for every processor $P_i$.
For any feasible allocation, let $S_i$ denote the set of qubits assigned
to $P_i$, and define its normalized workload as
\begin{equation}
    w(S_i)=\sum_{q\in S_i} m_{qk}.
\end{equation}
For any two processors $P_i$ and $P_j$ with $x_i>x_j$, if
$w(S_i)<w(S_j)$, then interchanging $S_i$ and $S_j$ preserves feasibility
and strictly decreases the total physical cost.
Consequently, every optimal allocation satisfies
\begin{equation}
    x_i>x_j \quad\Longrightarrow\quad
    w(S_i)\ge w(S_j).
\end{equation}
\end{thm-w-prf}

\cblue
The proof appears in Appendix~\ref{app:bpf-interchange}.
\cblack

\cblack

\subsection{Generalization Beyond the Aggregation Model}
\label{sec:gen}

The Aggregation Model treats remote binary gates as local, thereby providing a mathematical foundation for optimality. However, in distributed settings, the error contribution of a binary gate is a dynamic property dependent on the final mapping $\eta$. We now extend the \cheap\ algorithm to handle these interdependencies.

\para{Iterative Incorporation of Remote Gates.} 
To accurately estimate costs during allocation, \cheap\ utilizes a \emph{pessimistic initialization} strategy. We initially map all unallocated qubits to the least efficient processor $P_k$ (ignoring its capacity). When evaluating a candidate placement on $P_j$,
unassigned partners remain on $P_k$, and their
interactions with the candidate qubit are
therefore evaluated as remote.

As the algorithm iterates from $P_1$ to $P_{k-1}$, qubits are moved from the pessimistic pool in $P_k$ to the current processor $P_j$. This triggers a re-evaluation: gates between the newly assigned qubit and previously allocated qubits on $P_j$ are downgraded from remote to local. This "budget recovery" allows for a potential reduction in $d_q$ and physical footprint $s_q$. Consequently, we update the physical costs of all remaining qubits after each processor is filled (Algorithm~\ref{alg:remote}, Line 6). To finally resolve any remaining error budget or capacity violations, we employ a post-processing refinement step described in the next paragraph (also see Algorithm~\ref{alg:remote}).

\para{Arbitrary Error Models.} 
In the most general setting, the net circuit error $\mathcal{E}$ may be a non-linear function of the individual qubit parameters. In such a general setting, to resolve any remaining error-budget or capacity violations, we employ the following generalized post-processing step:

\softpara{Post-processing Step. (See Algorithm~\ref{alg:remote})}
\begin{itemize}
    \item Compute the net circuit error rate using the given circuit error model.
    \item If the circuit error rate is larger than the circuit error budget, then we calculate the sensitivity $\mathcal{S}_q = \Delta \mathcal{E} / \Delta s_q$ for each qubit, representing the reduction in circuit error per additional physical qubit. We greedily increase the distance of the most sensitive qubit until the budget is met.
    \item We repeat the above process until the total circuit error is below the circuit error budget, while also moving some qubits to the worst processor as needed. 
\end{itemize}

\begin{algorithm}[t]
\caption{Generalized \cheap\ Algorithm}
\label{alg:remote}
\begin{algorithmic}[1]
\STATE \textbf{Input:} Circuit $(\mathcal{Q}, \mathcal{G})$, Network $\mathcal{N}$, Error Budget $\epsilon_{total}$
\STATE \textbf{Output:} Qubit allocation $\eta$, Code distances $\{d_q\}$
\STATE Sort $\mathcal{N}=\{P_1 \dots P_k\}$ by weighted error rates $\zeta_1 \leq \zeta_2 \leq \dots \leq \zeta_k$
\STATE $\eta(q) \gets P_k, \forall q \in \mathcal{Q}$ \COMMENT{Pessimistic Initialization}
\FOR{$j = 1$ to $k-1$}
    \STATE Update $m_{qj}$, the physical cost of a qubit $q$ on processor $p_j$, for all $q \in U$ based on current $\eta$ and remote gate costs
    \STATE $S \gets \text{Knapsack}(U, c_j, \{m_{qj}\})$ 
    \STATE $\forall q \in S: \eta(q) \gets P_j, U \gets U \setminus S$
\ENDFOR
\STATE /*  Post Processing Step */
\WHILE{$\mathcal{E}(\eta, \{d_q\}) > \epsilon_{total}$}
    \STATE Find $q = \text{argmax}_{q'} (\Delta \mathcal{E} / \Delta s_{q'})$
    \STATE $d_q \gets d_q + 1$
    \IF{$s_q > \text{AvailableCapacity}(\eta(q))$}
        \STATE $\eta(q) \gets P_k$ \COMMENT{Migrate to overflow processor}
    \ENDIF
\ENDWHILE
\RETURN $\eta, \{d_q\}$
\end{algorithmic}
\end{algorithm}

%% file: 6-others.tex
\section{Best Combination First (BCF) and Densest Processor First (DPF) Algorithms}
\label{sec:others}

Here, we present two additional heuristics for \eadqc. 

\para{Best Combination First (BCF) Algorithm.} 
The \bcfFull\ (\bcf) algorithm provides an alternative greedy perspective that prioritizes \emph{mapping affinity} over hardware ordering. While \cheap\ is a processor-centric approach—filling the most reliable hardware first—\bcf\ is a qubit-centric strategy. 
In each iteration, it evaluates all pairs of unassigned
qubits and processors and selects the pair $(q^*,P_{i^*})$
with the smallest estimated physical cost $s_{q,i}$
that fits the processor's remaining capacity,
using current remote gate estimates.

This approach may be well-suited to heterogeneous networks and circuits in which logical qubits have significantly different gate compositions. In such cases, specific processors may be better optimized for certain gate types, creating a natural affinity for specific qubits within the circuit. This granular evaluation allows \bcf\ to exploit potential local optima that a sequential processor-filling strategy might overlook, particularly when remote gate overheads vary significantly across the network topology. We evaluate both algorithms to characterize the trade-off between the provable optimality of \cheap\ in restricted settings and the heuristic flexibility of \bcf\ in heterogeneous scenarios.

\begin{algorithm}[h]
\caption{\bcfFull (\bcf)}
\label{alg:bcf}
\begin{algorithmic}[1]
\STATE \textbf{Input:} Circuit $(\mathcal{Q}, \mathcal{G})$, Network $\mathcal{N}$, Error Budget $\epsilon_{total}$
\STATE \textbf{Output:} Qubit allocation $\eta$, Code distances $\{d_q\}$
\STATE $U \gets \mathcal{Q}$ \COMMENT{Set of unassigned logical qubits}
\STATE $RemCap_i \gets c_i$ for all $i \in \{1 \dots k\}$ \COMMENT{Track remaining processor capacity}
\WHILE{$U \neq \emptyset$}
    \STATE $\text{BestPair} \gets \text{null}$, $\text{MinCost} \gets \infty$
    \FOR{each $q \in U$}
        \FOR{each $P_i \in \mathcal{N}$}
            \STATE Estimate physical cost $s_{q,i}$ (incorporating current remote gate estimates)
            \IF{$s_{q,i} \leq RemCap_i$ \AND $s_{q,i} < \text{MinCost}$}
                \STATE $\text{MinCost} \gets s_{q,i}$
                \STATE $\text{BestPair} \gets (q, P_i)$
            \ENDIF
        \ENDFOR
    \ENDFOR
    \IF{$\text{BestPair}$ is null} 
        \STATE \textbf{break} \COMMENT{Exit if no valid mappings remain}
    \ENDIF
    \STATE $(q^*, P_i^*) \gets \text{BestPair}$
    \STATE $\eta(q^*) \gets P_i^*$
    \STATE $RemCap_{i^*} \gets RemCap_{i^*} - s_{q^*,i^*}$
    \STATE $U \gets U \setminus \{q^*\}$
    \STATE \COMMENT{Optional: Re-calculate costs for $U$ to reflect the new allocation of $q^*$}
\ENDWHILE
\STATE Do ``Post Processing Step'' from Algorithm~\ref{alg:remote}
\RETURN $\eta$, $\{d_q\}$
\end{algorithmic}
\end{algorithm}

\para{Densest Processor First (DPF) Algorithm.} 
The \dpfFull\ (\dpf) algorithm is inspired by the maximum density packing problem. Rather than ordering processors solely by their native PERs (\cheap) or evaluating individual qubit-to-processor affinities (\bcf), \dpf\ prioritizes hardware based on its \emph{hosting density}. We define density as the ratio of logical qubits assigned to a processor relative to the total physical capacity consumed by those qubits.

In each iteration, the algorithm performs a trial allocation for every available processor in the network. For each processor $P_i$, it solves a local Knapsack problem to determine the subset of unassigned qubits $S_i \subseteq U$ that can be hosted within its capacity $c_i$ while satisfying the error budget. The processor that yields the highest density—calculated as $|S_i|/c'_i$ (where $c'_i$ is the used capacity)—is selected and populated. This strategy is designed to exhaust the most resource-efficient hardware units first, ensuring that we maximize the "logical yield" of each physical node. \dpf is particularly effective in networks where a processor might have a slightly higher PER but a significantly larger capacity, allowing it to aggregate logical qubits more efficiently than a small, ultra-low-noise node.

\para{Performance Guarantees.} We note that the above \bcf and \dpf heuristics can perform arbitrarily badly for the simple case of two processors.

%% file: 7-multiQubit.tex
\section{Multi-Qubit Encodings and Risk-Aware Allocation}
\label{sec:multi}

While single-qubit error correction—where each logical qubit is isolated in its own code block—offers simplicity, it often suffers from low code rates (the ratio of logical to physical qubits). In contrast, \emph{multi-qubit encoding} maps a group of $k$ logical qubits into a unified block of $n$ physical qubits. This approach can significantly reduce the physical-to-logical overhead and, in some code families, enable faster intra-block gates. However, this increased resource efficiency introduces significant engineering risks:

\begin{itemize}
    
    \item 
    \emph{Catastrophic Failure Correlation}: Unlike single-qubit encodings,
    where an uncorrectable error affects a single unit, a multi-qubit block
    places $k$ logical qubits in a shared encoding unit, so correlated
    failures within one block can remove several logical qubits at once.
    \item \emph{Uniform Protection Inefficiency}: Multi-qubit blocks typically apply a global distance $d$ to all $k$ qubits. This results in over-protection (and thus wasted resources) if only a subset of qubits in the block requires a high level of protection.
\end{itemize}
We formulate a generalized version of the \eadqc\ problem, referred to as
\eradqc\ (Risk-aware \eadqc), to account for these trade-offs.

\cblue
\subsection{Problem Formulation}
\label{sec:multi-formulation}

In the \eradqc\ problem, in addition to the circuit-error
constraint, we also need to limit the risk of multiple logical-qubit
failures. To formulate the additional risk requirement, we
specify below what constitutes a logical-qubit failure and a
circuit-level collapse.

\para{Logical-Qubit and Circuit-Collapse Failure.}
A \emph{logical-qubit failure} occurs when a damaging
event produces an error in the encoded logical state that
remains uncorrected after error correction.
Let $\mathcal{Q}$ be the circuit's set of logical qubits,
and let $X_{\mathrm{total}}$ be the number of distinct 
logical qubits that fail during the complete
circuit execution.
For a prescribed fraction $r_0\in(0,1]$, a
\emph{circuit-level collapse} occurs when at least
$\lceil r_0|\mathcal{Q}|\rceil$ logical qubits fail.
For a given allocation and encoding, let
$\rho_{\mathrm{circ}}$ denote the
\emph{circuit-level collapse risk}, defined as the
probability of this event under the adopted failure model:
\begin{equation}
\label{eq:circuit_collapse_risk}
\rho_{\mathrm{circ}}
=
\Pr\!\left[
X_{\mathrm{total}}
\geq
\left\lceil r_0|\mathcal{Q}|\right\rceil
\right].
\end{equation}
\cblack
\para{\eradqc\ Problem Formulation.} 
\cblue
The inputs, objective, and constraints are as follows.
\cblack

\softpara{Given:} A circuit $\mathcal{C}$, a network $\mathcal{N}$, and the following parameters:
\begin{itemize}
    \item $\epsilon$: The global circuit error budget.
    \cblue
    \item $r_0$: the prescribed circuit-level collapse fraction.
    \item $\pi$: the maximum acceptable circuit-level collapse risk.
    \cblack
\end{itemize}
\cblack

\softpara{Objective:} Determine a qubit allocation function $\eta$ and a block-encoding scheme that minimizes total physical qubits used such that:
\cblue
\begin{enumerate}
    \item The circuit-error estimate from
Section~\ref{sec:modeling} remains below $\epsilon$.
    \item The circuit-level collapse risk satisfies
$\rho_{\mathrm{circ}}\leq\pi$.
    \item The physical qubits assigned to each processor do not exceed its
    capacity
    \cblack
\end{enumerate}

\begin{figure}[t]
\centering
\includegraphics[width=0.48\textwidth]{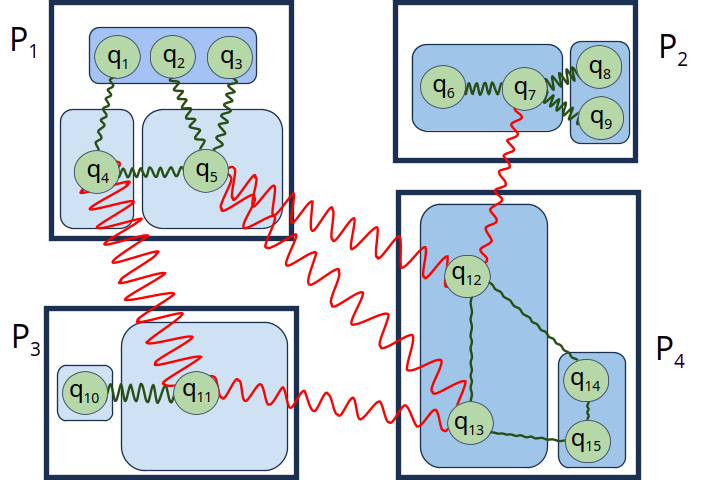}
\caption{An illustration of the \eradqc problem. Similar to Fig.~\ref{fig:eadqc}, we encode logical qubits with different levels of protection and allocate them efficiently to processors. In this setting, sets of qubits can be encoded together within the same code block at the same protection level, thereby reducing physical cost. However, while cost-efficient, multi-qubit encodings may have a higher risk of logical qubit failure. Source:~\cite{eadqc_icdcs}.}
\label{fig:EA_DQCMultiIllustration}
\Description{Four processors contain encoding blocks
of different sizes. Some blocks contain one logical
qubit, while others contain several. For example,
q1, q2, and q3 share a block on P1, and q12 and q13
share a block on P4. Gate connections occur within
and between blocks and processors.}
\end{figure}

\para{\cblue Challenge: Beyond the Linear Assignment of GAP.}
\cblue While the single-qubit \textit{Split} subproblem
under the local-gate approximation has a structured
GAP formulation, shared encoding introduces costs
that depend on block composition. \cblack
This shift is necessitated by a synergistic complexity grounded
in the domain-specific reality of fault-tolerant quantum
block-encoding.
In this multi-qubit regime, assignment costs are no longer
independent; instead, they exhibit \textit{sub-additivity},
where the marginal cost of adding a qubit to an existing block
is lower than the cost of a standalone assignment.
This synergy, combined with the discrete,
{\cblue potentially} non-monotonic scaling of physical overhead
{\cblue per logical qubit}
required to satisfy
{\cblue the risk constraints},
motivates our subsequent approaches---in particular,
the \multi\ algorithm. 

\cblue
\subsection{Risk Constraints and Allocation Algorithms}
We now develop allocation methods that account for how
block composition affects both physical cost and collapse risk.

\para{High-Level Approach.}
We proceed in three parts:
\begin{enumerate}
    \item We derive sufficient block-level constraints
    for the circuit-level risk requirement.

    \item We express block footprints in terms of
    block size and code distance.

    \item Using the risk constraints and cost formulations, we extend
    \cheap, \dpf, and \bcf, and introduce \multi.
\end{enumerate}

\para{1. Reducing Circuit-Level to Block-Level Risk Constraints.}
We assign each encoding block a share of the circuit risk budget
proportional to its size. To state the resulting block-level constraints, we first
define a block-collapse event and bound its probability.

Consider a block $B$ containing $k=|B|$ logical qubits, encoded together at a common
distance $d$. Let $p_q(d)$ denote the modeled probability that qubit $q$
experiences at least one logical failure during circuit execution,
and let $X_B$ count the distinct failed qubits in $B$.
For a prescribed block-collapse fraction $0<r(k)\leq r_0$,
a block collapse occurs when
$X_B\geq\theta(k)$, where $\theta(k)=\lceil k r(k)\rceil$.
The following lemma bounds this probability under the
default assumption of independent qubit failures.
Appendix~\ref{app:dependent-failures} considers
alternative treatments of dependence.

\begin{lem-w-prf}
\label{lem:domination}
Let $B$ be a block of $k$ logical qubits with independent failure
indicators $Y_q\sim\mathrm{Bernoulli}(p_q(d))$, and let
$X_B=\sum_{q\in B}Y_q$,
$p_B(d)=\max_{q\in B}p_q(d)$, and
$\widehat{X}_B\sim\mathrm{Bin}(k,p_B(d))$.
Then $\Pr[X_B\geq s]\leq\Pr[\widehat{X}_B\geq s]$
for every integer $s$.
\end{lem-w-prf}

Let $\rho_B(d)$ denote the binomial tail probability
\begin{equation}
\label{eq:block_collapse}
\rho_B(d)
=\Pr\!\left[\widehat{X}_B\geq\theta(k)\right].
\end{equation}
Applying Lemma~\ref{lem:domination} at $s=\theta(k)$ gives
$\Pr[X_B\geq\theta(k)]\leq\rho_B(d)$.
We therefore enforce each block's risk budget by requiring
$\rho_B(d)\leq\pi k/|\mathcal{Q}|$.
The following theorem shows that these local constraints
suffice to satisfy the circuit-level risk requirement.

\begin{thm-w-prf}
\label{thm:risk-sound}
Let $\mathcal{B}=\{B_1,\ldots,B_M\}$ partition $\mathcal{Q}$,
with $k_j=|B_j|$ and
$X_{\mathrm{total}}=\sum_j X_{B_j}$.
Let $\theta(k)=\lceil k r(k)\rceil$, where
$0<r(k)\leq r_0$.
If every block satisfies
\[
\Pr\!\left[X_{B_j}\geq\theta(k_j)\right]
\leq \pi\frac{k_j}{|\mathcal{Q}|},
\]
then $\rho_{\mathrm{circ}}\leq\pi$.
\end{thm-w-prf}

Appendix~\ref{app:block-risk} develops $p_q(d)$ and $r(k)$
and proves Lemma~\ref{lem:domination}.
Appendix~\ref{app:circuit-risk} proves
Theorem~\ref{thm:risk-sound}.

\para{2. Physical Footprint and Allocation Cost.}
For the block partition $\mathcal{B}$, let $d_B$ be the common
distance of block $B$. We can write $\eta(B)$ for the common processor
assignment of its qubits, so $\eta(q)=\eta(B)$ for every $q\in B$.
Let $n_B$ denote the number of physical qubits used by $B$.
We use the resource-sharing model
\begin{equation}
\label{eq:block_footprint}
n_B=2d_B^2+(|B|-1)d_B^2=(|B|+1)d_B^2.
\end{equation}
A singleton block occupies $2d_B^2$ physical qubits, while each
additional logical qubit contributes $d_B^2$ at a fixed distance.
The total footprint to be minimized is
\[
\sum_{B\in\mathcal{B}}n_B,
\]
and each processor $P_i$ must satisfy
\[
\sum_{\substack{B\in\mathcal{B}\\\eta(B)=P_i}}
n_B\leq c_i.
\]

Equation~\eqref{eq:block_footprint} is a phenomenological
resource-sharing model. Its scaling is consistent with the
Bravyi--Poulin--Terhal trade-off for two-dimensional codes with
local commuting constraints~\cite{PhysRevLett.104.050503}.
That scaling constraint does not establish a code construction
realizing this footprint together with the assumed logical-error
probabilities.
\cblack

\cblue
\para{3. Allocation Algorithms.} The following algorithms use the block footprint model
and enforce the error-budget, block-risk, and processor-capacity
constraints. They differ in how they group qubits and
select processors.
\cblack

\softpara{Modifying \cheap\ and \dpf.}
For the \cheap\ and \dpf\ algorithms, the primary modification occurs within
the subroutine responsible for packing an individual processor $P_i$. We
replace the standard single-qubit Knapsack approach with a
\emph{Risk-Aware Block Packing} heuristic:

\begin{enumerate}
\item \emph{Priority Sorting:}
All unallocated logical qubits are sorted in descending order of their
required code distance $d$\cblue\ on $P_i$ under their individual
error constraints\cblack.
This ensures that qubits with the most demanding protection
requirements are considered first.

\item \emph{Block Construction:}
\cblue
For each candidate size $k$,
\cblack
the algorithm selects the first $k$ qubits
from the sorted list to form a candidate multi-qubit block
\cblue $B$\cblack.
We then solve for the minimum physical footprint
\cblue $n_B$, with common distance $d_B$,\cblack\
such that:
\begin{itemize}
    \cblue
    \item The common distance satisfies the error-budget
    requirements of the block's members;

    \item
    The block-collapse bound satisfies
    \[
    \rho_B(d_B)\leq\pi\frac{|B|}{|\mathcal{Q}|};
    \]
    \item The footprint $n_B$ fits within the remaining capacity
    of processor $P_i$.
\end{itemize}
\cblack
\item \cblue\emph{Candidate Selection:}
Among the feasible blocks generated in this step,
the physical-to-logical ratio
 $n_B/|B|$ is minimized
and the selected block is placed on $P_i$.
\cblack

\item \emph{Iterative Filling:}
This process repeats, moving down the sorted list of qubits until
\cblue
no further feasible candidate can be placed within the remaining
capacity of $P_i$
\cblack.
\end{enumerate}

\cblack
\softpara{Modifying \bcf\ (Best Combination First).}
The \bcf\ heuristic is extended to support \emph{Flexible Block Integration}.
When evaluating the cost of assigning a logical qubit $q$ to a processor
$P_i$, the algorithm considers two primary allocation modes:

\begin{enumerate}
\item \emph{Singleton/New Block:}
Initializing a new encoding block for $q$, as performed in the standard
single-qubit case.
\cblue
The candidate block is $B'=\{q\}$.
\cblack

\item \emph{Block Merging:}
Merging $q$ into an existing multi-qubit block already allocated to $P_i$.
\cblue
For each existing block $B$ on $P_i$, the candidate expanded block is
$B'=B\cup\{q\}$.
\cblack
\end{enumerate}

\cblue
For either mode, we determine the smallest permitted common distance
$d_{B'}$ that satisfies the error-budget requirements of all members
under the candidate placement and the block-risk constraint
$\rho_{B'}(d_{B'})\leq\pi|B'|/|\mathcal{Q}|$.
The resulting footprint $n_{B'}$ follows
\eqref{eq:block_footprint}.
A new block adds $n_{B'}$ physical qubits, whereas expanding an
existing block changes the footprint by $n_{B'}-n_B$.
In either case, the resulting processor occupancy must remain
within its capacity.

Only feasible options across all unallocated qubit--processor
pairs are compared.
\cblack
The algorithm greedily selects the configuration, either a new block or an
expansion of an existing one, that yields the smallest marginal increase in
total physical-qubit consumption across the network.

\cblack
\softpara{Limitations of Above Approaches.}
A potential drawback of the modified \cheap\ and \dpf\ algorithms
is the focus on
\cblue
completing the packing of one selected processor before committing
qubits to another
\cblack.
In the context of multi-qubit encoding, this ``local greediness''
may lead to suboptimal block formations.
\cblue
Once committed, these groupings are not reconsidered jointly
across processors.
\cblack
Similarly, in the modified \bcf, mapping decisions are made one
qubit at a time to minimize the absolute marginal increase in
physical qubits ($\Delta n$).

However, in multi-qubit encoding,
a single qubit can trigger a jump in the required code distance
for an entire block---in which case, a sequential approach may
commit to a ``cheap'' individual assignment that results in a
globally inefficient encoding density.

\cblack
\softpara{\multi\ Algorithm.}
The \multiFull\ (\multi) algorithm addresses these limitations by adopting
a \emph{block-greedy} approach. Rather than asking which processor to fill
first or which single qubit is cheapest to place, \multi\ searches for the
specific $(P_i,S_i)$ pair, where $S_i$ is a subset of unassigned qubits,
that maximizes
\emph{logical yield} (minimizes \cblue $n_{S_i}/|S_i|$\cblack)
\cblue
among the feasible candidates produced by its greedy construction.
Here, $n_{S_i}$ denotes the physical footprint of candidate block $S_i$,
as defined in \eqref{eq:block_footprint}.
\cblack
By evaluating the density of a group rather than the cost of an individual
assignment, \multi\ identifies
\cblue promising\cblack\
sets of logical qubits that capitalize on the
discrete scaling of quantum error correction.

Specifically, \multi\ identifies the $(P_i,S_i)$ pair
that minimizes the ratio
\cblue $n_{S_i}/|S_i|$\cblack\
as follows: In each iteration, the algorithm generates a candidate set
$S_i$ for every processor $P_i$. These sets are constructed by tentatively
adding logical qubits,
prioritizing those with the smallest marginal increase in physical
overhead
\cblue among feasible additions\cblack,
and tracking the configuration that achieves the lowest local density.
\cblue
For each tentative set, the smallest permitted common distance and
corresponding footprint are recomputed under the candidate placement.
Feasibility requires satisfying the members' error-budget requirements,
the proportional block-risk constraint, and the processor's remaining
capacity.
\cblack
The algorithm then selects the global $(P_i,S_i)$ pair with the minimum
density
\cblue
among the feasible processor-specific candidates and commits the
corresponding block.
\cblack

\emph{{\multi \cblue Procedure.}}
\noindent
\cblue
Let $\mathcal{U}$ denote the set of currently unassigned logical qubits.
\cblack
While unassigned qubits remain:
\begin{enumerate}
    \item For every available processor $P_i$:
    \begin{enumerate}
        \item Generate a candidate set of logical qubits $S_i$
        \cblue
        using the greedy construction below, with density
        $n_{S_i}/|S_i|$. A candidate must satisfy the following conditions:
        \cblack

        \begin{itemize}
            \item
            \cblue
            Its block-collapse bound satisfies
            \[
            \rho_{S_i}(d_{S_i})
            \leq \pi\frac{|S_i|}{|\mathcal{Q}|}.
            \]
            \cblack

            \item
            The aggregate error of the qubits in $S_i$ remains within
            their combined error budget.
            \cblue
            We enforce this by choosing a common distance that satisfies
            each member's error-budget requirements.
            \cblack

            \cblue
            \item
            Its footprint $n_{S_i}$ fits within the remaining capacity
            of $P_i$.
            \cblack
        \end{itemize}

        \item
        $S_i$ is constructed by iteratively adding the unassigned qubit
        that yields the \emph{lowest
        \cblue feasible\cblack\ resulting density}.
        \cblue
        Starting with $S\leftarrow\varnothing$, consider
        $S'=S\cup\{q\}$ for every $q\in\mathcal{U}\setminus S$.
        For each tentative set, recompute the smallest permitted common
        distance and its footprint under the candidate placement,
        subject to the preceding conditions.
        Replace $S$ with the feasible candidate $S'$ having
the lowest density $n_{S'}/|S'|$.
        \cblack

        Since density \cblue can be\cblack\ non-monotonic,
        we record the
        \cblue
        feasible working set with the lowest density encountered as $S_i$.
        The construction continues until no further feasible addition
        exists for $P_i$.
        \cblack
    \end{enumerate}

    \item
    \emph{Global Selection:}
    \cblue
    If no processor produces a feasible candidate, stop this selection
    loop.
    \cblack
    Pick the $(P_i,S_i)$ pair that achieves the minimum density across
    the entire network.
    \cblue
    Assign $S_i$ to $P_i$, reduce its remaining capacity
by $n_{S_i}$, and remove the qubits in $S_i$ from
$\mathcal{U}$.
    \cblack
\end{enumerate}

%% file: Dynamic_Extension.tex
\cblue

\section{Dynamic Extensions: Allowing Re-Encoding and Re-Mapping}

In this section, we develop dynamic extensions of
\eadqc\ and \eradqc\ that allow qubit encodings and processor assignments to change during circuit execution.

\para{Motivation and Challenges.}
The preceding heuristics keep placements and code
distances fixed throughout execution. Yet gate
activity, interaction partners, and idle time vary
across the circuit. Adapting code distances can
reduce excess protection during less demanding
stages, while changing placements can reduce
remote-gate exposure or provide access to processors
with lower physical error rates. The challenge is
to obtain these savings while accounting for
transition errors and delays and satisfying
reliability and capacity requirements.

\para{Section Organization.}
Section~\ref{sec:dyn-single} develops the scheduling
framework for single-qubit encoding, using
time-averaged occupancy as the objective.
Section~\ref{sec:dyn-eradqc} extends it to shared
encoding blocks and incorporates their collapse-risk
requirements.

%% file: Dynamic_EA_DQC_revised.tex
\cblue
\subsection{Dynamic EA-DQC (Single-Qubit Variant)}
\label{sec:dyn-single}

\para{Problem Formulation.}
Given a quantum circuit $\mathcal{C}$ with gate sequence
$\mathcal{G}$, a quantum network $\mathcal{N}$, an error budget
$\epsilon$, and a prescribed window count $T$, the goal of
dynamic \eadqc\ is to:
\begin{enumerate}
    \item partition $\mathcal{G}$ into $T$ nonempty, contiguous
    execution windows $W_1,\dots,W_T$; and
    \item determine the processor placement and encoding
of every logical qubit in each window.
\end{enumerate}

\softpara{Schedule Representation.}
Let $\mathcal{W}=\{W_1,\dots,W_T\}$ denote the resulting
partition, which remains fixed throughout the optimization.
For each window $W_t$, let $\eta_t(q)$ denote the processor
assignment of qubit $q\in\mathcal{Q}$ and
$d_{q,t}\ge d_{\min}=3$ its odd code distance.
These assignments and distances remain constant within
each window and may change at its boundaries.
The complete schedule is
$S=(\mathcal{W},\{\eta_t\},\{d_{q,t}\})$.

\softpara{Occupancy Measure.}
Using the surface-code footprint $n(d)=2d^2$, the steady
encoding footprint in $W_t$ is
$n_t=\sum_{q\in\mathcal{Q}}n(d_{q,t})$.
Since windows may have different durations, we weight
their footprints by execution time.
We measure time in quantum error-correction (QEC) cycles,
each comprising one round of syndrome extraction,
and assume a common cycle duration across processors.

Let $\ell_{g,t}$ denote the duration of gate $g\in W_t$
under the selected placements, code distances, and gate
implementation. Under serial execution, the duration
of $W_t$, including its preceding boundary operations, is
\[
L_t=\sum_{g\in W_t}\ell_{g,t}+R_t,
\]
where $R_t$ is the re-encoding and re-mapping boundary
duration and $R_1=0$.
The schedule's time-averaged encoding occupancy is
\begin{equation}
\label{eq:dyn-obj}
F(S)=\frac{\sum_{t=1}^{T}L_t\,n_t}
           {\sum_{t=1}^{T}L_t}.
\end{equation}
We approximate boundary occupancy using the encoding
footprint of the incoming window.
Gate and boundary durations are specified in Step~2.

\softpara{Feasibility and Objective.}
A schedule $S$ is \emph{feasible} if it satisfies the
error-model conditions, its estimated circuit error
does not exceed $\epsilon$, and the applicable
processor capacities are respected in every window.
The objective is to minimize $F(S)$ over feasible
schedules.

\para{High-Level Approach.}
Algorithm~\ref{alg:master} presents the dynamic
EA-DQC framework, starting from a feasible
idle-aware static reference $S^{\mathrm{ref}}$
obtained using
$\mathcal{A}\in\{\mathrm{BPF},\mathrm{BCF},\mathrm{DPF}\}$.
Let $\eta^{\mathrm{ref}}$ and
$\{d_q^{\mathrm{ref}}\}$ denote its placement and
code distances. The framework proceeds through
five stages:

\begin{enumerate}
    \item \emph{Partitioning the Circuit.}
    We divide the gate sequence into contiguous windows
with near-equal gate counts.

    \item \emph{Generalizing the Aggregation Model.}
    We account for gate, idle, re-encoding, and
    re-mapping errors.

    \item \emph{Distributing the Initial Error Budget.}
    We allocate exposure-based budget shares to qubits,
    windows, and error sources.

    \item \emph{Re-encoding and Re-mapping.}
    We apply the two mechanisms sequentially:
    \begin{enumerate}[label=(\alph*)]
        \item \emph{Encoding Adaptation.}
        Adapt distances across all windows with
        placements fixed, retaining the best
        feasible complete schedule.

        \item \emph{Re-mapping Qubits.}
        Improve the retained schedule through
        qubit relocations and corresponding
        distance updates.
    \end{enumerate}

    \item \emph{Distance Refinement.}
    We seek further feasible distance reductions
    using the global error budget, with
    placements fixed.
\end{enumerate}

\softpara{Provisioning and Schedule Selection.}
Across these stages, we seek lower occupancy without
increasing the total capacity reserved for encoding.
Each processor must reserve enough physical qubits
for its largest encoding footprint across the execution
windows. We call the sum of these requirements the
\emph{steady provisioning}:
\[
M(S)=
\sum_{P_i\in\mathcal{N}}
\max_{1\le t\le T}
\sum_{\substack{q\in\mathcal{Q}\\\eta_t(q)=P_i}}
n(d_{q,t}).
\]
The sum includes the overflow processor.
For the static reference, placement and distances
remain fixed, so
$F(S^{\mathrm{ref}})=M(S^{\mathrm{ref}})$;
both equal its constant total encoding footprint.

Among the evaluated candidates, we retain the feasible
complete schedule with the smallest $F(S)$ satisfying
$M(S)\le M(S^{\mathrm{ref}})$.
Including the static reference among these candidates
ensures that the returned schedule satisfies
$F(S)\le F(S^{\mathrm{ref}})$.
If no strict improvement is found, the framework
returns the static reference.

\begin{algorithm}[t]
\calgblue
\raggedright
\caption{Dynamic EA-DQC for single-qubit encoding}
\label{alg:master}
\begin{algorithmic}[1]
\STATE \textbf{Input:} Circuit $\mathcal{C}$,
network $\mathcal{N}$, error budget $\epsilon$,
base method $\mathcal{A}$, window count $T$,
look-ahead horizon $h$, move limit $K$ per window,
discount factor $\beta$, pass limit $P$
\STATE \textbf{Output:} Complete schedule $S$

\STATE $(\eta^{\mathrm{ref}},\{d_q^{\mathrm{ref}}\})
\leftarrow\mathcal{A}(\mathcal{C},\mathcal{N},\epsilon)$
\STATE $S^{\mathrm{ref}}\leftarrow
(\{\mathcal{G}\},\{\eta^{\mathrm{ref}}\},
\{d_q^{\mathrm{ref}}\})$;
verify its feasibility

\STATE Partition $\mathcal{G}$ into $T$ windows
and initialize $S$ with the reference allocation
in every window
\hfill $\triangleright$ Step~1

\STATE $\{\epsilon_{q,t}\}\leftarrow$
distribute $\epsilon$
\hfill $\triangleright$ Steps~2--3

\FOR{$t=1$ to $T$}
    \STATE If $t>1$, set
$\{d_{q,t}\}\leftarrow\{d_{q,t-1}\}$ in $S$
    \STATE Re-encode the qubits in $W_t$ using
Step~4(a), updating distances and budget shares
until both stabilize or $P$ passes are completed;
preserve feasible improvements within the
provisioning limit
\ENDFOR

\STATE Keep the best feasible re-encoding improvement
in $S$ within the provisioning limit;
otherwise retain the initialized schedule

\STATE $S\leftarrow
\textsc{Remap}(S,S^{\mathrm{ref}},
\mathcal{N},\epsilon,h,K,\beta)$
\hfill $\triangleright$ Step~4(b)

\STATE Refine the code distances in $S$
\hfill $\triangleright$ Step~5

\STATE \textbf{return} $S$
\end{algorithmic}
\end{algorithm}

\para{1. Partitioning the Circuit.}
\label{sec:dyn-part}
We partition $\mathcal{G}$ into $T$ contiguous windows
whose gate counts differ by at most one, with
$1\le T\le|\mathcal{G}|$. Their boundaries remain fixed
during encoding adaptation and re-mapping.

Increasing $T$ allows encodings to follow finer changes
in activity, but can introduce more re-encoding and
re-mapping costs. Section~\ref{sec:eval} reports the
window count used in our experiments.

\para{2. Generalizing the Aggregation Model.}
We retain the additive structure of
\eqref{eq:error_static} and evaluate each error
contribution over its duration in QEC cycles.
For this purpose, we use the scaling form of
\eqref{eqn:surface} to model
$E_L^{\mathrm{cyc}}(\per,d)$, the estimated logical
error per encoded qubit per QEC cycle.
At fixed physical error rate $0\le\per<\tau$ and
distance $d$, an exposure lasting $\nu$ cycles
contributes $\nu E_L^{\mathrm{cyc}}(\per,d)$
to the additive error estimate.

The total contribution assigned to qubit $q$
in window $W_t$ is
\begin{equation}
\label{eq:dyn-exposure}
\widehat{E}_{q,t}
=
\widehat{E}^{\mathrm{act}}_{q,t}
+\widehat{E}^{\mathrm{renc}}_{q,t}
+\widehat{E}^{\mathrm{mig}}_{q,t}
+\widehat{E}^{\mathrm{idle}}_{q,t},
\end{equation}
where the four terms represent active gate execution,
re-encoding, re-mapping, and idling, respectively.
We define them below.

\softpara{Active exposure.}
Following the aggregation convention of
\eqref{eq:error_static}, the active error exposure
assigned to qubit $q$ in $W_t$ is
\[
\widehat{E}^{\mathrm{act}}_{q,t}
=
\sum_{\substack{g\in W_t\\q\in\mathcal{O}(g)}}
\frac{\widehat{E}_{g,t}}{|\mathcal{O}(g)|},
\]
where $\mathcal{O}(g)$ contains the operands of gate
$g$ and $\widehat{E}_{g,t}$ is its modeled error
contribution. Thus, each binary-gate contribution is
divided equally between its operands and counted once
in the circuit total. 

We estimate each gate's operand-exposure contribution
by accumulating its operands' per-cycle errors over
the gate duration:
\[
\widehat{E}_{g,t}
=
\ell_{g,t}
\sum_{u\in\mathcal{O}(g)}
E_L^{\mathrm{cyc}}(\per_{g,t},d_{u,t}).
\]
Here, $\per_{g,t}$ is the effective physical-error
parameter under the current placement, accounting
for processor and, where applicable, communication
errors.

For the gate duration, we adopt the distance scaling
of lattice-surgery operations~\cite{Litinski2019gameofsurfacecodes}
and approximate
\[
\ell_{g,t}
=
c_g\max_{u\in\mathcal{O}(g)}d_{u,t},
\]
where $c_g$ specifies the number of sequential
distance-scaled stages in the chosen implementation.
Using the maximum operand distance is our
synchronization approximation. We assume that the
required ancillary resources are available and
exclude additional resource waiting.
The duration coefficients and effective physical-error
parameters are specified in Section~\ref{sec:eval}.

\softpara{Re-encoding exposure.}
We model a distance change as code deformation on the
preceding processor, before any re-mapping.
Motivated by the distance scaling of code-deformation
operations~\cite{Litinski2019gameofsurfacecodes},
we approximate its duration as
\[
\nu^{\mathrm{renc}}_{q,t}
=
\alpha_{\mathrm{renc}}
\max(d_{q,t-1},d_{q,t})
\,\mathbf{1}[d_{q,t}\neq d_{q,t-1}],
\]
where $\mathbf{1}[\cdot]$ is the indicator function and
$\alpha_{\mathrm{renc}}$ is the duration coefficient.
We use this uniform timing approximation for both
expansion and contraction.

We estimate $\widehat{E}^{\mathrm{renc}}_{q,t}$ by
multiplying this duration with the per-cycle error
estimate at the source processor's rate
$\per_{\eta_{t-1}(q)}$ and distance
$\min(d_{q,t-1},d_{q,t})$.
We assume that the deformation preserves at least
this protection distance throughout the transition.
The first window is prepared directly at its selected
distance: we set $d_{q,0}=d_{q,1}$, giving no initial
re-encoding charge.

\softpara{Re-mapping exposure.}
We model a change from processor $a=\eta_{t-1}(q)$
to $b=\eta_t(q)$ as logical-state teleportation
at the selected distance $d_{q,t}$.
Motivated by distance-scaled local logical Bell
measurements~\cite{leblond2023tiscc},
we approximate the duration as
\[
\nu^{\mathrm{mig}}_{q,t}
=
\alpha_{\mathrm{mig}}d_{q,t}
\,\mathbf{1}[a\neq b],
\]
where $\alpha_{\mathrm{mig}}$ is the duration coefficient.
We assume that encoded Bell pairs at the required
distance are available when needed and that classical
communication adds no blocking delay.

The re-mapping exposure, $\widehat{E}^{\mathrm{mig}}_{q,t}$, is estimated by
multiplying $\nu^{\mathrm{mig}}_{q,t}$ with the per-cycle error
estimate at distance $d_{q,t}$, using an effective
physical-error parameter that accounts for errors
in the participating processors and communication link.
We set $\eta_0=\eta_1$ for initial preparation,
so the first window incurs no re-mapping charge.

\softpara{Boundary duration and idle exposure.}
For each qubit, the re-encoding and re-mapping durations add.
Transitions of different qubits are modeled as parallel, and
computation begins after all have completed. The boundary
duration and the remaining waiting time of qubit $q$ are
\[
\begin{aligned}
R_t
&=\max_{q\in\mathcal{Q}}
  \bigl(\nu^{\mathrm{renc}}_{q,t}
       +\nu^{\mathrm{mig}}_{q,t}\bigr),\\
\nu^{\mathrm{wait}}_{q,t}
&=R_t-\nu^{\mathrm{renc}}_{q,t}
     -\nu^{\mathrm{mig}}_{q,t}.
\end{aligned}
\]
Let $G_{q,t}$ contain the gate occurrences in $W_t$
involving $q$. The qubit remains protected by error
correction during other gates and while waiting for
boundary operations to finish. Its idle duration is
\[
\nu^{\mathrm{idle}}_{q,t}
=
\sum_{g\in W_t\setminus G_{q,t}}\ell_{g,t}
+\nu^{\mathrm{wait}}_{q,t},
\]
giving the error contribution
\[
\widehat{E}^{\mathrm{idle}}_{q,t}
=
\nu^{\mathrm{idle}}_{q,t}\,
E_L^{\mathrm{cyc}}
\bigl(\per_{\eta_t(q)},d_{q,t}\bigr).
\]
The static reference
uses the same accounting with its own gate
durations and no boundary transitions.
Summing these contributions gives the additive
circuit-error estimate. We require
$\sum_{t=1}^{T}\sum_{q\in\mathcal{Q}}\widehat{E}_{q,t}
\le\epsilon$.

\para{3. Distributing the Initial Error Budget.}
We distribute $\epsilon$ using the durations
and effective physical-error rates from Step~2.

\softpara{Across Qubits and Windows.}
Let $\mathcal{S}_{q,t}$ contain the gate, idle,
re-encoding, and re-mapping sources assigned to qubit
$q$ in $W_t$. For each source $s$, let $\nu_s$ be its
duration in QEC cycles and $\per_s$ its effective
physical-error parameter. Each gate $g$ contributes
one source to each operand, with $\nu_s=\ell_{g,t}$
and $\per_s=\per_{g,t}$. Idle and transition sources
use the durations and rates specified in Step~2;
in particular, re-encoding uses the source processor's
rate. We assign the weight
\begin{equation}
\label{eq:weight}
w_{q,t}
=\sum_{s\in\mathcal{S}_{q,t}}\nu_s\per_s.
\end{equation}
These weights guide budget allocation; they are not
logical-error estimates.

Initially, we evaluate gate and idle durations using
the reference configuration. For $t>1$, we include
a provisional re-encoding source with duration
$\alpha_{\mathrm{renc}}d_q^{\mathrm{ref}}$ and rate
$\per_{\eta^{\mathrm{ref}}(q)}$.
This allowance reserves budget for possible distance
changes; it is not charged to the reference schedule's
error estimate.

A larger weight receives a larger share:
\begin{equation}
\label{eq:shares}
\epsilon_{q,t}
=
\epsilon\,
\frac{w_{q,t}}
{\displaystyle
 \sum_{t'=1}^{T}\sum_{q'\in\mathcal{Q}}w_{q',t'}},
\qquad
\epsilon_t=\sum_{q\in\mathcal{Q}}\epsilon_{q,t}.
\end{equation}

We hold the qubit--window shares $\epsilon_{q,t}$ fixed
during each distance-selection pass. Subsequent budget updates use the current schedule's
gate, idle, and transition durations and rates, replacing
the initial allowance with the resulting boundary sources.
We then recompute the weights and shares using
\eqref{eq:weight}--\eqref{eq:shares}.
For $T=1$, the boundary terms vanish.

\softpara{Across a Qubit's Error Sources.}
We extend the static \emph{Split} rule
(\S\ref{sec:modeling}) by dividing $\epsilon_{q,t}$
in proportion to the same source weights:
\begin{equation}
\label{eq:src-split}
\epsilon_{s,q,t}
=
\epsilon_{q,t}
\frac{\nu_s\per_s}{w_{q,t}},
\qquad w_{q,t}>0.
\end{equation}

These source shares guide distance selection in
Steps~4(a) and~4(b); final feasibility uses the
complete schedule's error estimate.

\para{4(a). Encoding Adaptation.}
Keeping the reference placements fixed, we process
windows in execution order using the budget shares
from Step~3. The first window starts from the reference
distances; each later window inherits the preceding
window's selected distances.

\softpara{Selecting Code Distances.}
In the first pass, we consider qubits in a fixed order.
For each qubit $q$, we test odd distances from
$d_{\min}$ to $d_q^{\mathrm{ref}}$ in ascending order,
holding the other qubits' distances fixed.
Each trial recomputes the qubit's source exposures
in $W_t$ using Step~2.

Keeping $\epsilon_{q,t}$ fixed, we recompute its
source shares using \eqref{eq:src-split} and select
the smallest tested distance for which each
source-error estimate meets its share.
If no allowed distance does so, we retain the current
distance as a tentative choice. Each selected distance
is used when evaluating the remaining qubits.

\softpara{Updating Distances and Budget Shares.}
After the selection pass, we compute
$\widehat{E}_t=\sum_{q\in\mathcal{Q}}\widehat{E}_{q,t}$.
If it exceeds $\epsilon_t$, we consider increasing
one qubit's distance, or both operands' distances
for a binary gate, by two within their reference
ceilings. We select the increase with the greatest
positive reduction in window error per additional
physical qubit. This repair stops when the window
meets its share or no improving increase remains.

After each pass, we update the exposure weights
and budget shares using Step~3. Subsequent passes
retain or increase the current distances within
their reference ceilings. We stop when neither
distances nor budget shares change, or when
$P$ passes are completed.

Throughout this stage, we preserve feasible complete
schedules that improve occupancy within the provisioning
limit. These checks include affected boundaries and
their effects on other qubits.
After all windows have been processed, the best
retained schedule becomes the input to Step~4(b).

\para{4(b). Re-mapping Qubits.}
Starting from the best complete schedule retained
after Step~4(a), Algorithm~\ref{alg:remap} visits the
windows in execution order and evaluates qubit
relocations. Placing interacting qubits on the same
processor can reduce remote-gate exposure and allow
smaller code distances.

\softpara{Candidate Moves.}
For a candidate move $m=(q,P_j,t_0)$, the
current-window trial $S^m$ assigns qubit $q$
to processor $P_j$ in $W_{t_0}$:
\begin{equation}
\label{eq:move}
\eta_t^m(x)=
\begin{cases}
P_j, & x=q,\ t=t_0,\\
\eta_t(x), & \text{otherwise}.
\end{cases}
\end{equation}
Candidate destinations are processors hosting
$q$'s binary-gate partners in $W_{t_0}$ under
the current schedule $S$, excluding $\eta_{t_0}(q)$.

\softpara{Ranking Trial Moves.}
At the start of each remapping round, we update the
qubit--window budget shares using the current
schedule $S$. For ranking, we project keeping $q$
on $P_j$ through the look-ahead horizon. In each window, we apply one distance-selection
pass from Step~4(a) to $q$ and its binary-gate
partners under the trial placement. These projections use the
round's budget shares, with source shares recomputed
from the trial exposures.
Let $\mathcal{F}_t(q)$ consist of $q$ and its
binary-gate partners in $W_t$.
Let $d^m_{x,t}$ denote their selected distances
for $t=t_0$ and projected distances for $t>t_0$.
Distances projected for future windows are used
only for ranking. We score each move as
\begin{equation}
\label{eq:move-score}
\begin{aligned}
\Delta^{(h)}(m)
&=\sum_{t=t_0}^{\min(t_0+h,T)}
  \beta^{t-t_0}L_t\\
&\quad\times\sum_{x\in\mathcal{F}_t(q)}
  \bigl[n(d^m_{x,t})-n(d_{x,t})\bigr],
\end{aligned}
\end{equation}
where $h$ is the number of future windows considered
and $\beta\in(0,1]$ discounts more distant windows.
The score uses the current durations $L_t$ to
prioritize relocations with potential savings
across subsequent windows.

\softpara{Checking and Accepting Moves.}
We evaluate the current-window trial $S^m$ for
every candidate. For up to eight candidates with
the smallest scores, we also construct an extended
trial $\widetilde{S}^m$ that retains the destination
placement from $W_{t_0}$ through $W_T$.
Each extended trial starts from $S$ and updates
budget shares and affected code distances under
the extended placement.

For every trial, we recompute affected gate and
boundary durations, active, idle, and transition
errors, and the resulting occupancy and provisioning.
A trial $S'$ is eligible if it is feasible,
$M(S')\le M(S^{\mathrm{ref}})$, and $F(S')<F(S)$.
Among eligible trials, we select the one with the
lowest occupancy and update $S$.

We regenerate candidates and budget shares after
each accepted move. Each window permits at most
$K$ accepted moves; if no eligible improvement
remains, the routine advances to the next window.
After processing all windows, it returns $S$.
\begin{algorithm}[t]
\calgblue
\raggedright
\caption{\textsc{Remap}$(S_0,S^{\mathrm{ref}},
\mathcal{N},\epsilon,h,K,\beta)$}
\label{alg:remap}
\begin{algorithmic}[1]
\STATE \textbf{Input:} Validated schedule $S_0$,
static reference $S^{\mathrm{ref}}$,
network $\mathcal{N}$, error budget $\epsilon$,
look-ahead horizon $h$, move limit $K$ per window,
discount factor $\beta$
\STATE \textbf{Output:} Schedule $S$

\STATE $S\leftarrow S_0$;
$\mathcal{W}\leftarrow$ windows of $S_0$;
$T\leftarrow|\mathcal{W}|$

\FOR{$t_0=1$ to $T$}
    \FOR{$i=1$ to $K$}
        \STATE Update the error-budget shares using $S$
        \STATE Form $\mathcal{M}$ from all moves $(q,P_j,t_0)$
where $P_j\ne\eta_{t_0}(q)$ hosts a binary-gate
partner of $q$ in $W_{t_0}$ under $S$

        \FORALL{$m\in\mathcal{M}$}
            \STATE Form $S^m$ from $S$ by updating
            the placement and affected code distances
            in $W_{t_0}$
            \STATE Compute $\Delta^{(h)}(m)$
            using \eqref{eq:move-score}
        \ENDFOR

        \STATE $\mathcal{U}\leftarrow
        \{S^m:m\in\mathcal{M}\}$
        \STATE $\mathcal{M}_{\mathrm{top}}\leftarrow$
the $\min\{8,|\mathcal{M}|\}$ moves in $\mathcal{M}$
with the smallest $\Delta^{(h)}(m)$
\IF{$t_0<T$}
    \STATE For each $m\in\mathcal{M}_{\mathrm{top}}$,
form $\widetilde{S}^m$ from $S$ by applying
$m$ from $W_{t_0}$ through $W_T$ and
recomputing budget shares and affected code distances
    \STATE $\mathcal{U}\leftarrow\mathcal{U}\cup
    \{\widetilde{S}^m:
    m\in\mathcal{M}_{\mathrm{top}}\}$
\ENDIF
        \STATE For every $S'\in\mathcal{U}$,
        recompute affected gate and boundary durations,
        errors, $F(S')$, and $M(S')$

        \STATE $\mathcal{V}\leftarrow
        \{S'\in\mathcal{U}:S'\text{ is feasible},
        \ M(S')\le M(S^{\mathrm{ref}}),
        \ F(S')<F(S)\}$

        \IF{$\mathcal{V}=\varnothing$}
            \STATE \textbf{break}
        \ENDIF

        \STATE $S\leftarrow
\arg\min_{S'\in\mathcal{V}}F(S')$
    \ENDFOR
\ENDFOR

\STATE \textbf{return} $S$
\end{algorithmic}
\end{algorithm}

\para{5. Distance Refinement.}
Starting from the retained schedule $S$, we seek
further occupancy reductions while keeping placements
and window boundaries fixed. In each pass, we consider
decreasing one qubit's distance in one window by two,
provided it remains at least $d_{\min}$.
We rank these trials by occupancy saving per additional
circuit error, prioritizing savings that do not
increase error.

We evaluate each trial $S'$ against the current
schedule $S$, recomputing affected exposures,
durations, occupancy, and provisioning.
We accept it only if it remains feasible,
$F(S')<F(S)$, and
$M(S')\le M(S^{\mathrm{ref}})$, then update
$S$ with $S'$.
Feasibility uses the total circuit-error budget
$\epsilon$.
We perform at most two passes, rebuilding the ranking
between passes and stopping early if a pass accepts
no improvement.

%% file: Dynamic_ERA_DQC_v3.tex
\subsection{ Dynamic ERA-DQC (Multi-Qubit Variant)}
\label{sec:dyn-eradqc}

\cblue

\para{Problem Formulation.}
Given a circuit $\mathcal{C}$, network $\mathcal{N}$,
execution windows $\mathcal{W}$, error and risk
budgets $\epsilon$ and $\pi$, and a fixed block
partition $\mathcal{B}$ supplied by the idle-aware
static reference $S^{\mathrm{ref}}$, dynamic
\eradqc\ determines, for each window:
\begin{enumerate}
    \item the common code distance of each block; and
    \item its processor assignment.
\end{enumerate}
\softpara{Schedule and Constraints.}
For $B\in\mathcal{B}$, let $\eta_t(B)$ and
$d_{B,t}\ge d_{\min}$ denote its processor assignment
and odd code distance in $W_t$.
Every member $q\in B$ therefore has
$\eta_t(q)=\eta_t(B)$ and $d_{q,t}=d_{B,t}$.
The complete schedule is
\[
S=(\mathcal{W},\mathcal{B},
   \{\eta_t\},\{d_{B,t}\}).
\]
Using \eqref{eq:block_footprint}, its encoding
footprint in $W_t$ is
\[
n_t=\sum_{B\in\mathcal{B}}(|B|+1)d_{B,t}^{2}.
\]
The objective is to minimize the time-averaged
occupancy $F(S)$ in \eqref{eq:dyn-obj},
using these block footprints and the resulting
gate and boundary durations.

Feasibility retains the error-model, complete-circuit
error, and applicable processor-capacity requirements
of Section~\ref{sec:dyn-single}.
In addition, the probability of circuit collapse
over the complete execution must remain within
the risk budget $\pi$.

\para{High-Level Approach.}
We follow the dynamic framework of
Section~\ref{sec:dyn-single}, retaining its window
partitioning and schedule-selection criteria.
Starting from the validated static reference
$S^{\mathrm{ref}}$, we adapt the following stages
to fixed encoding blocks and their collapse-risk
requirements:

\begin{enumerate}
    \item \emph{Exposure and Initial Budgets.}
    We account for gate, idle, and transition exposure
    and assign error and risk budget shares to guide
    block-distance selection.

    \item \emph{Re-encoding and Re-mapping.}
    We apply the following stages in sequence:
    \begin{enumerate}[label=(\alph*)]
        \item \emph{Encoding Adaptation.}
        We construct a complete re-encoding candidate
        by updating each block's common code distance
        across the windows while keeping its
        reference placement.

        \item \emph{Block Re-mapping.}
        We explore whole-block relocations in execution
        order, using look-ahead scores to guide the
        search and updating affected code distances.
    \end{enumerate}

    \item \emph{Distance Refinement.}
    We seek further feasible distance reductions
    in the best retained schedule while keeping
    block placements fixed.
\end{enumerate}

Complete-schedule evaluation additionally checks
collapse risk. Provisioning and schedule selection
follow Section~\ref{sec:dyn-single}, with processor
loads computed from the footprints of their
hosted blocks.

\para{1. Exposure and Initial Budgets.}
We retain the gate, idle, re-encoding, and re-mapping
accounting of Step~2 in Section~\ref{sec:dyn-single},
with each qubit using its block's common distance.
Block transitions follow the same parallel-boundary
approximation, with error contributions accumulated
for every member.

\softpara{Qubit Failure Probability.}
Let $p_{q,t}(d)$ denote the modeled probability that
qubit $q$ fails at least once during $W_t$ or its
preceding boundary when its block uses distance $d$.
We compute this probability using the independent-event
model in Appendix~\ref{app:dynamic-risk}, accumulating
each operand's own per-cycle exposure over the full
gate duration, together with its idle and transition
exposures.

\softpara{Error and Risk Allocation.}
We initialize the error shares using
\eqref{eq:weight}--\eqref{eq:src-split}, evaluated
with the reference configuration in every window.
The initial weights contain gate and idle exposures;
boundary contributions are zero because the reference
placements and distances remain unchanged.
We update the shares using the resulting exposures
as distance selection proceeds.

For local block-distance selection, we apply
\eqref{eq:block_collapse} to each
$B\in\mathcal{B}$, using
\[
p_{B,t}(d)=\max_{q\in B}p_{q,t}(d)
\]
and threshold $\theta(|B|)$ to obtain the
block-collapse bound $\rho_{B,t}$.
Under the static model's assumption of independent
qubit failures within a block, we compare this
bound with the allocated share
\begin{equation}
\label{eq:pisplit}
\pi_t=\frac{\pi}{T},
\qquad
\pi_{B,t}=\pi_t\frac{|B|}{|\mathcal{Q}|}.
\end{equation}
These error and risk shares guide local distance
selection. Satisfying the local risk constraints
provides sufficient bounds on window-level collapse
risk. Final schedule acceptance checks complete-execution
error and lifetime risk.

\softpara{Lifetime Collapse Risk.}
Failures can accumulate across windows without causing
a block collapse within any single window.
Let $X_{\mathrm{life}}$ count the distinct logical qubits
that fail during the complete execution. We also require
\begin{equation}
\label{eq:lifetime}
\rho_{\mathrm{life}}
=
\Pr\!\left[
X_{\mathrm{life}}\ge
\lceil r_0|\mathcal{Q}|\rceil
\right]
\le\pi.
\end{equation}
Appendix~\ref{app:dynamic-risk} gives this calculation
under independent qubit failure histories.

\para{2(a). Encoding Adaptation.}
We retain the window order and distance initialization
of Step~4(a) in Section~\ref{sec:dyn-single}, keeping
the reference block placements fixed.
Within each window, we consider blocks in a fixed
order and hold the qubit--window error shares fixed
during each pass.

For each block $B$, we evaluate the allowed odd
distances satisfying
\[
d\ge d_{\min},
\qquad
(|B|+1)d^2\le M(S^{\mathrm{ref}}),
\]
holding other blocks' distances fixed.
Unlike the single-qubit search, this range can
extend above the reference distance.
Each trial recomputes the window's affected exposures,
including its incoming boundary, and the resulting
source shares and block-risk bound.
We select the smallest tested distance satisfying
the members' source-budget conditions,
$\rho_{B,t}\le\pi_{B,t}$, and the host's capacity.
If none qualifies, we retain the current distance
as a tentative choice.

After each pass, we update the exposure weights and
error-budget shares.
The first pass permits distance reductions;
subsequent passes retain or increase distances.
Processing stops when distances and shares remain
unchanged or $P$ passes are completed.
Throughout this stage, we preserve feasible improvements
using complete-schedule evaluation, including effects
on the outgoing boundary and other qubits.

\para{2(b). Block Re-mapping.}
After encoding adaptation across all windows,
we explore whole-block relocations in execution
order, adapting Step~4(b) of
Section~\ref{sec:dyn-single} as follows.

\softpara{Candidate Moves.}
A move $m=(B,P_j,t_0)$ assigns every member of
$B$ to processor $P_j$ in $W_{t_0}$, following
\eqref{eq:move} for each $q\in B$.
For each block, we consider up to $L$ destinations
with lower physical-error rates, ranked by increasing
error rate and then decreasing free capacity.

For blocks with cross-block interactions, we also
consider up to two additional destinations that
reduce the estimated active-gate error over the
look-ahead horizon.
This estimate uses the current distances and
discount factor $\beta$ to rank destinations.
Every destination must have room for at least
$(|B|+1)d_{\min}^2$ physical qubits;
the actual requirement is checked after resizing.

\softpara{Ranking Trial Moves.}
At the start of each round, we update the
qubit--window error shares using the current schedule.
For each move, we form a current-window trial and
update the distances of the moved block and blocks
containing its binary-gate partners using Step~2(a).
For ranking, we project the destination placement
through the look-ahead horizon using the round's
budget shares.

Let $\mathcal{F}_t(B)$ contain these affected blocks
and let $d^m_{B',t}$ denote their proposed distances.
Using block footprints, \eqref{eq:move-score}
becomes
\begin{equation}
\label{eq:horizon}
\begin{aligned}
\Delta^{(h)}(m)
&=\sum_{t=t_0}^{\min(t_0+h,T)}
  \beta^{t-t_0}L_t\\
&\quad\times\sum_{B'\in\mathcal{F}_t(B)}
  (|B'|+1)
  \left[(d^m_{B',t})^2-d_{B',t}^2\right].
\end{aligned}
\end{equation}
The durations $L_t$ are those of the current
schedule, as in the single-qubit ranking.

\softpara{Checking and Accepting Moves.}
We follow Step~4(b) of Section~\ref{sec:dyn-single},
evaluating every current-window trial and extended
trials for up to eight moves with the lowest
look-ahead scores. Complete-schedule acceptance
additionally requires lifetime-risk certification
as described in Appendix~\ref{app:dynamic-risk}.
Each window permits at most $K$ accepted moves,
with each block selected at most once.
The best retained schedule proceeds to Step~3.

\para{3. Distance Refinement.}
We apply Step~5 of Section~\ref{sec:dyn-single}
to common block distances, keeping memberships
and placements fixed. Each trial additionally
checks the lifetime-risk requirement.

We first refine the best retained schedule.
If the result is a single-window schedule with
some block above $d_{\min}$ and $T>1$, we also
copy its allocation across the selected windows.
After verifying this complete candidate, we apply
the same refinement to explore window-specific
distance reductions.
Each starting schedule receives at most two passes,
stopping early when a pass accepts no improvement.

We return the best feasible schedule retained
throughout the search after rechecking its
complete-execution costs and constraints.
Section~\ref{sec:eval} evaluates the resource savings
and execution costs of both dynamic variants.

%% file: 8-Evaluation-mod.tex
\cblue 

\section{Evaluation}
\label{sec:eval}

We evaluate the physical-qubit savings of the dynamic
extensions relative to the corresponding idle-aware static
allocations. We also check whether the allocations meet the reliability
and capacity requirements, examine the contributions of
individual adaptation mechanisms, and measure the resource
and execution costs of the resulting schedules.

\cblack
\para{Algorithms Compared.}
\cblue
For the single-qubit problem (\eadqc), we evaluate \cheap, \dpf,
and \bcf\ in both static and dynamic settings. For the multi-qubit
problem (\eradqc), we evaluate the static and dynamic variants of
Modified-\cheap, Modified-\dpf, Modified-\bcf, and \multi.
For each heuristic, static and dynamic allocations use the
same circuit, network instance, error-accounting model,
and applicable error and collapse-risk budgets.

\softpara{Static Reference Preparation.}
We initialize references using the corresponding
static heuristics, with distance-dependent gate
durations and idle exposure included in their
cost estimates. Complete circuit checks determine
whether feasibility repair is required. During repair and refinement, each complete
candidate allocation is evaluated with recomputed
gate durations, idle exposure, and the applicable
error, risk, and capacity checks.
Repair increases distances in steps of two and
permits reassignment when needed, stopping upon
feasibility or when no admissible repair step remains.
Feasible single-qubit constructions are retained
unchanged.
Multi-qubit references additionally undergo up to
two distance-reduction passes, up to two rounds
of placement improvement, and up to two final
distance-reduction passes.
For these references, additional repair and placement
searches each allow at most $512$ model evaluations
per construction.
Improvement stages stop early when no validated
improvement is found.
All preparation occurs before execution, and its
improvements are included in the static baseline.
\cblack

\para{Circuits and Benchmarks.}
We evaluate the algorithms using random quantum circuits
with a default size of $|\mathcal{Q}|=50$ logical qubits,
50 gates per qubit, and a binary gate fraction of $0.5$.
\cblue
The synthetic sweeps use $133$ circuit instances, three
heuristics, and eight network draws, giving
$133\times3\times8=3192$ paired configurations.
\cblack

Structured benchmarks include the \emph{QFT}, \emph{QPE},
and \emph{GHZ state generation}, obtained from the
Munich Quantum Toolkit~\cite{Quetschlich_2023}.
\cblue
Benchmark sizes range from $10$ to $70$ qubits
in steps of $10$, with single-qubit GHZ extended
to $100$ qubits. Across the applicable heuristics
and eight shared network draws, these benchmarks
yield $576$ single-qubit and $672$ multi-qubit
paired configurations.
\cblack

\para{Network Topology and Heterogeneity.}
Following the methodology in~\cite{dqc-tqc, sundaram2025qcnc},
we model a quantum network distributed over a
$100\times100$ km$^2$ area using the
\emph{Waxman model}~\cite{Waxman}.
The default network size is $16$ nodes, with a maximum
of $32$. To simulate hardware heterogeneity, native PERs
for processors are sampled uniformly from the range
$[0.0001,0.01]$.
\cblue
We designate the processor with the highest native PER
as the \emph{overflow processor}, which accommodates
qubits left over by the placement heuristic.
In the default experiments, its capacity is unbounded,
while the capacities of the remaining processors are
obtained by dividing a base pool of $400|\mathcal{Q}|$
physical qubits equally among all processors and rounding
down to whole qubits. Appendix~\ref{app:overflow-finite} reports overflow-processor
usage and an additional evaluation with finite capacity
on every processor.
\cblack

\cblue
\para{Error and Risk Parameters.}
The default circuit error budget is $\epsilon=0.4$. Allowed code distances are odd integers from $3$ to $199$.
We instantiate the per-qubit, per-QEC-cycle error
model of Section~\ref{sec:dyn-single} with
$C=0.1$ and $\tau=0.05$.
We set $c_g=1$ for all modeled gates, so each gate's
duration equals its maximum operand distance in
QEC cycles.
The transition coefficients are
$\alpha_{\mathrm{renc}}=\alpha_{\mathrm{mig}}=1$.
For multi-qubit allocation, the default circuit-level
collapse fraction and collapse-risk budget are
$r_0=0.08$ and $\pi=0.01$, respectively.
The block-collapse threshold uses
$k_{\mathrm{crit}}=25$ and $\xi=0.5$.

For processors $a$ and $b$, let $\chi_{ab}$ denote
the stored channel-error parameter.
Direct-link parameters lie in $[0.05,0.1]$;
for nonadjacent processors, link parameters are summed
along a minimum-hop path and capped at $0.99$.
A gate executed locally uses its host's native PER,
whereas a remote gate uses
$\per_{g,t}=\per_a+\per_b+\chi_{ab}^{10}$.
The same expression determines the effective PER
for migration between $a$ and $b$.
We model $\chi_{ab}^{10}$ as the residual
channel-error contribution after assumed
entanglement preparation.
This phenomenological suppression law uses a
fixed exponent; it does not specify a purification
protocol or number of rounds.
An allocation or schedule is rejected if any
used error source has an effective rate
$\per\ge\tau$, outside the per-cycle model's domain.

\softpara{Dynamic Framework Parameters.}
Unless otherwise stated, the selected operating points
are $(T,K,h)=(5,4,1)$ for single-qubit allocation and
$(7,4,1)$ for multi-qubit allocation.
Both variants use discount factor $\beta=0.9$
and an encoding pass limit of $P=64$ per window.
Up to eight ranked moves receive extended trials
per re-mapping round.
For block migration, destination selection considers
$L=3$ lower-native-error processors and up to two
additional communication-aware destinations.
Distance refinement permits at most two passes
per starting schedule. The selection rules and complete sweeps
are reported in Appendix~\ref{app:operating-points}.

\para{Reproducibility.}
Let $n_{\mathrm{proc}}$ denote the number of
processors. For the main experiments, we generate
eight network draws indexed by $j\in\{0,\ldots,7\}$,
using seed $202610080000+1000n_{\mathrm{proc}}+j$
for draw $j$.
The resulting topology and error-rate tables
are shared across circuits and allocation
heuristics at that processor count.
Circuit gate lists remain fixed across draws.
The source code, experimental data, and
reproduction instructions are publicly
available.\footnote{\url{https://github.com/rajib216/eadqc-tqc/releases/tag/v2026.11.15}}
The released materials include the inputs, seeds,
parameter settings, source versions, and results.
Implementation details, computing hardware,
optimization runtime, and memory measurements
appear in Appendix~\ref{app:runtime-memory};
variability across network draws is reported
in Appendix~\ref{app:network-variability}.

\para{Performance Metrics.}
We report time-averaged occupancy $F(S)$ and steady
provisioning $M(S)$ as defined in
Section~\ref{sec:dyn-single}.
We additionally measure the network peak, defined
as the maximum total steady footprint across windows,
execution duration in QEC cycles, and qubit-time volume
$\sum_t L_t n_t$.
Duration and volume include the modeled boundary
transitions.

Percentage changes are computed for each configuration
relative to its corresponding idle-aware static
reference and then averaged with equal weights.
An unchanged static return retains the reference
placements and distances throughout execution,
regardless of its representation across windows.
Such returns contribute zero reduction and remain
included in all reported averages.

\softpara{Resource-Model Scope.}
The reported metrics describe steady encoding
resources under the adopted footprint and transition
models.
Required ancillary resources and encoded Bell pairs
are assumed available.
Entanglement generation and purification costs,
including additional qubits, consumed Bell pairs,
and preparation delays, are excluded from the
reported resource and execution metrics.
Classical communication introduces no additional
blocking delay.
Temporary transition resources are excluded from
the reported footprint and provisioning measures.
\cblack

\cblue
\subsection{Results and Observations}

We begin with the single-qubit allocation results,
followed by the multi-qubit results and analyses
of the savings provided by the dynamic frameworks.
\begin{table}[t]
\cfloatblue
\centering
\small
\setlength{\tabcolsep}{3pt}
\caption{Mean single-qubit resource reductions (\%) relative
to each algorithm's idle-aware static reference, including
all benchmark sizes, eight network draws, and static returns.
Circuit means average the three algorithms; the overall
mean averages all $576$ configurations.
Bold entries mark the largest reduction within each circuit
and metric.}
\label{tab:resource-summary-single}
\begin{tabular}{@{}llrrr@{}}
\toprule
& & \multicolumn{3}{c}{Reduction (\%)} \\
\cmidrule(lr){3-5}
Circuit & Algorithm & Occupancy & Peak & Provisioning \\
\midrule
QFT & BPF & 18.65          & \textbf{16.67} &  8.59 \\
    & DPF & 17.90          & 14.47          & 13.35 \\
    & BCF & \textbf{19.97} & 16.42          & \textbf{14.95} \\
\cmidrule(lr){2-5}
    & \emph{Mean} & 18.84 & 15.85 & 12.30 \\
\cmidrule(lr){2-5}
\addlinespace[4pt]
QPE & BPF & 18.98          & 16.40          & 10.72 \\
    & DPF & 19.03          & 15.96          & 14.46 \\
    & BCF & \textbf{21.12} & \textbf{17.95} & \textbf{16.63} \\
\cmidrule(lr){2-5}
    & \emph{Mean} & 19.71 & 16.77 & 13.94 \\
\cmidrule(lr){2-5}
\addlinespace[4pt]
GHZ & BPF & \textbf{51.12} & \textbf{49.47} & \textbf{46.19} \\
    & DPF &  6.57          &  4.11          &  3.80 \\
    & BCF &  7.04          &  4.37          &  4.17 \\
\cmidrule(lr){2-5}
    & \emph{Mean} & 21.58 & 19.32 & 18.05 \\
\cmidrule(lr){2-5}
\addlinespace[4pt]
\multicolumn{2}{@{}l}{Overall mean}
                  & 20.23 & 17.56 & 15.17 \\
\bottomrule
\end{tabular}
\end{table}

\begin{figure*}[t]
\cfloatblue
\begin{subfigure}{\textwidth}
    \centering
    \includegraphics[width=0.92\textwidth]{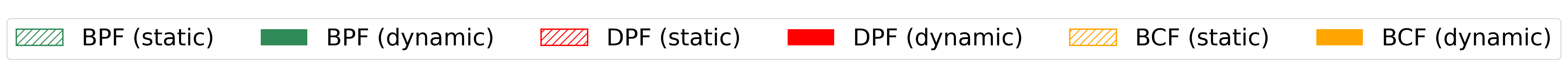}
\end{subfigure}
\begin{subfigure}{0.316100\linewidth}
\centering
\includegraphics[width=\linewidth]{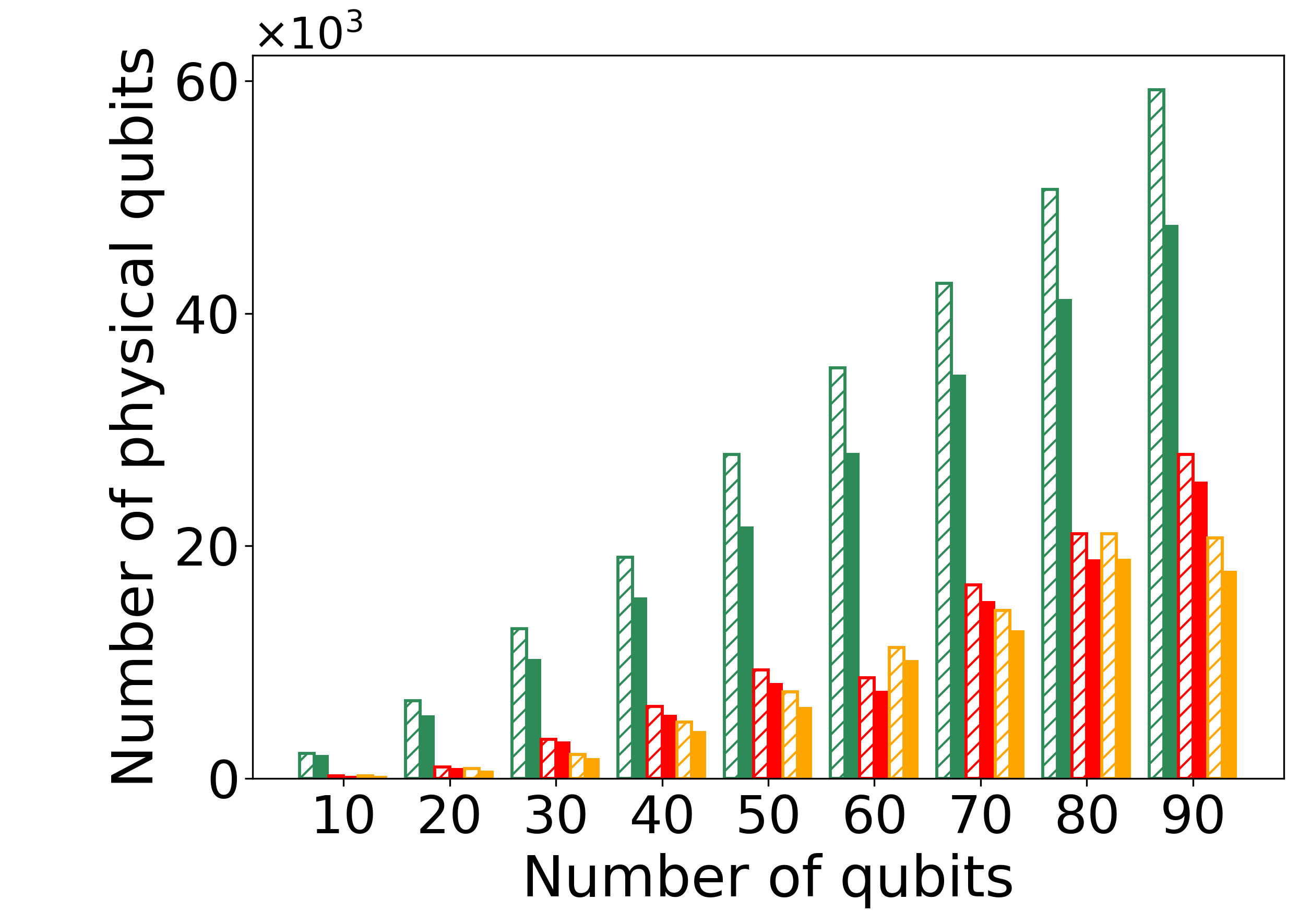}
\caption{}
\label{fig:VaryQubitsCost}
\end{subfigure}
\begin{subfigure}{0.225550\linewidth}
\centering
\includegraphics[width=\linewidth]{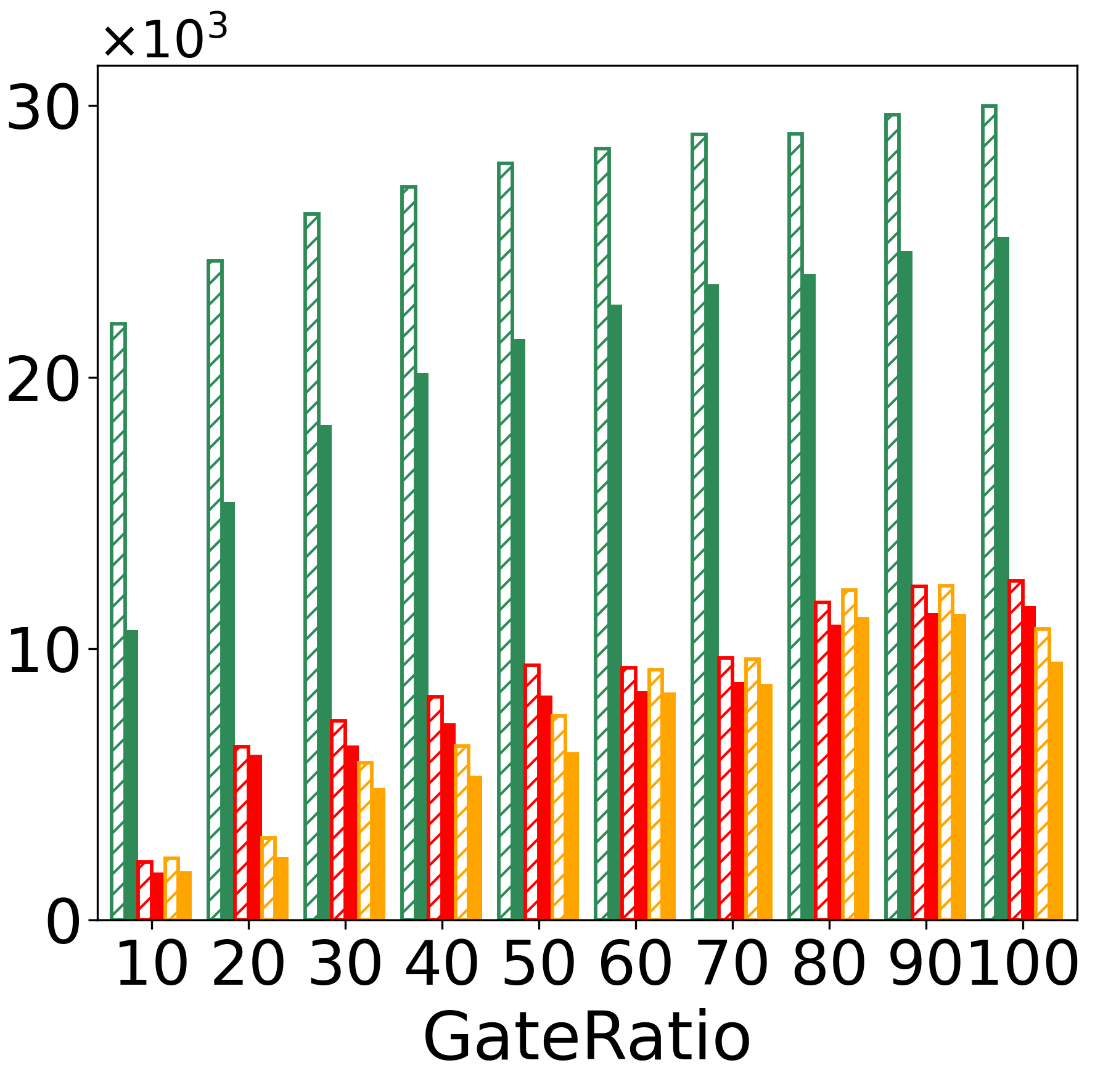}
\caption{}
\label{fig:VarygateRatioCost}
\end{subfigure}
\begin{subfigure}{0.162939\linewidth}
\centering
\includegraphics[width=\linewidth]{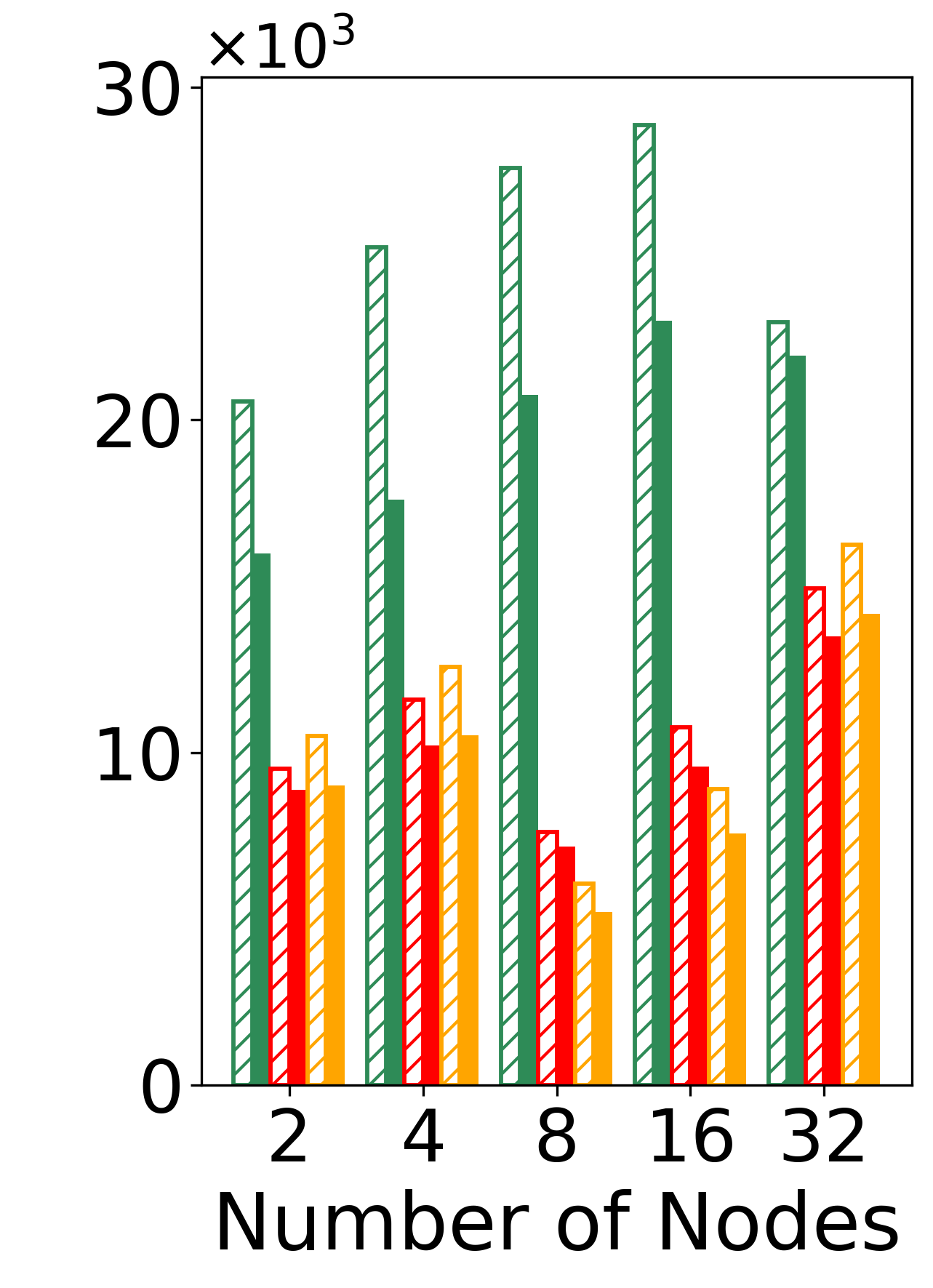}
\caption{}
\label{fig:VaryNodesCost}
\end{subfigure}
\begin{subfigure}{0.122173\linewidth}
\centering
\includegraphics[width=\linewidth]{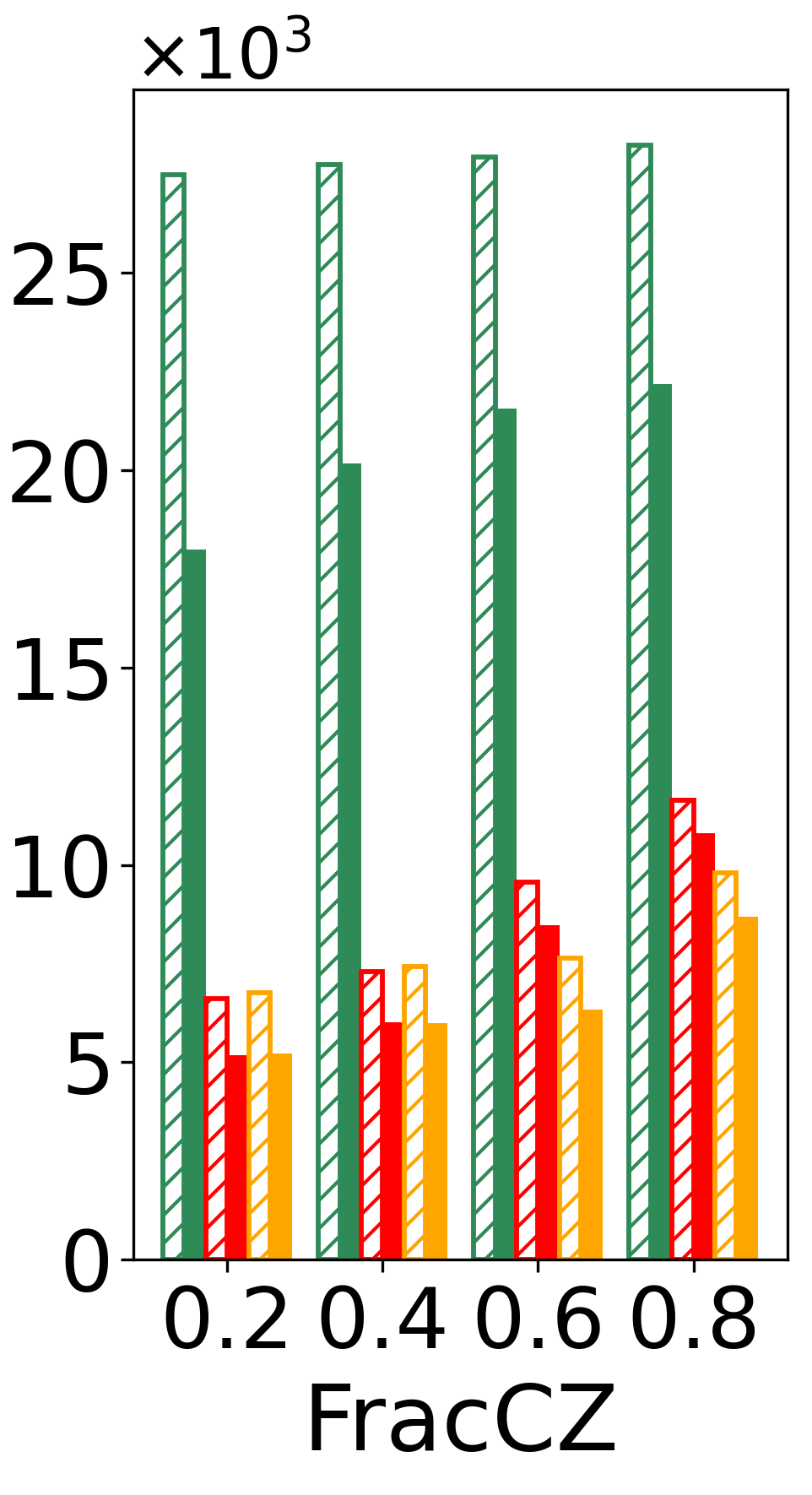}
\caption{}
\label{fig:VaryFracCNOTCost}
\end{subfigure}
\begin{subfigure}{0.142239\linewidth}
\centering
\includegraphics[width=\linewidth]{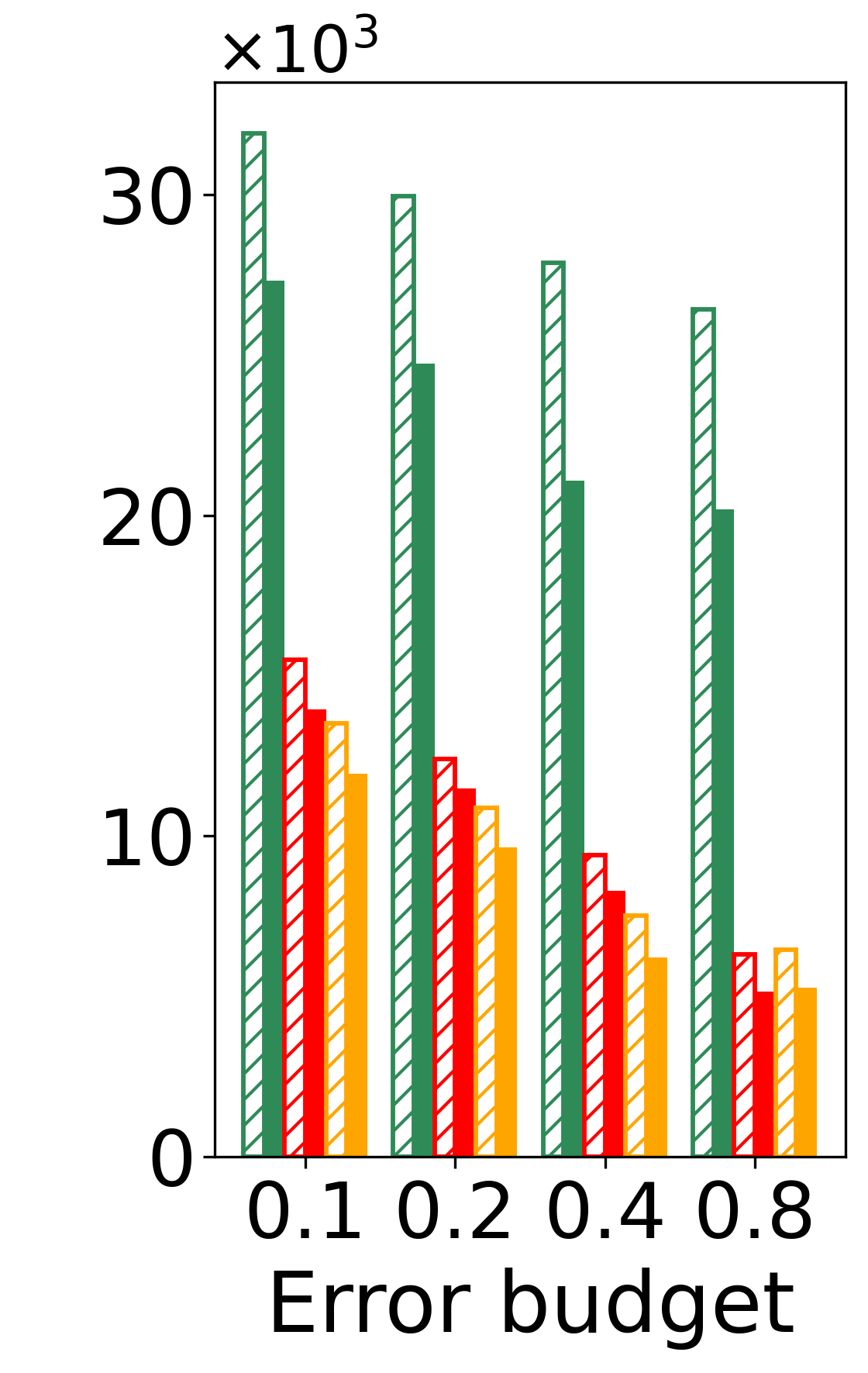}
\caption{}
\label{fig:VaryErrorCost}
\end{subfigure}
\caption{\textbf{Performance on synthetic circuits
(single-qubit variant).}
Mean time-averaged physical-qubit occupancy over eight
network draws for idle-aware static (hatched) and dynamic
(solid) allocations. From left to right, panels vary
qubit count, gates per qubit, processor count,
binary-gate fraction, and error budget.}
\label{fig:cnot}
\Description{Five grouped bar charts compare BPF,
DPF, and BCF. BPF has the largest mean occupancy,
while DPF and BCF use fewer physical qubits.
Occupancy generally increases with qubit count,
gates per qubit, and binary-gate fraction, and
decreases as the error budget increases.
The processor-count trend is nonmonotonic.
Dynamic bars are no higher than their corresponding
static bars.}
\end{figure*}

\begin{figure*}[t]
\cfloatblue
\begin{subfigure}{\textwidth}
    \centering
    \includegraphics[width=0.92\textwidth]{figs_dyn/DYN_LABEL_ONLY.png}
\end{subfigure}
\begin{subfigure}{0.33\linewidth}
\centering
\includegraphics[width=\linewidth]{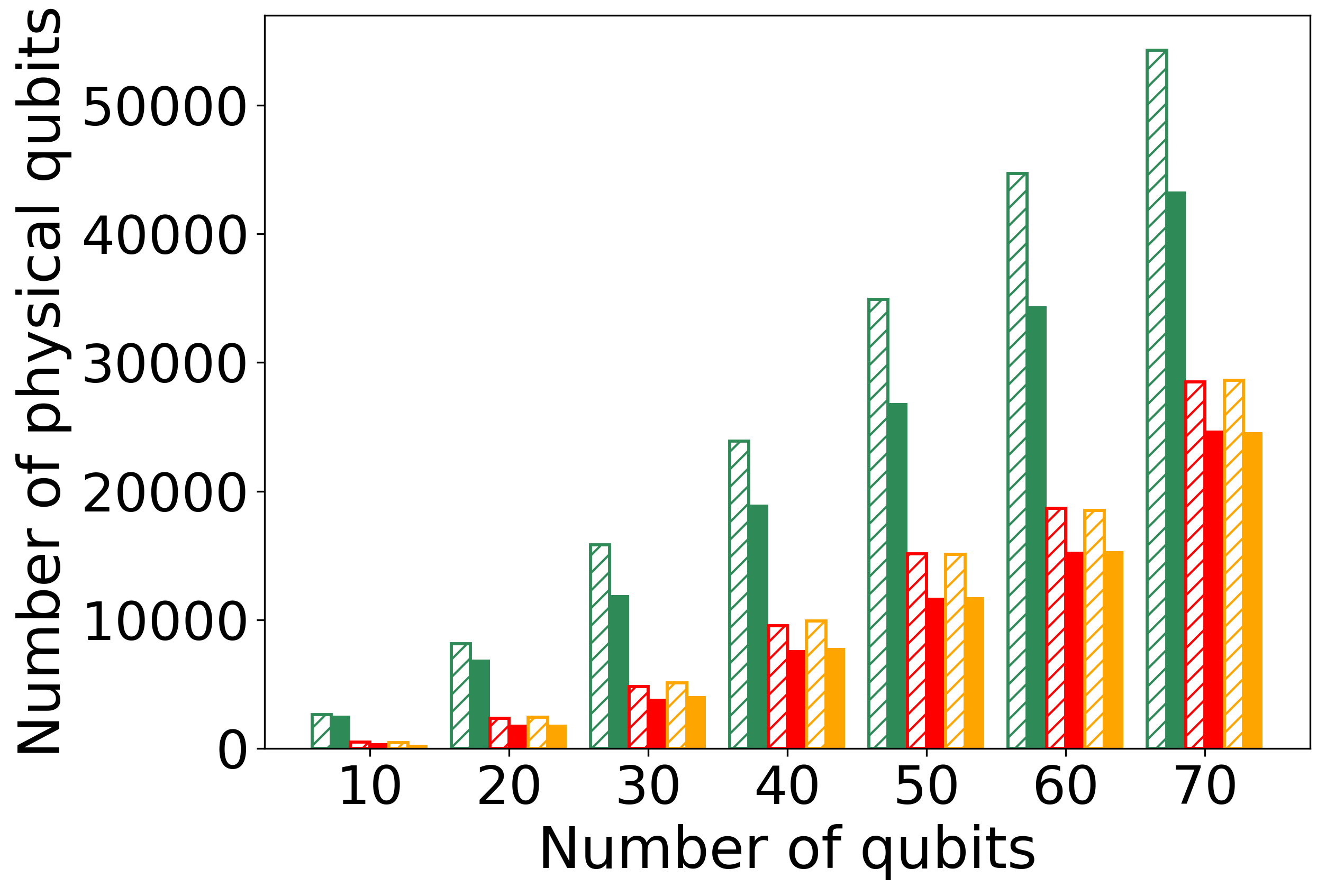}
\caption{}
\label{fig:QFTCost}
\end{subfigure}
\begin{subfigure}{0.33\linewidth}
\centering
\includegraphics[width=\linewidth]{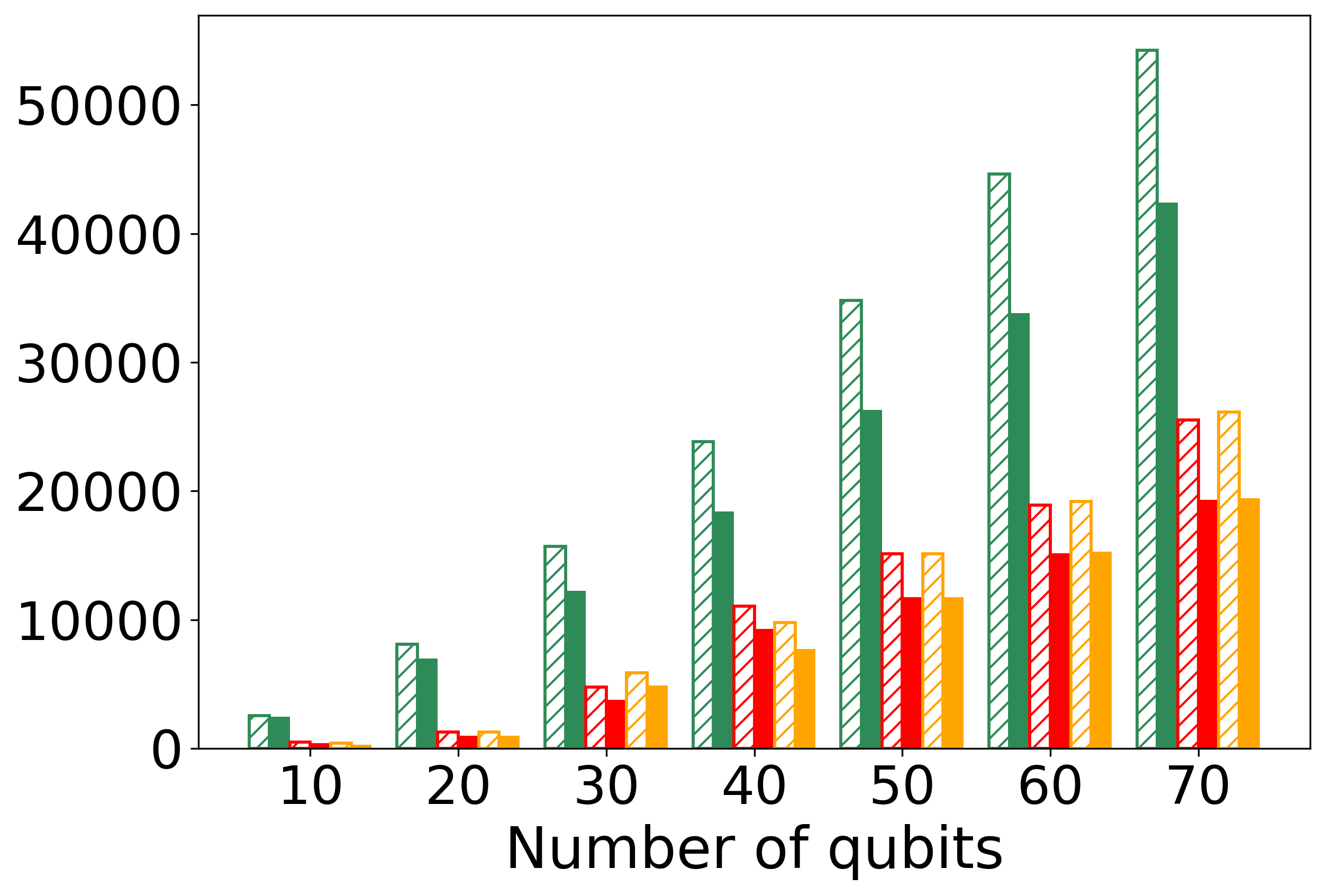}
\caption{}
\label{fig:QPECost}
\end{subfigure}
\begin{subfigure}{0.33\linewidth}
\centering
\includegraphics[width=\linewidth]{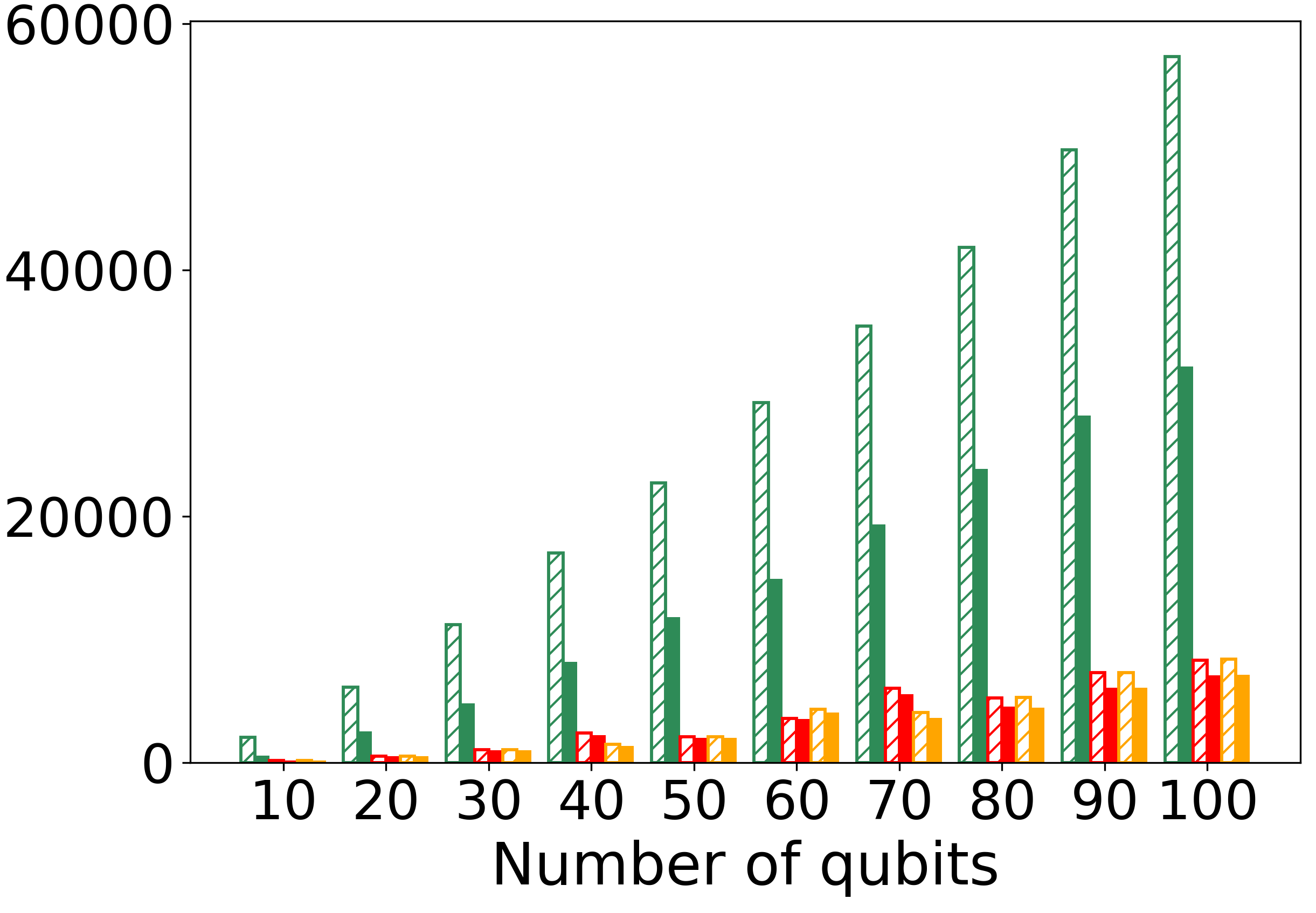}
\caption{}
\label{fig:GHZCost}
\end{subfigure}
\caption{\textbf{Performance on benchmark circuits
(single-qubit variant).}
Mean time-averaged physical-qubit occupancy over eight
network draws for idle-aware static (hatched) and dynamic
(solid) allocations. From left to right, panels show
QFT, QPE, and GHZ circuits as qubit count varies.}
\label{fig:bench}
\Description{Three grouped bar charts show occupancy
against qubit count for QFT, QPE, and GHZ circuits.
BPF has the largest occupancy in both static and
dynamic settings. DPF and BCF have similar, lower
footprints. Occupancy generally grows with circuit
size. The GHZ panel shows a particularly large
separation between static and dynamic BPF,
while the DPF and BCF bars remain much closer.}
\end{figure*}

\cblue
\para{Single-Qubit Allocation.}
Figs.~\ref{fig:cnot} and~\ref{fig:bench} compare static
and dynamic single-qubit allocations.
\cheap\ provides the basis for the special-case
optimality analysis in Section~\ref{sec:proofs}.
In the evaluated setting, which includes
placement-dependent communication and idle exposure,
\dpf\ and \bcf\ achieve lower mean occupancies than
\cheap\ at every plotted setting, for both static
and dynamic allocations.
Their results are generally similar on the benchmark
circuits, with more pronounced differences in some
synthetic sweeps, where \bcf\ more often yields
lower occupancy.

The strongest benchmark improvement occurs for \cheap\
on GHZ circuits: dynamic adaptation reduces occupancy
by $51.1\%$ on average, compared with $6.6\%$ for \dpf\
and $7.0\%$ for \bcf.
These reductions are measured against each algorithm's
corresponding idle-aware static reference
(Table~\ref{tab:resource-summary-single}).
Across all $576$ benchmark configurations, the mean
occupancy reduction is $20.2\%$.
Averaged across the three algorithms, reductions are
$18.8\%$ for QFT, $19.7\%$ for QPE, and $21.6\%$ for GHZ.

Across the $3192$ synthetic configurations, mean occupancy
decreases by $16.8\%$.
Occupancy generally increases with qubit count and gates
per qubit: more qubits require additional encoding resources,
while greater gate exposure can require larger code distances
under the same error budget.
A higher binary-gate fraction also increases occupancy,
consistent with greater communication-related error exposure.
Conversely, a larger error budget permits smaller code
distances and reduces occupancy.
The processor-count trend is nonmonotonic: additional
processors provide more placement choices but divide the
fixed nominal capacity pool among more processors.
Variation among sampled networks also affects this trend.

\softpara{Dynamic Occupancy Savings Beyond Static Optimization.}
We test whether dynamic adaptation improves on
jointly optimized static placements and code distances
using $27$ configurations of $10$-qubit QFT, QPE,
and GHZ circuits on three processors.
We solve a mixed-integer linear program (MILP)
and combine solver lower bounds with independent
feasibility checks to certify all $27$ static
optima with zero remaining numerical optimality
gap. Appendix~\ref{app:exact-static-setup} gives
the formulation and experimental settings.

Each optimum initializes the dynamic framework at
$(T,K,h)=(5,4,1)$ and $\epsilon=0.4$, serving as
its fallback and provisioning ceiling.
Every returned schedule is independently checked,
including its transition exposure.
Table~\ref{tab:placement-comparison} shows improvements
in $13$ configurations and a mean occupancy reduction
of $1.24\%$, including unchanged returns.
The improving schedules change during execution,
demonstrating savings beyond static placement and
distance optimization under the adopted model.

Of the $14$ unchanged configurations, three attain
the footprint floor of $180$ physical qubits.
For the remaining eleven, the bounded dynamic search
finds no feasible improvement and retains the
certified static optimum.

\begin{table}[t]
\cfloatblue
\centering
\small
\setlength{\tabcolsep}{4pt}
\caption{Single-qubit time-averaged occupancy reductions
relative to certified joint static optima.
Mean reductions include all tested configurations,
including unchanged static returns.}
\label{tab:placement-comparison}
\begin{tabular}{@{}lcr@{}}
\toprule
Circuit & Improved / tested &
\shortstack{Mean occupancy\\reduction (\%)} \\
\midrule
QFT & $7/9$ & 1.37 \\
QPE & $2/9$ & 0.27 \\
GHZ & $4/9$ & 2.08 \\
\midrule
All & $13/27$ & 1.24 \\
\bottomrule
\end{tabular}
\end{table}

\begin{figure*}[t]
\cfloatblue
\begin{subfigure}{\textwidth}
    \centering
    \includegraphics[width=0.92\textwidth]{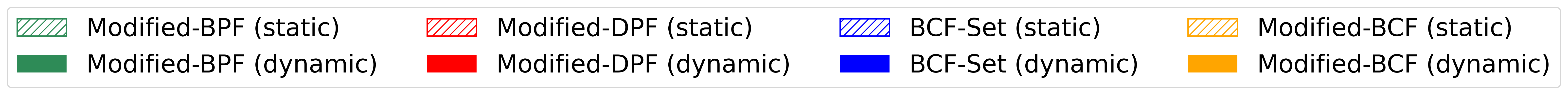}
\end{subfigure}
\begin{subfigure}{0.363\linewidth}
\centering
\includegraphics[width=\linewidth]{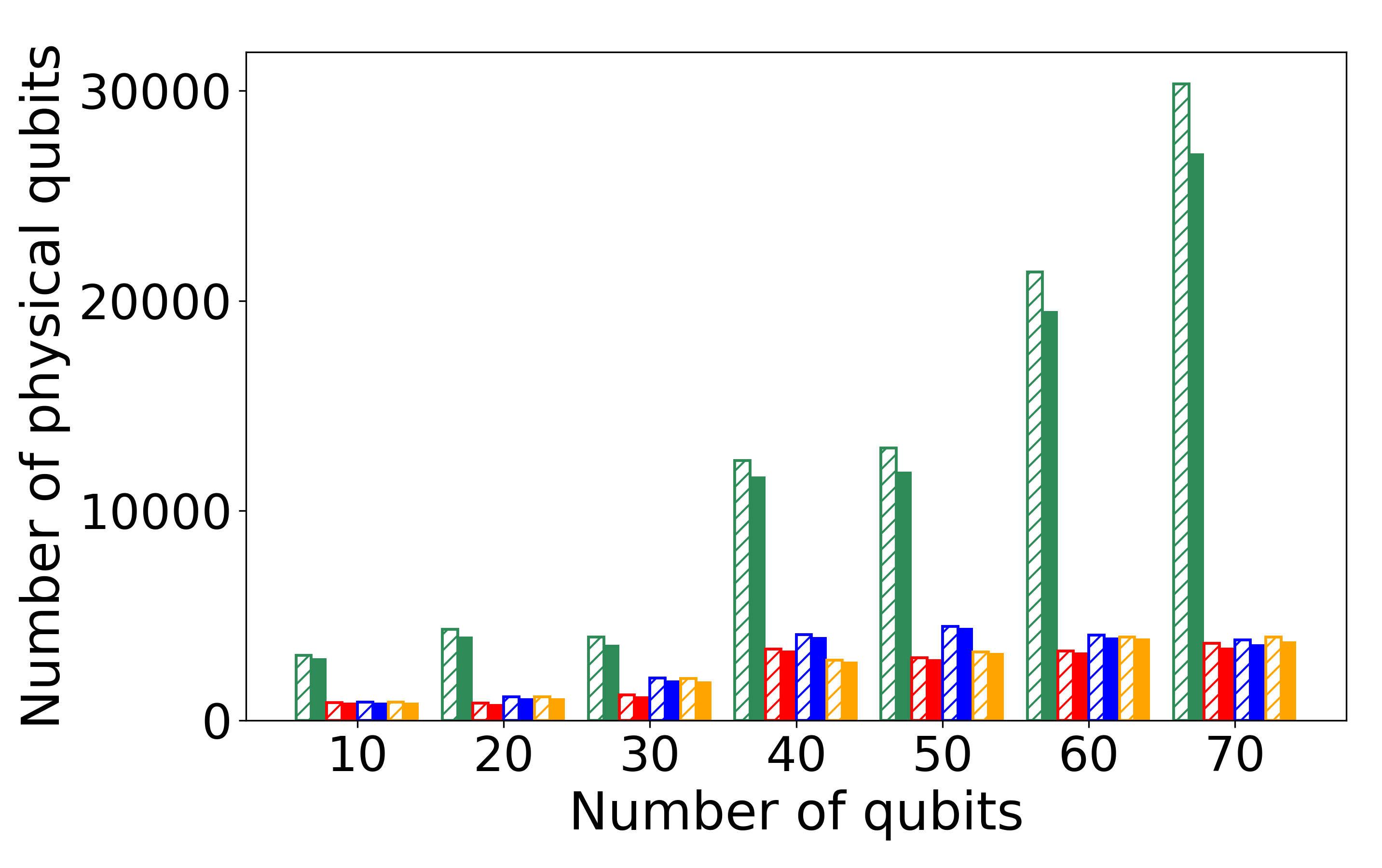}
\caption{}
\label{fig:MultiQFTQubits}
\end{subfigure}
\begin{subfigure}{0.304\linewidth}
\centering
\includegraphics[width=\linewidth]{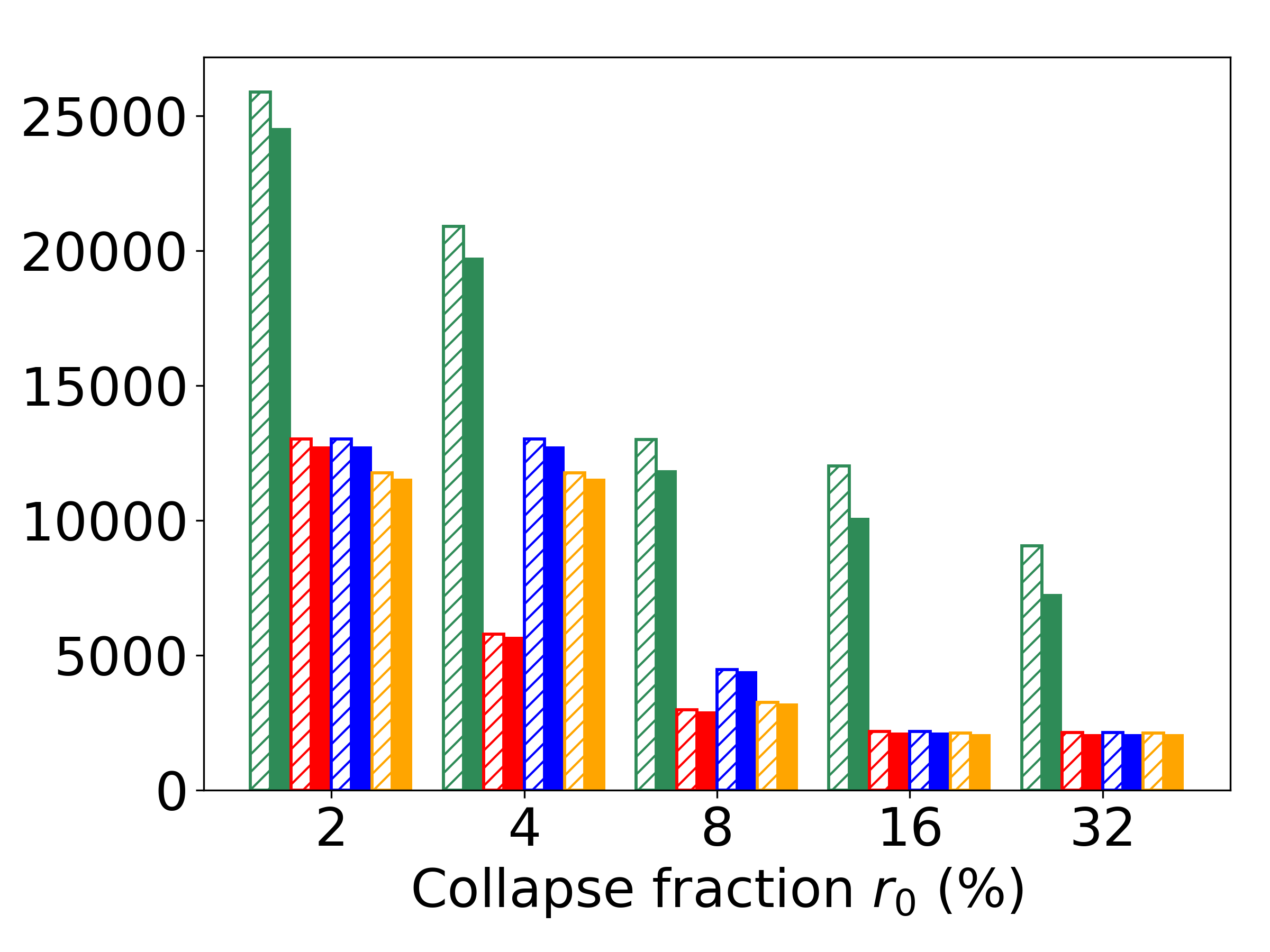}
\caption{}
\label{fig:MultiQFTRisk}
\end{subfigure}
\begin{subfigure}{0.304\linewidth}
\centering
\includegraphics[width=\linewidth]{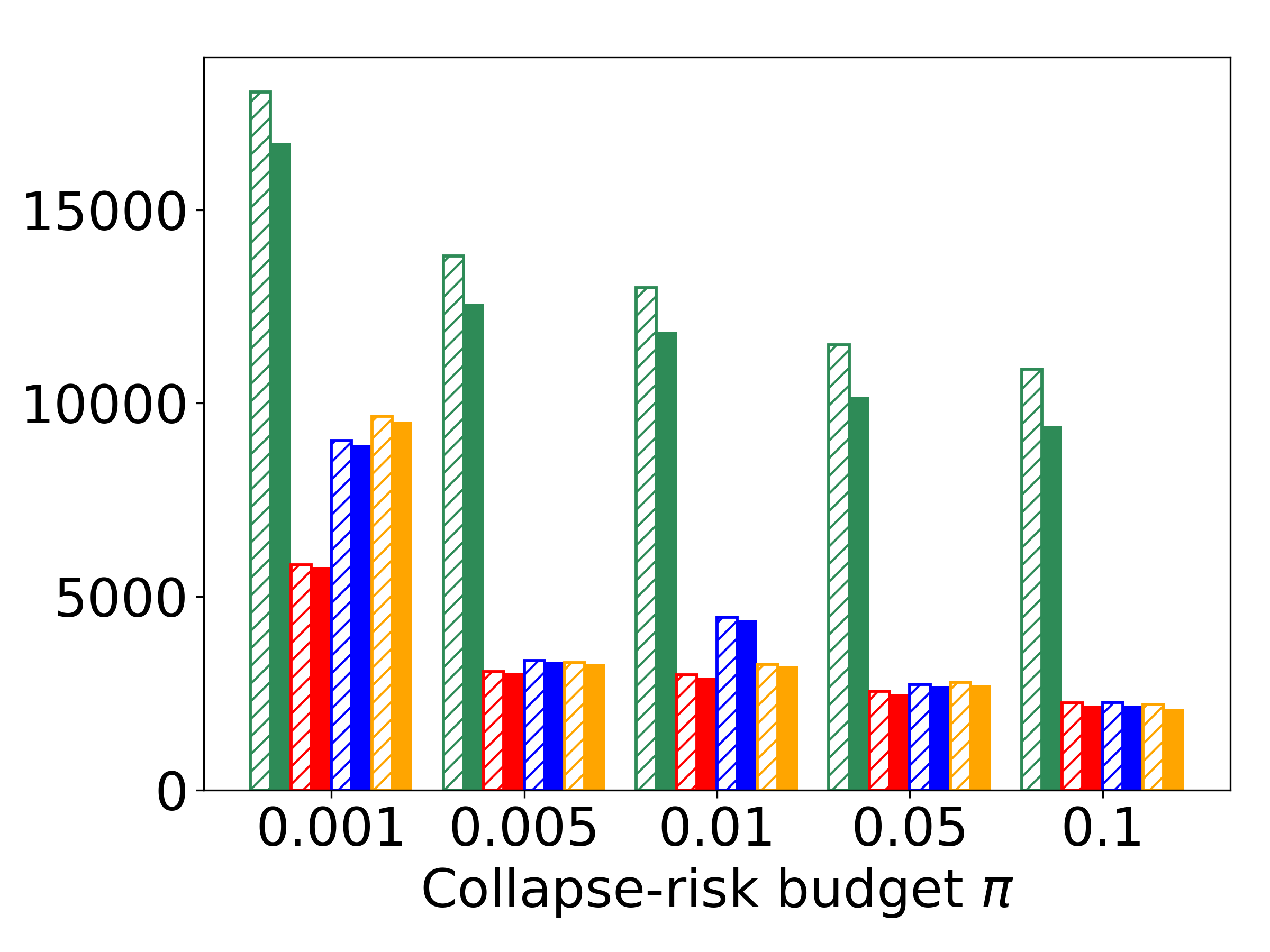}
\caption{}
\label{fig:MultiQFTProb}
\end{subfigure}
\caption{\textbf{Performance on QFT circuits
(multi-qubit variant).}
Mean time-averaged physical-qubit occupancy over eight
network draws for idle-aware static (hatched) and dynamic
(solid) block allocations. From left to right, panels vary
qubit count, collapse fraction $r_0$, and
collapse-risk budget $\pi$.}
\label{fig:multi}
\Description{Three grouped bar charts compare
Modified-BPF, Modified-DPF, BCF-Set, and Modified-BCF
on QFT circuits. Modified-BPF has the largest occupancy
and the most visible static-to-dynamic reductions.
The other algorithms generally have similar, lower
footprints. Occupancy grows with qubit count and
generally falls as the collapse fraction increases.
The collapse-risk budget sweep includes nonmonotonic
changes, particularly for BCF-Set.}
\end{figure*}

\cblue
\para{Multi-Qubit Allocation.}
Fig.~\ref{fig:multi} compares static and dynamic block
allocations on QFT circuits as qubit count, collapse
fraction $r_0$, and collapse-risk budget $\pi$ vary. Occupancy generally increases with qubit count as more
logical qubits require encoding resources.
Increasing $r_0$ or $\pi$ relaxes the collapse-risk
requirements and generally lowers occupancy.
Modified-\cheap\ has the highest mean occupancy at every
plotted setting in both static and dynamic configurations.
Modified-\dpf, Modified-\bcf, and \multi\ achieve lower
occupancies, with their relative ordering varying
across settings.

The strongest mean benchmark reduction is $13.9\%$ for
Modified-\cheap\ on QPE circuits.
Modified-\cheap\ also achieves mean reductions of $12.0\%$
on QFT and $8.9\%$ on GHZ, relative to its corresponding
idle-aware static references
(Table~\ref{tab:resource-summary-multi}).
Across all $672$ benchmark configurations at the default
risk settings, the mean occupancy reduction is $5.9\%$.
Averaged across the four algorithms, reductions are
$6.2\%$ for QFT, $6.6\%$ for QPE, and $4.9\%$ for GHZ.
In an additional control, we initialize the unchanged
dynamic framework with constant allocations improved
by a bounded search. Across the same benchmark
configurations, mean occupancy decreases by a further
$3.53\%$ relative to these improved references.
This average includes unchanged returns and five
outputs that provide further constant improvements
(Appendix~\ref{app:improved-constant}).

\begin{table}[t]
\cfloatblue
\centering
\small
\setlength{\tabcolsep}{3pt}
\caption{Mean multi-qubit resource reductions (\%) relative
to each algorithm's idle-aware static reference at
$r_0=0.08$ and $\pi=0.01$, including all benchmark sizes,
eight network draws, and static returns.
Circuit means average the four algorithms; the overall
mean averages all $672$ configurations.
Bold entries mark the largest reduction within each circuit
and metric.}
\label{tab:resource-summary-multi}
\begin{tabular}{@{}llrrr@{}}
\toprule
& & \multicolumn{3}{c}{Reduction (\%)} \\
\cmidrule(lr){3-5}
Circuit & Algorithm & Occupancy & Peak & Provisioning \\
\midrule
QFT & BPF         & \textbf{12.01} & \textbf{6.97} & \textbf{6.39} \\
    & DPF         & 3.74          & 0.00          & 0.00 \\
    & BCF-Set     & 4.37          & 0.10          & 0.08 \\
    & BCF         & 4.60          & 0.08          & 0.08 \\
\cmidrule(lr){2-5}
    & \emph{Mean} & 6.18          & 1.79          & 1.64 \\
\cmidrule(lr){2-5}
\addlinespace[4pt]
QPE & BPF         & \textbf{13.86} & \textbf{9.19} & \textbf{8.22} \\
    & DPF         & 4.10          & 0.00          & 0.00 \\
    & BCF-Set     & 4.10          & 0.00          & 0.00 \\
    & BCF         & 4.33          & 0.01          & 0.00 \\
\cmidrule(lr){2-5}
    & \emph{Mean} & 6.60          & 2.30          & 2.05 \\
\cmidrule(lr){2-5}
\addlinespace[4pt]
GHZ & BPF         & \textbf{8.88} & \textbf{5.85} & \textbf{3.45} \\
    & DPF         & 1.70         & 0.06          & 0.00 \\
    & BCF-Set     & 2.60         & 0.06          & 0.00 \\
    & BCF         & 6.40         & 1.93          & 1.87 \\
\cmidrule(lr){2-5}
    & \emph{Mean} & 4.89         & 1.98          & 1.33 \\
\cmidrule(lr){2-5}
\addlinespace[4pt]
\multicolumn{2}{@{}l}{Overall mean}
                  & 5.89         & 2.02          & 1.67 \\
\bottomrule
\end{tabular}

\smallskip
\begin{minipage}{\linewidth}
\footnotesize
BPF, DPF, and BCF denote their modified multi-qubit variants.
\end{minipage}
\end{table}

\cblue
\para{Ablation Study: Contributions to Occupancy Reduction.}
We evaluate all four combinations of re-encoding and
re-mapping using the same $576$ single-qubit and $672$
multi-qubit benchmark configurations as
Tables~\ref{tab:resource-summary-single}
and~\ref{tab:resource-summary-multi}.
Each variant retains its operating point, final idle-aware
static references, and feasibility checks.
Re-encoding alone preserves processor assignments,
whereas re-mapping includes the encoding adjustments
associated with placement changes.
Multi-qubit block memberships remain fixed.

Table~\ref{tab:components} reports Shapley
values~\cite{shapley1953value}, which average each mechanism's
marginal occupancy reduction over the two orders of inclusion.
Contributions are normalized by each configuration's
static-reference occupancy before averaging across
algorithms, benchmark sizes, and network draws.
All static returns and any negative contributions remain
included. The contributions sum to the total reductions
reported in the resource-summary tables.

Re-encoding is the larger contributor in every
circuit-level average for both encoding variants.
Pooling all configurations, it accounts for $93.3\%$
of the single-qubit reduction and $82.5\%$ of the
multi-qubit reduction.
Re-mapping provides the remaining contribution, with
its importance varying across algorithms and circuits.
For example, in multi-qubit BPF on GHZ, re-mapping
contributes $5.11$ percentage points of the total
$8.88\%$ occupancy reduction, exceeding the
$3.77$ percentage points attributed to re-encoding.

\begin{table}[t]
\cfloatblue
\centering
\small
\setlength{\tabcolsep}{3pt}
\caption{Mean Shapley contributions to occupancy reduction
in percentage points relative to each algorithm's final
idle-aware static reference. Circuit means include all
algorithms, benchmark sizes, eight network draws, and
static returns. Total reductions are expressed as
percentages and calculated before rounding.}
\label{tab:components}
\begin{tabular}{@{}lrrr@{\hspace{8pt}}rrr@{}}
\toprule
& \multicolumn{3}{c}{Single-qubit}
& \multicolumn{3}{c}{Multi-qubit} \\
\cmidrule(lr){2-4}\cmidrule(lr){5-7}
Mechanism & QFT & QPE & GHZ & QFT & QPE & GHZ \\
\midrule
Re-encoding
  & 17.58 & 17.80 & 20.54 & 5.52 & 5.77 & 3.30 \\
Re-mapping
  &  1.26 &  1.91 &  1.03 & 0.66 & 0.83 & 1.60 \\
\midrule
Total reduction
  & 18.84 & 19.71 & 21.58 & 6.18 & 6.60 & 4.89 \\
\bottomrule
\end{tabular}
\end{table}
\cblue
\para{Peak-Resource Requirements and Execution Costs.}
Across the single- and multi-qubit benchmarks, mean
network-peak reductions are $17.6\%$ and $2.0\%$,
respectively, while mean steady-provisioning reductions
are $15.2\%$ and $1.7\%$
(Tables~\ref{tab:resource-summary-single}
and~\ref{tab:resource-summary-multi}).
Neither measure exceeds the corresponding idle-aware
static reference in any benchmark configuration.

Relative to the corresponding idle-aware static
references, mean total execution duration decreases
by $11.4\%$ and $3.5\%$ for single- and multi-qubit
allocation, respectively. Under our timing model,
smaller code distances shorten gate execution,
outweighing the added transition delays on average.
Mean qubit-time volume decreases by $27.5\%$ and
$8.6\%$, respectively. Duration increases in $1/576$
single-qubit and $21/672$ multi-qubit configurations,
with every increase below $0.8\%$; qubit-time volume
never exceeds its static reference in either
benchmark set.

\softpara{Finite Capacity and Model Sensitivity.}
In a separate finite-capacity control, all $16$
processors, including the overflow processor, have
capacity $\lfloor400|\mathcal{Q}|/16\rfloor$ physical
qubits. Mean occupancy reductions are $14.13\%$
for single-qubit and $5.98\%$ for multi-qubit
allocation among configurations with certified
static references, including unchanged returns
(Appendix~\ref{app:overflow-finite}).
Mean occupancy savings also remain positive in
the matched risk-model comparisons and when both
transition coefficients are quadrupled
(Appendices~\ref{app:risk-sensitivity}
and~\ref{app:transition-sensitivity}).

\para{Cases Retaining the Static Reference.}
The framework retains the static reference in $97/576$
($16.8\%$) single-qubit and $230/672$ ($34.2\%$)
multi-qubit benchmark configurations.
Of the single-qubit returns, $92$ ($94.8\%$) already
encode every qubit at the minimum distance $d=3$.
Similarly, $88$ multi-qubit returns attain the
minimum footprint for their fixed block memberships.
These cases leave no further occupancy reduction
under the adopted footprint models.

For the remaining five single-qubit returns, all
tested single-qubit, single-window distance reductions
violate the total error budget.
For the $142$ multi-qubit returns above the footprint
floor, no tested block-distance reduction passes
all feasibility checks, primarily because it does
not pass lifetime-risk certification.
This finding is limited to the tested neighborhood
and does not establish global optimality.

\para{Offline Optimization and Deployment Considerations.}
The framework could serve as an offline allocation
optimizer within a quantum compiler, complementing
the stages discussed in Section~\ref{sec:related}.
The backend would implement the selected distance
changes and whole-qubit or whole-block transfers
at the planned window boundaries.
Their durations, error exposures, and temporary
resource requirements would depend on the target
architecture and code family.
Optimization adds to compilation time and is not
performed during circuit execution.
The schedule can be reused while the circuit and
device parameters remain applicable.

\cblack

%% file: 9-Conclusion.tex
\section{Conclusion and Future Work}
\label{sec:conclusion}

We introduced a systematic framework for physical resource optimization in
fault-tolerant distributed quantum computing. We developed a suite of
algorithms, including the \cheap\ approach, which yields optimal solutions
for several hardware-specific cases. We also showed that multi-qubit block
encodings introduce additional complexities that require density-aware
optimization.

\cblue
Building on the static framework, \cblue
we introduced a size-aware block-collapse model that bounds
circuit-wide risk under the stated failure assumptions.
Our dynamic extensions adapt code distances and placements
across execution windows. The evaluation shows reductions
in mean physical-qubit occupancy.
Future work will explore joint code selection, protection,
and placement, including decoding and code-conversion
costs. We will also investigate online replanning under
changing device or link conditions, with bounded latency
and checks against the remaining reliability budget and
processor capacities.
\cblack

%% file: Appendix-Evaluation.tex
\cblue
\section{Additional Proofs and Risk-Model Details}
\label{app:proofs}

This appendix establishes the complexity of static
\eadqc, provides the deferred proofs, and develops
the block-risk model from individual logical-qubit
failure probabilities to the circuit-level guarantee.

\subsection{NP-Hardness of Static EA-DQC}
\label{app:ea-hardness}

\softpara{Proof Strategy.}
We prove that static \eadqc\ is NP-hard using
a restricted form of GAP that can be represented
under the adopted footprint and gate-error model.
In this form, each job's assignment cost equals
its resource consumption, and both are independent
of the assigned processor.
Because restricting GAP does not automatically
preserve its hardness, we first establish
NP-hardness of this restricted form through
a reduction from \textsc{3-Partition}, then
reduce it to static \eadqc.

\softpara{Model Assumptions.}
For the reduction, we use the surface-code model
with footprint $2d_q^2$ and odd distances
$3\le d_q\le d_{\max}$, where $d_{\max}\ge3$
is any fixed odd integer.
Placements and distances remain fixed throughout
execution.
For a binary gate with equal operand distance $d$,
we instantiate \eqref{eqn:surface} as the
whole-gate error proxy
\[
e(\zeta,d)=C(\zeta/\tau)^{(d+1)/2},
\]
where $0<C\le1$ and $0<\tau\le1$ are fixed rational
constants, and $\zeta$ is the gate's effective
physical error rate.
Let $p_i$ denote the native binary-gate PER of
processor $P_i$. We use $\zeta=p_i$ for a local
gate and $\zeta=p_i+p_k+\chi_{ik}^{10}$ for a
remote gate between $P_i$ and $P_k$, where
$\chi_{ik}$ is the channel-error parameter.
We retain these local and remote contributions
in the additive accounting of
\eqref{eq:error_static}, which counts each
binary gate once through its two half-shares.
The network size, finite processor capacities,
rational noise parameters, and global error budget
are input data.
This result uses the static gate-error model,
without idle or transition exposure.

\begin{thm-w-prf}
\label{thm:ea-hardness}
The decision version of static \eadqc\ is NP-hard
under the stated surface-code footprint and
gate-error model.
The input includes a bound $F_0$ on total physical
footprint. The task is to determine whether an
allocation satisfies this bound and all error
and capacity constraints.
The result holds for instances with identical
processor error rates, equal finite capacities,
and a circuit interaction graph consisting of
disjoint paths.
\end{thm-w-prf}

\begin{prf}
We establish the claim in two stages.

\para{Restricted GAP Hardness.}
We establish the hardness of this restricted
assignment problem through a reduction from
\textsc{3-Partition}~\cite{GareyJohnson1979}.
Its strong NP-completeness allows us to restrict
the integer values to a polynomial bound in the
number of elements. This bound ensures that the
number of logical qubits introduced in the
subsequent \eadqc\ construction remains polynomial.

\softpara{Source Instance.}
Consider such an instance with $n=3m$ positive
integers $a_1,\ldots,a_n$ and a target $B$,
satisfying
\[
\sum_{j=1}^{n}a_j=mB,
\qquad
B/4<a_j<B/2.
\]

\softpara{GAP Construction.}
Create $n$ jobs and $m$ processors of capacity $B$.
For every processor--job pair $(i,j)$, set both
resource consumption and assignment cost to $a_j$.
Require every job to be assigned exactly once,
and set the total assignment-cost threshold
to $mB$.
Every complete assignment has cost
$\sum_j a_j=mB$, so feasibility is the remaining
requirement.

\softpara{Correctness.}
We now show that the \textsc{3-Partition} instance
has a solution if and only if the constructed
GAP instance is feasible.

Given a valid 3-partition, assign the three jobs
in each triple to one processor. Each processor
has load $B$, and the total assignment cost is
$mB$. Thus, the assignment satisfies all GAP
constraints.

Conversely, suppose the GAP instance has a
feasible assignment. Let $L_i$ denote the total
size of the jobs assigned to processor $i$.
Since every job is assigned exactly once,
\[
L_i\le B \quad\text{for every }i,
\qquad
\sum_{i=1}^{m}L_i=\sum_{j=1}^{n}a_j=mB.
\]
The total load equals the total available
capacity, so every processor must have load
exactly $B$.
Since $a_j<B/2$, one or two jobs cannot sum
to $B$. Since $a_j>B/4$, four or more jobs
exceed $B$. Each processor therefore contains
exactly three jobs whose sizes sum to $B$,
giving a valid 3-partition.

The construction is polynomial and retains
polynomially bounded job sizes. Hence, this
restricted GAP is NP-hard.

\para{Reduction to \eadqc.}
We transform an instance of the restricted GAP
into a static \eadqc\ instance with footprint
bound $F_0$. We establish the reduction in
three steps:
\begin{enumerate}
    \item \emph{Instance Construction.}
    We construct an instance satisfying the
    stated model through the following steps:
    \begin{enumerate}[label=(\alph*)]
        \item \emph{Scaling the Instance.}
        Scale the GAP parameters while
        preserving feasibility.

        \item \emph{Circuit and Network.}
        Represent the jobs and processor
        capacities in the \eadqc\ instance.

        \item \emph{Error Parameters.}
        Choose valid noise parameters and
        a global error budget.
    \end{enumerate}

    \item \emph{Feasibility Equivalence.}
    We prove that the GAP instance is feasible
    if and only if the constructed \eadqc\
    instance admits a feasible allocation
    with total physical footprint at most $F_0$.

    \item \emph{Polynomial Time.}
    We show that the transformation can be
    computed in polynomial time.
\end{enumerate}

\softpara{1(a). Scaling the Instance.}
Each job will be represented by a path of logical
qubits. To ensure that every path contains at
least one binary gate, we double the job sizes,
assignment costs, processor capacities, and total
cost bound. We retain $a_j$ and $B$ for the scaled
sizes and capacities. This gives $a_j\ge2$ without
changing which assignments are feasible, and
all values remain polynomially bounded.

\softpara{1(b). Circuit and Network.}
For each job $j$, create $a_j$ logical qubits
$q_{j,1},\ldots,q_{j,a_j}$ and one CNOT gate
between each consecutive pair.
Retain these prescribed gates in a fixed sequence,
with no gates between different job groups.
The logical qubits are encoded individually.
The total numbers of qubits and gates are
\[
\begin{aligned}
N &= \sum_j a_j=mB,\\
G &= \sum_j(a_j-1)=N-n\ge n>0.
\end{aligned}
\]
Create a complete network of $m$ processors,
each with physical capacity $18B$, and set
the footprint threshold to $F_0=18N$.

\softpara{1(c). Error Parameters.}
Give every processor native rate
\[
p=\frac{\tau}{10(G+1)}
\]
and every link channel parameter $\chi=p$.
The local and remote effective rates are $p$
and $p_R=2p+p^{10}$, respectively.
Since $0<p<1$,
\[
0<p<p_R<3p<\tau.
\]
Thus both gate types remain below the threshold.
At distance three, define
\[
\begin{aligned}
e_L &= C(p/\tau)^2,\\
e_R &= C(p_R/\tau)^2,\\
\Delta &= e_R-e_L>0,
\end{aligned}
\]
and choose the global error budget
\[
\epsilon=G e_L+\frac{\Delta}{2}.
\]
The chosen parameters are positive and rational.
To verify that the error budget is below one,
substitute $p=\tau/[10(G+1)]$ into the local
gate-error expression:
\[
e_L=C(p/\tau)^2
=\frac{C}{100(G+1)^2}.
\]
Since $p_R<3p$, the corresponding remote error
satisfies
\[
\frac{e_R}{e_L}
=\left(\frac{p_R}{p}\right)^2<9.
\]
Thus $0<\Delta=e_R-e_L<8e_L$, and
\[
\begin{aligned}
0<\epsilon
&=G e_L+\frac{\Delta}{2}\\
&<(G+4)e_L\\
&=\frac{C(G+4)}{100(G+1)^2}\\
&\le\frac{C}{25}<1.
\end{aligned}
\]
The last inequalities follow from
$G+4\le4(G+1)^2$ and $0<C\le1$.
All parameters are computed from the instance
without knowing whether a feasible packing exists.

\softpara{2. Feasibility Equivalence.}
Every logical qubit requires at least
$2\cdot3^2=18$ physical qubits.
Consequently,
\[
F=\sum_q 2d_q^2\le F_0=18N
\]
forces $d_q=3$ for every qubit.
Thus every gate in an allocation meeting the
footprint threshold has equal operand distances;
the construction does not depend on the error
rule for unequal operand distances.

The constructed circuit contains only $G$ binary
gates. At distance three, every local gate
contributes $e_L$ and every remote gate contributes
$e_R$, because the processor and link parameters
are identical.
If $r$ gates are remote, the remaining $G-r$
gates are local. The additive accounting in
\eqref{eq:error_static} counts each binary gate
once, giving the estimated circuit error
\[
\begin{aligned}
E
&=(G-r)e_L+r e_R\\
&=G e_L+r(e_R-e_L)\\
&=G e_L+r\Delta.
\end{aligned}
\]
Thus, $G e_L$ is the error when all gates are
local, and each remote gate adds $\Delta$.
The error constraint therefore gives
\[
G e_L+r\Delta
\le G e_L+\frac{\Delta}{2}
\quad\Longrightarrow\quad
r\le\frac12.
\]
Since $r$ is a nonnegative integer, $r=0$.
Conversely, $r=0$ gives $E=G e_L<\epsilon$.

With no remote gates, the endpoints of every
consecutive pair in a path must share a processor.
Hence all qubits representing a job are colocated.
The path representing job $j$ consumes exactly
$18a_j$ physical qubits.

Given a feasible restricted GAP assignment $f$,
place every path on its job's assigned processor
and set all distances to three.
The resulting allocation has footprint $18N$,
error $G e_L<\epsilon$, and processor loads
\[
18\sum_{j:\,f(j)=i}a_j\le18B.
\]
It is therefore a feasible \eadqc\ allocation
meeting the footprint threshold.

Conversely, any feasible \eadqc\ allocation
meeting that threshold uses distance three
everywhere and colocates every path.
Assign each GAP job to its path's host processor.
Dividing each physical capacity constraint
by $18$ yields
\[
\sum_{j:\,f(j)=i}a_j\le B.
\]
Every job is assigned exactly once, and the total
assignment cost is $mB$.

\softpara{3. Polynomial Time.}
In the restricted GAP family used above, each
job size is bounded by a fixed polynomial in $n$.
The scaling in Step~1(a) preserves this property.
Hence,
\[
N=\sum_{j=1}^{n}a_j
\le n\max_j a_j
\]
is polynomial in $n$, as is $G=N-n$.
Since $m=n/3$, the complete network also has
only $O(n^2)$ links.
The qubits, gates, and network links can therefore
be generated in polynomial time in the source
input length.

The capacities and footprint bound are computed
directly from $B$ and $N$.
The noise parameters and error budget use a fixed
number of rational arithmetic operations and
fixed integer powers, with $C$ and $\tau$ fixed.
Their numerators and denominators consequently
have polynomial bit length, and their exact
values can be computed in polynomial time.

The construction therefore produces a valid
\eadqc\ instance in polynomial time.
The two feasibility implications establish that
the restricted GAP instance is feasible if and
only if this instance admits a feasible allocation
with footprint at most $F_0$.
This gives a polynomial reduction from the
NP-hard restricted GAP to static \eadqc,
proving the theorem.
\end{prf}

The theorem concerns finite capacities and rational
noise parameters supplied as input.
The experimental sampling intervals and the
capacity exemption for the overflow processor
are separate evaluation choices.

\subsection{Proof of Theorem~\ref{thm:interchange}:
Balanced Capacities}
\label{app:bpf-interchange}
\begin{restatedthm}{thm:interchange}
Let processors be ordered such that
$x_1\geq x_2\geq\cdots\geq x_k$, and suppose
$c_i=\alpha/x_i$ for every processor $P_i$.
For a feasible allocation, let $S_i$ be the qubits
assigned to $P_i$, with normalized workload
$w(S_i)=\sum_{q\in S_i}m_{qk}$.
If $x_i>x_j$ and $w(S_i)<w(S_j)$, interchanging
$S_i$ and $S_j$ preserves feasibility and strictly
decreases the total physical cost.
Consequently, every optimal allocation satisfies
$x_i>x_j\Longrightarrow w(S_i)\geq w(S_j)$.
\end{restatedthm}
\begin{prf}
By Lemma~\ref{lem:deflation}, for every qubit $q$,
\begin{equation}
    m_{qi}=\frac{m_{qk}}{x_i}.
\end{equation}
Hence, for any set $S$ of qubits, its physical cost on processor $P_i$ is
\begin{equation}
    c_i(S)=\frac{w(S)}{x_i}.
\end{equation}
Since $c_i=\alpha/x_i$, a set $S$ fits on $P_i$ if and only if
\begin{equation}
    w(S)\le\alpha.
\end{equation}
Thus, every set that is feasible on one processor is feasible on every
processor. In particular, interchanging $S_i$ and $S_j$ preserves
feasibility.

Before the interchange, the total cost contributed by the two processors is
\begin{equation}
    C=
    \frac{w(S_i)}{x_i}
    +
    \frac{w(S_j)}{x_j}.
\end{equation}
After interchanging the two sets, it becomes
\begin{equation}
    C'=
    \frac{w(S_j)}{x_i}
    +
    \frac{w(S_i)}{x_j}.
\end{equation}
Therefore,
\begin{equation}
    C'-C=
    \bigl(w(S_j)-w(S_i)\bigr)
    \left(\frac{1}{x_i}-\frac{1}{x_j}\right).
\end{equation}
Since $w(S_j)>w(S_i)$ and $x_i>x_j$, we have
$1/x_i<1/x_j$, and hence $C'-C<0$.
Thus the interchange strictly reduces the total cost, contradicting
optimality if such an inversion occurs in an optimal allocation.
\end{prf}

\subsection{Proof of Lemma~\ref{lem:domination}:
Binomial Bound}
\label{app:block-risk}

We first develop the logical-qubit failure probabilities
and block-collapse threshold used in \S\ref{sec:multi}.
Lemma~\ref{lem:domination} then provides a binomial upper
bound on the block-collapse probability under independent
qubit failures.

{\cblue
\softpara{Individual Logical-Qubit Failure Probability.}
For a fixed allocation, let $p_q(d)$ denote the
probability, under the adopted risk model, that
logical qubit $q$ encoded at distance $d$ experiences
at least one logical failure during execution.
Let $\mathcal{E}(q)$ contain its gate and idle
exposure sources.
For each source $e$, let $\nu_e$ be its duration
in QEC cycles and $\per_e$ its effective physical-error
parameter, following Section~\ref{sec:dyn-single}.
Gate durations and rates are evaluated for the
allocation under consideration; idle exposure uses
the host processor's physical error rate.

We use the per-cycle error estimate
$E_L^{\mathrm{cyc}}(\per_e,d)$ as the failure-event
parameter for each modeled cycle.
Assuming independent exposure events within a
qubit's history gives
\begin{equation}
\label{eq:block_logical_failure}
p_q(d)
=
1-\prod_{e\in\mathcal{E}(q)}
\bigl(1-E_L^{\mathrm{cyc}}(\per_e,d)\bigr)^{\nu_e}.
\end{equation}
For a binary gate, each operand accumulates its own
per-cycle error over the full gate duration.
The default model additionally assumes independence
between different qubits' failure histories.
These assumptions specify the risk model; they are
not derived from a joint physical fault model for
a shared gate or encoding block.

The circuit-error estimate aggregates exposure
contributions additively, whereas the collapse-risk
calculation considers the number of distinct qubits
that experience at least one failure.
Both calculations use the adopted exposure and
error-rate models.
Equation~\eqref{eq:qfail-window} extends the risk
calculation to window-specific encodings and
transition operations.
}

\softpara{Block Collapse Event and Threshold.}
Consider a block $B$ of $k=|B|$ logical qubits at a
common distance $d$.
Let $Y_q=1$ if qubit $q$ experiences at least one logical
failure during execution, and $Y_q=0$ otherwise.
Then $\Pr(Y_q=1)=p_q(d)$, and
\[
X_B=\sum_{q\in B}Y_q
\]
counts the distinct failed qubits in the block.

For a prescribed collapse fraction $0<r(k)\leq r_0$,
a block collapse occurs when
\[
X_B\geq\theta(k),
\qquad
\theta(k)=\lceil kr(k)\rceil.
\]
We use the size-dependent rule
\begin{equation}
\label{eq:size_aware_threshold}
r(k)=r_0\min\left\{
1,\left(\frac{k_{\mathrm{crit}}}{k}\right)^{1-\xi}
\right\},
\end{equation}
where $k_{\mathrm{crit}}\geq1$ and $0\leq\xi\leq1$.
For $k\leq k_{\mathrm{crit}}$, the collapse fraction
equals $r_0$. For larger blocks,
\[
kr(k)=r_0k_{\mathrm{crit}}^{1-\xi}k^\xi.
\]
Thus, when $\xi<1$, the unrounded threshold grows
sublinearly with block size.
Setting $\xi=1$ recovers the fixed-fraction rule.
The condition $r(k)\leq r_0$ holds throughout.

\softpara{Binomial Bound.}
Under independent qubit failures, $X_B$ has a
Poisson--binomial distribution with probabilities
$\{p_q(d):q\in B\}$.
Lemma~\ref{lem:domination} bounds its tail using
$p_B(d)=\max_{q\in B}p_q(d)$.

\begin{restatedlem}{lem:domination}
Let $B$ be a block of $k$ logical qubits with
independent failure indicators
$Y_q\sim\mathrm{Bernoulli}(p_q(d))$.
Let $X_B=\sum_{q\in B}Y_q$,
$p_B(d)=\max_{q\in B}p_q(d)$, and
$\widehat{X}_B\sim\mathrm{Bin}(k,p_B(d))$.
Then
$\Pr[X_B\geq s]\leq\Pr[\widehat{X}_B\geq s]$
for every integer $s$.
\end{restatedlem}
\begin{prf}
Let $\{U_q:q\in B\}$ be independent uniform random
variables on $[0,1]$, and set
\[
Y_q=\mathbf{1}\{U_q\leq p_q(d)\},
\qquad
\widehat{Y}_q=\mathbf{1}\{U_q\leq p_B(d)\}.
\]
These variables have the required Bernoulli
distributions.
Since $p_q(d)\leq p_B(d)$,
$Y_q\leq\widehat{Y}_q$ almost surely.
Consequently,
\[
X_B\leq\widehat{X}_B
:=\sum_{q\in B}\widehat{Y}_q
\quad\text{almost surely}.
\]
The variables $\widehat{Y}_q$ are independent with
common parameter $p_B(d)$, so
$\widehat{X}_B\sim\mathrm{Bin}(k,p_B(d))$.
Therefore,
$\Pr[X_B\geq s]\leq\Pr[\widehat{X}_B\geq s]$
for every integer $s$.
\end{prf}

Applying the lemma at $s=\theta(k)$ gives
\[
\begin{aligned}
\Pr[X_B\geq\theta(k)]
&\leq\rho_B(d),\\
\rho_B(d)
&=\sum_{j=\theta(k)}^k
\binom{k}{j}p_B(d)^j
\bigl(1-p_B(d)\bigr)^{k-j}.
\end{aligned}
\]
This is the binomial tail defined in
\eqref{eq:block_collapse}.
Under independent qubit failures, it is exact when all
members have the same failure probability.
For a singleton block, $\rho_B(d)=p_B(d)$.

\subsection{Proof of Theorem~\ref{thm:risk-sound}:
Circuit-Level Risk Guarantee}
\label{app:circuit-risk}

We now connect the block-level constraints to the
circuit-level risk budget. Each block receives a share
of $\pi$ proportional to its size; the following theorem
shows that satisfying these local bounds suffices to
satisfy the circuit-level constraint.

\begin{restatedthm}{thm:risk-sound}
Let $\mathcal{B}=\{B_1,\ldots,B_M\}$ partition
$\mathcal{Q}$, with $k_j=|B_j|$ and
$X_{\mathrm{total}}=\sum_j X_{B_j}$.
Let $\theta(k)=\lceil kr(k)\rceil$, where
$0<r(k)\leq r_0$.
If every block satisfies
\[
\Pr[X_{B_j}\geq\theta(k_j)]
\leq\pi\frac{k_j}{|\mathcal{Q}|},
\]
then the circuit-level collapse risk satisfies
\[
\rho_{\mathrm{circ}}
=
\Pr\!\left[
X_{\mathrm{total}}\geq
\left\lceil r_0|\mathcal{Q}|\right\rceil
\right]
\leq\pi.
\]
\end{restatedthm}
\begin{prf}
Suppose no block collapses.
Since each $X_{B_j}$ is an integer,
\[
X_{B_j}
\leq\theta(k_j)-1
<k_jr(k_j)
\leq r_0k_j.
\]
Summing over the partition gives
$X_{\mathrm{total}}<r_0|\mathcal{Q}|$.
Hence, the circuit-level collapse event is contained
in the union of the block-collapse events.
Applying the union bound,
\[
\begin{aligned}
\rho_{\mathrm{circ}}
&\leq
\sum_{j=1}^{M}
\Pr[X_{B_j}\geq\theta(k_j)]\\
&\leq
\sum_{j=1}^{M}\pi\frac{k_j}{|\mathcal{Q}|}
=\pi.
\end{aligned}
\]
\end{prf}

The event containment and union bound require no
independence assumptions between qubit failures or
between block-collapse events.
The independence assumption enters when the binomial
model is used to certify the local probabilities.
The theorem also applies when those probabilities
are certified by another valid upper bound.

\subsection{Risk Accounting Across Execution Windows}
\label{app:dynamic-risk}

{\cblue
The dynamic framework in Section~\ref{sec:dyn-eradqc}
extends the exposure-based risk model of
Appendix~\ref{app:block-risk} across execution windows.
It uses local risk bounds to guide block encoding and
a lifetime check to verify the completed schedule under
the same modeling assumptions.
}

\softpara{Window-Level Failure Probabilities.}
For a fixed candidate schedule, let $\mathcal{S}_{q,t}$
contain the gate, idle, re-encoding and re-mapping sources acting on qubit $q$
in $W_t$ and its preceding boundary.
For each source $s$, let $\nu_s$ be its duration
in QEC cycles and $\per_s$ its effective physical-error
parameter, following Sections~\ref{sec:dyn-single}
and~\ref{sec:dyn-eradqc}.

Let $d=d_{q,t}$ be the incoming block distance and
$d_{s,q,t}(d)$ the protection distance used for source $s$.
For re-encoding,
$d_{s,q,t}(d)=\min(d_{q,t-1},d)$, and $\per_s$ is
the source processor's physical error rate.
For the other sources, $d_{s,q,t}(d)=d$.
Extending \eqref{eq:block_logical_failure} gives
\begin{equation}
\label{eq:qfail-window}
p_{q,t}(d)
=
1-\prod_{s\in\mathcal{S}_{q,t}}
\bigl(
1-E_L^{\mathrm{cyc}}(\per_s,d_{s,q,t}(d))
\bigr)^{\nu_s}.
\end{equation}
All rates and durations are evaluated for the
candidate schedule.
A gate source uses $\nu_s=\ell_{g,t}$ and the
qubit's own per-cycle error, without dividing its
exposure between operands.
Boundary operations are assigned to the incoming
window, so their exposure is counted once.

\softpara{Window-Level Risk Bounds.}
Under independent qubit failures within a block,
Lemma~\ref{lem:domination} applies to each
$B\in\mathcal{B}$ using
$p_{B,t}=\max_{q\in B}p_{q,t}(d_{B,t})$.
The resulting binomial tail $\rho_{B,t}$ bounds the
probability that at least $\theta(|B|)$ members fail
within that window, including its preceding transitions.

The shares in \eqref{eq:pisplit} sum to $\pi_t$
in each window because the fixed blocks in
$\mathcal{B}$ partition $\mathcal{Q}$.
If every block satisfies its allocated bound, then
\[
\begin{aligned}
\sum_{t=1}^{T}\sum_{B\in\mathcal{B}}\rho_{B,t}
&\leq
\sum_{t=1}^{T}\sum_{B\in\mathcal{B}}\pi_{B,t}\\
&=\sum_{t=1}^{T}\pi_t=\pi.
\end{aligned}
\]
By the union bound, the probability of at least one
block collapse in any window is therefore at most $\pi$.
This step requires no independence between blocks or
windows; independence within a block is used to obtain
the binomial bound.

\softpara{Lifetime Collapse Risk.}
For the circuit-lifetime check in \eqref{eq:lifetime},
the independent-event model across windows gives
\[
p_q^{\mathrm{life}}
=
1-\prod_{t=1}^{T}
\bigl(1-p_{q,t}(d_{q,t})\bigr).
\]
Let $X_{\mathrm{life}}$ count the distinct logical qubits
that fail during execution. A qubit is counted once
even if it fails in several windows.
Assuming independent qubit failure histories,
$X_{\mathrm{life}}$ has a Poisson--binomial distribution
with parameters $\{p_q^{\mathrm{life}}:q\in\mathcal{Q}\}$.
Its tail at $\lceil r_0|\mathcal{Q}|\rceil$ gives
$\rho_{\mathrm{life}}$ in \eqref{eq:lifetime}.
Lifetime-risk certification checks both the
circuit-level probability in \eqref{eq:lifetime}
and the sum of block-collapse bounds against $\pi$.
The latter bounds use \eqref{eq:block_collapse}
with $\max_{q\in B}p_q^{\mathrm{life}}$ for each
fixed block.

For a fixed allocation and the same exposure events,
regrouping those events into different windows leaves
the lifetime product unchanged. Thus, partitioning alone
does not change the computed lifetime risk.

\subsection{Extensions to Dependent Failures}
\label{app:dependent-failures}

The circuit-level reduction in
Theorem~\ref{thm:risk-sound} requires valid block-level
probability bounds. Independence is needed for the
binomial bound in Lemma~\ref{lem:domination}, but not
for the reduction itself. We therefore consider
alternative ways to account for dependence among
qubit failures.

\softpara{Markov Bound.}
For a block $B$ of size $k$, linearity of expectation
gives
$\mathbb{E}[X_B]=\sum_{q\in B}p_q(d)$,
regardless of dependence among its members.
Markov's inequality then yields
\begin{equation}
\label{eq:block_collapse_markov}
\begin{aligned}
\Pr[X_B\geq\theta(k)]
&\leq
\min\left\{1,
\frac{\sum_{q\in B}p_q(d)}{\theta(k)}
\right\}\\
&=: \rho_B^{\mathrm{M}}(d).
\end{aligned}
\end{equation}
Enforcing
$\rho_B^{\mathrm{M}}(d)\leq\pi |B|/|\mathcal{Q}|$
therefore preserves the guarantee of
Theorem~\ref{thm:risk-sound}.

\softpara{Common-Mode Sensitivity Model.}
We introduce a shared random factor to model dependence
among members of a block.
For a block $B$ of size $k$ in window $W_t$, write
$p_q=p_{q,t}(d_{B,t})$ and $p=\max_{q\in B}p_q$.
Let $\beta_{\mathrm{cm}}\in[0,1]$ control the shared
component.

We draw a common variable
$U_{B,t}\sim\operatorname{Unif}(0,1)$ and mutually
independent residual indicators
$V_q\sim\operatorname{Bern}((1-\beta_{\mathrm{cm}})p_q)$,
independent of $U_{B,t}$.
A qubit fails if
$U_{B,t}\le\beta_{\mathrm{cm}}p_q$ or $V_q=1$.
Its failure indicator $Y_q$ therefore satisfies
\[
\Pr[Y_q=1]
=p_q-\beta_{\mathrm{cm}}(1-\beta_{\mathrm{cm}})p_q^2
\le p_q.
\]
Thus, the exposure-based inputs remain upper bounds
on the individual failure probabilities.

Any failure caused by the shared factor implies
$U_{B,t}\le\beta_{\mathrm{cm}}p$.
Otherwise, failures arise only from the independent
residual indicators. A union bound and binomial
domination give the block-collapse bound
\begin{equation}
\label{eq:common-mode-sensitivity}
\begin{aligned}
\rho_{B,t}^{\mathrm{cm}}
&=
\min\left\{1,\,
\beta_{\mathrm{cm}}p+
\Pr[Z\geq\theta(k)]
\right\},\\
Z&\sim
\operatorname{Bin}\bigl(k,(1-\beta_{\mathrm{cm}})p\bigr).
\end{aligned}
\end{equation}
Setting $\beta_{\mathrm{cm}}=0$ recovers the default
binomial bound.
We assume independent draws of the shared factors
and residual indicators across windows.
This specifies a common-mode sensitivity model;
the bound does not cover every dependence structure.

\softpara{Lifetime Acceptance.}
Both sensitivity variants use Markov's inequality
for the distinct-qubit lifetime failure event.
Let $p_q^{\mathrm{life}}$ denote the exposure-based
lifetime probability computed in
Appendix~\ref{app:dynamic-risk}.
Under the common-mode construction above, independence
across windows ensures that this quantity remains an
upper bound on the resulting lifetime failure probability.
Consequently,
\begin{equation}
\label{eq:lifetime-markov}
\begin{aligned}
\rho_{\mathrm{life}}
&\leq
\min\left\{1,\,
\frac{\sum_{q\in\mathcal{Q}}p_q^{\mathrm{life}}}
{\lceil r_0|\mathcal{Q}|\rceil}
\right\}\\
&=: \rho_{\mathrm{life}}^{\mathrm{M}}.
\end{aligned}
\end{equation}
Acceptance requires
$\rho_{\mathrm{life}}^{\mathrm{M}}\leq\pi$.
These comparisons assess how the risk-certification
model affects the resulting occupancy savings.

{\cblue
The Markov bounds require no independence between
qubits. The sensitivity experiments retain the same
exposure-based marginal inputs; under the common-mode
construction, these inputs provide upper bounds.
Dependence across windows within a qubit's history
would require corresponding lifetime probability bounds.
}

\section{Experimental Details and Computational Cost}
\label{app:experimental-details}

\subsection{Operating-Point Selection}
\label{app:operating-points}

Table~\ref{tab:operating-sweep} reports the sweeps over
$(T,K,h)$ with the physical-model parameters and remaining
search settings fixed.
For single-qubit allocation, we consider
$T\in\{5,10,15\}$ using the benchmark circuits.
For multi-qubit allocation, we consider
$T\in\{2,3,5,7\}$.
Both sweeps use $K\in\{1,2,4\}$, $h\in\{0,1\}$,
circuit sizes of $10$, $30$, $50$, and $70$ qubits,
and all applicable allocation heuristics.
Selection uses four shared network draws from the
eight-draw benchmark evaluation.

Within each sweep, all settings use the same instances
and corresponding idle-aware static references under
the default processor-capacity policy of
Section~\ref{sec:eval}.
All outputs pass independent validation of the applicable
error, capacity, and lifetime-risk requirements.
Reported reductions average paired results over all
evaluated configurations, including static returns.

Every returned schedule satisfies the
steady-provisioning limit
$M(S)\le M(S^{\mathrm{ref}})$.
The criterion below compares operating points
using aggregate results, including network-peak
reduction; it does not replace the provisioning
constraint used during schedule optimization. After examining the completed sweeps, we adopt a common
selection criterion that balances resource savings with
the number of allocation windows.
We successively retain settings within $2$ percentage
points of the lowest static-return rate, $0.5$ percentage
points of the highest mean network-peak reduction, and
$0.5$ percentage points of the highest mean occupancy
reduction.
Each comparison uses unrounded values and only the
settings retained by the preceding criterion.
Among the remaining settings, we select the smallest $T$
and then the highest mean occupancy reduction at that
window count.
Any remaining ties favor smaller $K$, then $h$.

This criterion selects $(T,K,h)=(5,4,1)$ for single-qubit
allocation and $(7,4,1)$ for multi-qubit allocation.
The single-qubit setting achieves mean occupancy and
network-peak reductions of $20.22\%$ and $17.56\%$,
respectively, with occupancy reduction within
$0.36$ percentage points of the sweep maximum.
The multi-qubit setting achieves the highest observed
mean occupancy reduction of $5.79\%$, together with
a $2.37\%$ network-peak reduction.
These operating points remain fixed across heuristics
and circuit families unless explicitly varied.

\begin{table*}[t]
\cfloatblue
\centering
\small
\setlength{\tabcolsep}{5pt}
\caption{Complete operating-point sweeps.
Bold entries identify the adopted settings.
Peak and occupancy columns report mean paired reductions
(\%) against the corresponding idle-aware static references,
including static returns. Peak denotes network peak;
occupancy is time-weighted.}
\label{tab:operating-sweep}
\begin{tabular}{@{}crrr@{\hspace{1.5em}}crrr@{}}
\toprule
\multicolumn{4}{c}{Single-qubit allocation}
& \multicolumn{4}{c}{Multi-qubit allocation} \\
\cmidrule(lr){1-4}\cmidrule(lr){5-8}
$(T,K,h)$ & Static & \multicolumn{2}{c}{Reduction (\%)}
& $(T,K,h)$ & Static & \multicolumn{2}{c}{Reduction (\%)} \\
\cmidrule(lr){3-4}\cmidrule(lr){7-8}
& returns (\%) & Peak & Occupancy
& & returns (\%) & Peak & Occupancy \\
\midrule
$(5,1,0)$ & 15.28 & 17.09 & 19.74
& $(2,1,0)$ & 65.63 & 1.92 & 3.39 \\
$(5,1,1)$ & 15.28 & 17.17 & 19.80
& $(2,1,1)$ & 64.84 & 2.03 & 3.51 \\
$(5,2,0)$ & 15.28 & 17.17 & 19.90
& $(2,2,0)$ & 65.63 & 2.17 & 3.65 \\
$(5,2,1)$ & 15.28 & 17.36 & 20.03
& $(2,2,1)$ & 64.84 & 2.35 & 3.85 \\
$(5,4,0)$ & 15.28 & 17.31 & 20.07
& $(2,4,0)$ & 65.63 & 2.36 & 3.88 \\
$\boldsymbol{(5,4,1)}$
& \textbf{15.28} & \textbf{17.56} & \textbf{20.22}
& $(2,4,1)$ & 64.84 & 2.68 & 4.22 \\
\addlinespace[3pt]
$(10,1,0)$ & 14.58 & 17.04 & 20.12
& $(3,1,0)$ & 57.03 & 2.23 & 4.45 \\
$(10,1,1)$ & 14.58 & 17.04 & 20.15
& $(3,1,1)$ & 57.03 & 2.21 & 4.45 \\
$(10,2,0)$ & 14.58 & 17.14 & 20.30
& $(3,2,0)$ & 57.03 & 2.50 & 4.82 \\
$(10,2,1)$ & 14.58 & 17.26 & 20.43
& $(3,2,1)$ & 57.03 & 2.63 & 4.97 \\
$(10,4,0)$ & 14.58 & 17.16 & 20.40
& $(3,4,0)$ & 57.03 & 3.19 & 5.59 \\
$(10,4,1)$ & 14.58 & 17.38 & 20.58
& $(3,4,1)$ & 57.03 & 3.19 & 5.58 \\
\addlinespace[3pt]
$(15,1,0)$ & 13.89 & 16.93 & 20.17
& $(5,1,0)$ & 50.00 & 2.08 & 4.81 \\
$(15,1,1)$ & 13.89 & 16.97 & 20.23
& $(5,1,1)$ & 50.00 & 2.08 & 4.81 \\
$(15,2,0)$ & 13.89 & 16.98 & 20.35
& $(5,2,0)$ & 50.00 & 2.34 & 5.09 \\
$(15,2,1)$ & 13.89 & 17.21 & 20.53
& $(5,2,1)$ & 50.00 & 2.35 & 5.08 \\
$(15,4,0)$ & 13.89 & 16.96 & 20.40
& $(5,4,0)$ & 50.00 & 2.72 & 5.57 \\
$(15,4,1)$ & 13.89 & 17.14 & 20.58
& $(5,4,1)$ & 50.00 & 2.73 & 5.58 \\
\addlinespace[3pt]
& & & & $(7,1,0)$ & 33.59 & 1.94 & 5.28 \\
& & & & $(7,1,1)$ & 33.59 & 1.94 & 5.28 \\
& & & & $(7,2,0)$ & 33.59 & 2.10 & 5.48 \\
& & & & $(7,2,1)$ & 33.59 & 2.12 & 5.50 \\
& & & & $(7,4,0)$ & 33.59 & 2.31 & 5.73 \\
& & & & $\boldsymbol{(7,4,1)}$
& \textbf{33.59} & \textbf{2.37} & \textbf{5.79} \\
\bottomrule
\end{tabular}
\end{table*}

\subsection{Exact-Static Solver Setup}
\label{app:exact-static-setup}

The exact-static comparison uses $10$-qubit QFT,
QPE, and GHZ circuits on three processors with
$\epsilon=0.4$. Network seeds are $2026110400$,
$2026110401$, and $2026110402$, shared across
circuits and capacity settings.
The nominal capacity pools are $200|\mathcal{Q}|$,
$36|\mathcal{Q}|$, and $24|\mathcal{Q}|$ physical
qubits, yielding $27$ configurations.
Each ordinary processor receives one third of
the selected pool, rounded down.
The overflow processor remains capacity-exempt
and is included in all resource measures.
The MILP represents each qubit $q$ by binary variables
$x_{qpd}$ selecting a processor $P_p$ and an odd distance
$d\in\{3,5,\ldots,199\}$, with
$\sum_{p,d}x_{qpd}=1$.
It minimizes $\sum_{q,p,d}2d^2x_{qpd}$ and imposes
$\sum_{q,d}2d^2x_{qpd}\le c_p$ on each ordinary
processor; the overflow processor remains exempt.

For each binary gate, auxiliary variables represent
the joint choices of its operands and are linked
to their selection variables through marginal
equalities. Each joint choice fixes the effective
gate error rate, duration, and active error
contribution, making these quantities linear
expressions in the auxiliary variables.
Unary gates use the qubit selection variables
directly. Under the sequential execution model,
a qubit's idle duration is the sum of the durations
of gates in which it does not participate.
Products of idle duration and selection variables
are represented by exact linearization constraints
using valid duration bounds. The resulting active
and idle error contributions are constrained by
the circuit error budget.

We solve the MILP using HiGHS through SciPy,
with one solver thread, random seed $0$, presolve
enabled, a requested relative optimality gap of zero,
and feasibility tolerances of $10^{-9}$.

Feasible incumbents are checked against the original
error and capacity equations.
Numerical certification combines solver lower
bounds with the discrete footprint values permitted
by odd code distances.
All $27$ instances have zero remaining certified
optimality gap.

\subsection{Optimization Runtime and Memory}
\label{app:runtime-memory}

We report computational costs from the production runs for
all $576$ single-qubit and $672$ multi-qubit benchmark
configurations, including static returns.
The Python~3.9.23 implementation runs on an Apple M5
machine with $16$~GiB RAM and macOS~26.6, using
NumPy~1.26.4 and SciPy~1.13.1.
Independent configurations run in two worker processes,
with the OpenBLAS and OpenMP thread limits set to one.

Table~\ref{tab:optimizer-cost} reports per-configuration
wall times for dynamic optimization, including internal
feasibility checks. Each configuration contributes one
production measurement, recorded with two concurrent
workers. Static-reference construction, input loading,
plotting, and separate verification are excluded.

Memory is reported as the largest sampled per-worker
resident-set size (RSS), measured every $50$~ms and at
job entry and exit. This process-level measurement includes
the Python interpreter, loaded libraries, and retained
allocations.

\begin{table}[t]
\cfloatblue
\centering
\small
\setlength{\tabcolsep}{3pt}
\caption{Dynamic optimizer cost across benchmark sizes,
allocation heuristics, and all eight network draws.
$N$ is the number of configurations; P95 is the empirical
95th percentile. RSS is the largest sampled worker value
in each group. Static construction is excluded.}
\label{tab:optimizer-cost}
\begin{tabular}{@{}lrrrrr@{}}
\toprule
& & \multicolumn{3}{c}{Time (s)} & Max. RSS \\
\cmidrule(lr){3-5}
Circuit & $N$ & Median & P95 & Max. & (MiB) \\
\midrule
\multicolumn{6}{l}{\emph{Single-qubit encoding}} \\
QFT & 168 & 6.10 & 40.15 & 66.34 & 832.6 \\
QPE & 168 & 6.52 & 60.17 & 79.78 & 810.4 \\
GHZ & 240 & 0.42 &  1.84 &  2.73 & 801.5 \\
\midrule
\multicolumn{6}{l}{\emph{Multi-qubit encoding}} \\
QFT & 224 & 0.68 & 16.19 & 33.77 & 298.9 \\
QPE & 224 & 0.70 & 17.76 & 40.38 & 309.3 \\
GHZ & 224 & 0.13 &  2.27 &  4.79 & 256.0 \\
\bottomrule
\end{tabular}
\end{table}

Across all configurations, median dynamic optimizer times
are $1.28$~s and $0.44$~s for single- and multi-qubit
allocation, respectively. QFT and QPE require more
optimization time than GHZ in these measurements.
Each variant uses its own search space and operating point.

\section{Additional Experimental Results}
\label{app:additional-experiments}

\subsection{Additional Multi-Qubit Comparison}
\label{app:improved-constant}
Using the same $672$ benchmark configurations as
Table~\ref{tab:resource-summary-multi}, we further
optimize static placements and code distances
while keeping block memberships fixed.
The search starts from the original reference,
a single-window control, and up to three additional
feasible allocations extracted from saved schedules
and evaluated over the complete circuit.
It considers block relocations, exchanges of
block hosts, and individual or paired distance
adjustments.
Feasible candidates are ranked first by footprint,
with error and risk utilization breaking ties.
Each local search stops upon reaching the footprint
floor, finding no improving move, or completing
eight rounds or $4{,}000$ model evaluations,
whichever occurs first.
We then apply the unchanged dynamic framework at
$(T,K,h)=(7,4,1)$, using each improved static
allocation as its reference, fallback, and
provisioning ceiling.
Mean additional occupancy reductions are $3.39\%$
for QFT, $3.40\%$ for QPE, and $3.81\%$ for GHZ,
averaging $3.53\%$ across all configurations,
including unchanged returns.
Of the outputs, $434$ are improved schedules that
change during execution, five are further static
improvements, and $233$ retain the reference.
All outputs satisfy the applicable feasibility
and provisioning requirements.
These comparisons use a bounded constant search,
rather than certified static optima. The framework therefore complements the tested static
optimization by finding further feasible occupancy
reductions from the improved static allocations.

\subsection{Variability Across Network Draws}
\label{app:network-variability}

We assess network-draw variability using the benchmark
configurations in
Tables~\ref{tab:resource-summary-single}
and~\ref{tab:resource-summary-multi}.
Reductions are computed relative to each configuration's
corresponding idle-aware static reference before averaging,
including all eight draws and unchanged static returns.

Table~\ref{tab:network-variability} reports pointwise
$95\%$ percentile bootstrap intervals from $5{,}000$
resamples with random seed $20261029$.
Each resample selects eight network-draw identifiers
with replacement and includes all observations associated
with each selected identifier. This preserves the
static--dynamic pairing and the shared network draws
across circuit sizes and allocation heuristics.
Overall means weight configurations equally.

The reported intervals lie above zero for every benchmark
family and resource metric, supporting positive mean
savings across the evaluated network draws.
The intervals are conditional on the evaluated circuits,
adopted model, and operating points; operating-point
selection uses four of the same eight draws.
Pointwise intervals for the occupancy means in
Figs.~\ref{fig:cnot}--\ref{fig:multi} are included
in the accompanying figure data.

\begin{table*}[t]
\cfloatblue
\centering
\small
\setlength{\tabcolsep}{6pt}
\caption{Mean paired resource reductions (\%) with
pointwise $95\%$ network-draw bootstrap intervals in
brackets. The cohorts contain all $576$ single-qubit
and $672$ multi-qubit benchmark configurations,
including static returns.}
\label{tab:network-variability}
\begin{tabular}{@{}lrrr@{}}
\toprule
Circuit & Occupancy & Network peak & Provisioning \\
\midrule
\multicolumn{4}{l}{\emph{Single-qubit encoding}} \\
QFT & 18.84 [15.04, 22.88]
    & 15.85 [12.39, 19.60]
    & 12.30 [9.36, 15.52] \\
QPE & 19.71 [15.18, 24.56]
    & 16.77 [12.44, 21.37]
    & 13.94 [10.30, 17.93] \\
GHZ & 21.58 [18.96, 23.66]
    & 19.32 [17.22, 21.21]
    & 18.05 [15.81, 19.99] \\
\cmidrule(lr){1-4}
Overall & 20.23 [16.89, 23.58]
        & 17.56 [14.55, 20.65]
        & 15.17 [12.56, 17.90] \\
\midrule
\multicolumn{4}{l}{\emph{Multi-qubit encoding}} \\
QFT & 6.18 [4.11, 8.86]
    & 1.79 [0.71, 3.38]
    & 1.64 [0.62, 3.13] \\
QPE & 6.60 [4.70, 9.11]
    & 2.30 [1.09, 3.79]
    & 2.05 [0.95, 3.45] \\
GHZ & 4.89 [3.01, 6.53]
    & 1.98 [1.17, 2.75]
    & 1.33 [0.79, 1.80] \\
\cmidrule(lr){1-4}
Overall & 5.89 [5.02, 7.04]
        & 2.02 [1.38, 2.85]
        & 1.67 [1.02, 2.52] \\
\bottomrule
\end{tabular}
\end{table*}

\subsection{Sensitivity to the Block-Risk Model}
\label{app:risk-sensitivity}

We evaluate the multi-qubit framework under alternative
risk bounds and block-collapse thresholds using QFT,
QPE, and GHZ circuits with $10$--$70$ qubits in
increments of $10$, all four allocation heuristics,
and all eight network draws.
The operating point remains $(T,K,h)=(7,4,1)$.

For each setting, we check the static reference under
the tested risk requirements, allowing up to $64$
distance increases within capacity limits while keeping
block memberships and placements fixed.
An unsuccessful adjustment does not prove infeasibility.
Dynamic results use the corresponding certified references.

Table~\ref{tab:risk-sensitivity} averages paired occupancy
reductions, including unchanged static returns, over
configurations certified under every setting in each
panel. All attempted configurations remain included
in the reference availability counts.

\softpara{Dependence Sensitivity.}
We compare the default binomial bound with the Markov
bound and the common-mode model at
$\beta_{\mathrm{cm}}\in\{0.01,0.05\}$.
The Markov and common-mode variants also use a Markov
bound for circuit-lifetime acceptance.
Local distance selection retains the production
binomial guides; the alternative bounds are applied
during complete-schedule certification.
Physical-error parameters, transition costs,
and search settings remain fixed.

On the matched configurations, the alternative bounds
retain positive mean occupancy reductions for all three
benchmark families, ranging from $2.92\%$ to $5.67\%$.
Thus, dynamic savings remain available under the tested
dependence models and their corresponding certification
requirements.

\softpara{Collapse-Threshold Sensitivity.}
We vary the parameters of
\eqref{eq:size_aware_threshold} one at a time from
the defaults $k_{\mathrm{crit}}=25$ and $\xi=0.5$.
The tested settings are
$k_{\mathrm{crit}}\in\{10,50\}$ and
$\xi\in\{0.25,0.75,1\}$.
Mean occupancy reductions remain positive throughout
the matched comparison, ranging from $3.99\%$ to
$6.38\%$ across benchmark families and settings.

\begin{table}[t]
\cfloatblue
\centering
\small
\setlength{\tabcolsep}{3pt}
\caption{Block-risk sensitivity.
Ref.\ reports certified references out of $672$
attempted configurations per setting.
Mean occupancy reductions (\%) use matched subsets
of $329$ configurations for dependence sensitivity
and $566$ for threshold sensitivity, including
unchanged returns. Each default row uses its
panel's matched subset.
Common-mode rows specify $\beta_{\mathrm{cm}}$.}
\label{tab:risk-sensitivity}
\begin{tabular}{@{}lrrrr@{}}
\toprule
& & \multicolumn{3}{c}{Reduction (\%)} \\
\cmidrule(lr){3-5}
Setting & Ref. & QFT & QPE & GHZ \\
\midrule
\multicolumn{5}{l}{\emph{Dependence sensitivity}} \\
\midrule
Default
    & 672/672 & 6.18 & 6.44 & 12.00 \\
Markov
    & 329/672 & 2.92 & 3.20 &  5.47 \\
Common mode, $0.01$
    & 391/672 & 3.81 & 3.91 &  5.55 \\
Common mode, $0.05$
    & 391/672 & 3.70 & 3.84 &  5.67 \\
\midrule
\multicolumn{5}{l}{\emph{Collapse-threshold sensitivity}} \\
\midrule
Default
    & 672/672 & 5.48 & 5.97 & 5.33 \\
$k_{\mathrm{crit}}=10$
    & 566/672 & 4.16 & 4.78 & 3.99 \\
$k_{\mathrm{crit}}=50$
    & 672/672 & 5.92 & 6.38 & 5.45 \\
$\xi=0.25$
    & 672/672 & 5.51 & 5.94 & 4.98 \\
$\xi=0.75$
    & 672/672 & 5.62 & 6.07 & 5.45 \\
$\xi=1$
    & 672/672 & 5.92 & 6.38 & 5.45 \\
\bottomrule
\end{tabular}
\end{table}

\subsection{Sensitivity to Transition Costs}
\label{app:transition-sensitivity}

We evaluate whether occupancy savings persist under
higher transition costs by increasing the re-encoding
coefficient $\alpha_{\mathrm{renc}}$ and the re-mapping
coefficient $\alpha_{\mathrm{mig}}$ individually and
jointly, as shown in Table~\ref{tab:transition-sensitivity}.
Each setting uses the same benchmark sizes, allocation
algorithms, and eight network draws as the resource
comparisons, including static returns.
The idle-aware static references, operating points,
and all other model parameters remain unchanged.
For each perturbed setting, we rerun the dynamic
optimization with the resulting transition durations,
waiting times, error exposures, and resource costs.
Multi-qubit block memberships remain fixed.

Quadrupling both coefficients reduces mean occupancy
savings by only $0.27$ percentage points for single-qubit
encoding and $0.11$ percentage points for multi-qubit
encoding, retaining reductions of $19.96\%$ and $5.78\%$,
respectively.
All returned schedules satisfy the applicable error,
capacity, and steady-provisioning requirements,
together with the lifetime-risk checks for
multi-qubit encoding.
These results support the robustness of the mean
occupancy savings over the tested transition-cost
range within the adopted model.

\begin{table}[t]
\cfloatblue
\centering
\small
\setlength{\tabcolsep}{5pt}
\caption{Transition-cost sensitivity: mean paired
occupancy reductions relative to the unchanged
idle-aware static references. Means weight benchmark
configurations equally across sizes, algorithms,
and eight network draws, including static returns.}
\label{tab:transition-sensitivity}
\begin{tabular}{@{}ccrr@{}}
\toprule
& & \multicolumn{2}{c}{Occupancy reduction (\%)} \\
\cmidrule(lr){3-4}
$\alpha_{\mathrm{renc}}$ &
$\alpha_{\mathrm{mig}}$ &
Single-qubit & Multi-qubit \\
\midrule
1 & 1 & 20.23 & 5.89 \\
2 & 1 & 20.18 & 5.86 \\
1 & 2 & 20.15 & 5.88 \\
2 & 2 & 20.15 & 5.85 \\
4 & 4 & 19.96 & 5.78 \\
\bottomrule
\end{tabular}
\end{table}

\subsection{Overflow Usage and Finite-Capacity Evaluation}
\label{app:overflow-finite}

\softpara{Overflow Usage in the Default Experiments.}
We measure the overflow processor's share of physical-qubit
occupancy as its qubit-time divided by the total network
qubit-time. Table~\ref{tab:overflow-usage} reports the mean
of these per-configuration percentages for
Figs.~\ref{fig:cnot}--\ref{fig:multi},
including zero-usage cases and unchanged static returns.
Configurations shared across panels are counted once
within each figure.

BPF has the largest mean overflow share in each figure.
Because this share is normalized by total network
occupancy, it can increase while absolute overflow
occupancy decreases. For example, in
Fig.~\ref{fig:bench}, BPF's
mean overflow occupancy decreases from approximately
$15{,}846$ to $14{,}842$ physical qubits, while its
percentage share increases as total network occupancy
decreases more strongly.

\begin{table}[t]
\cfloatblue
\centering
\small
\setlength{\tabcolsep}{5pt}
\caption{Mean overflow-processor share of physical-qubit
occupancy (\%) in the default experiments.
Algorithm labels follow the corresponding figures.}
\label{tab:overflow-usage}
\begin{tabular}{@{}llrr@{}}
\toprule
Figure & Algorithm & Static & Dynamic \\
\midrule
\ref{fig:cnot} & BPF & 51.71 & 65.57 \\
              & DPF & 17.09 & 17.46 \\
              & BCF & 10.43 & 10.76 \\
\midrule
\ref{fig:bench} & BPF & 60.62 & 79.14 \\
               & DPF &  9.82 & 10.15 \\
               & BCF &  8.25 &  8.54 \\
\midrule
\ref{fig:multi} & BPF     & 56.21 & 58.20 \\
               & DPF     &  5.54 &  5.59 \\
               & BCF-Set &  8.59 &  8.68 \\
               & BCF     &  5.54 &  5.59 \\
\bottomrule
\end{tabular}
\end{table}

\softpara{Finite-Capacity Evaluation.}
We additionally evaluate QFT, QPE, and GHZ circuits
with $30$ and $70$ logical qubits using all eight
network draws and all applicable allocation heuristics.
Each of the $16$ processors, including the processor
designated as overflow in the default experiments,
receives capacity
$\lfloor c|\mathcal{Q}|/16\rfloor$,
where $c\in\{400,800\}$.
Capacity is checked against the resident encoded
footprint. The operating points, physical-error
parameters, and risk requirements remain fixed.

Static references are rebuilt and validated under
each capacity setting. Reference availability records
whether the construction heuristic produced a certified
allocation; an unsuccessful construction does not
establish physical infeasibility.
Table~\ref{tab:finite-capacity} distinguishes occupancy
improvements from unchanged reference returns among
the certified pairs. Mean reductions include both
outcomes.

\begin{table}[t]
\cfloatblue
\centering
\small
\setlength{\tabcolsep}{3pt}
\caption{Finite-capacity results.
Ref.\ reports certified references out of all attempted
configurations. Improved and Retained count lower-occupancy
outputs and unchanged reference returns, respectively,
among the certified pairs. Gain is the mean paired
occupancy reduction, including retained references.}
\label{tab:finite-capacity}
\begin{tabular}{@{}lrrrrr@{}}
\toprule
Encoding & $c$ & Ref. & Improved & Retained & Gain (\%) \\
\midrule
Single & 400 &  74/144 &  62 &  12 & 14.13 \\
Single & 800 & 103/144 &  80 &  23 & 19.93 \\
\midrule
Multi  & 400 & 159/192 & 105 &  54 &  5.98 \\
Multi  & 800 & 192/192 &  66 & 126 &  5.45 \\
\bottomrule
\end{tabular}
\end{table}

Occupancy savings persist at both finite-capacity
settings. All returned schedules satisfy the applicable
capacity, error, and lifetime-risk checks and preserve
or reduce occupancy relative to their corresponding
static references. At $c=800$, certified references
are obtained for every tested multi-qubit configuration.

On matched configurations at $c=400$, single-qubit
occupancy savings are $14.13\%$ with or without the
overflow exemption. Multi-qubit savings are $5.98\%$
with finite capacity on every processor, compared
with $5.89\%$ in the corresponding overflow-exempt
control. These comparisons demonstrate retained
dynamic savings under the tested finite-capacity
constraints.

\cblack

%% file: 0-main.bbl

%% file: 0-main.bbl
\begin{thebibliography}{10}
\providecommand{\url}[1]{#1}
\csname url@samestyle\endcsname
\providecommand{\newblock}{\relax}
\providecommand{\bibinfo}[2]{#2}
\providecommand{\BIBentrySTDinterwordspacing}{\spaceskip=0pt\relax}
\providecommand{\BIBentryALTinterwordstretchfactor}{4}
\providecommand{\BIBentryALTinterwordspacing}{\spaceskip=\fontdimen2\font plus
\BIBentryALTinterwordstretchfactor\fontdimen3\font minus \fontdimen4\font\relax}
\providecommand{\BIBforeignlanguage}[2]{{%
\expandafter\ifx\csname l@#1\endcsname\relax
\typeout{** WARNING: IEEEtran.bst: No hyphenation pattern has been}%
\typeout{** loaded for the language `#1'. Using the pattern for}%
\typeout{** the default language instead.}%
\else
\language=\csname l@#1\endcsname
\fi
#2}}
\providecommand{\BIBdecl}{\relax}
\BIBdecl

\bibitem{dqc-gen}
R.~G. Sundaram, H.~Gupta, and C.~R. Ramakrishnan, ``Distribution of quantum circuits over general quantum networks,'' in \emph{2022 IEEE International Conference on Quantum Computing and Engineering (QCE)}, 2022, pp. 415--425.

\bibitem{sundaram2023distributing}
R.~G. Sundaram and H.~Gupta, ``Distributing quantum circuits using teleportations,'' in \emph{2023 IEEE International Conference on Quantum Software (QSW)}, 2023, pp. 186--192.

\bibitem{g2021efficient}
R.~G. Sundaram, H.~Gupta, and C.~R. Ramakrishnan, ``Efficient distribution of quantum circuits,'' in \emph{35th International Symposium on Distributed Computing (DISC 2021)}, ser. Leibniz International Proceedings in Informatics (LIPIcs), vol. 209.\hskip 1em plus 0.5em minus 0.4em\relax Schloss Dagstuhl -- Leibniz-Zentrum f{\"u}r Informatik, 2021, pp. 41:1--41:20.

\bibitem{Andres-MartinezH:19}
P.~Andr{\'e}s-Mart{\'i}nez and C.~Heunen, ``Automated distribution of quantum circuits via hypergraph partitioning,'' \emph{Physical Review A}, vol. 100, no.~3, p. 032308, 2019.

\bibitem{Daei2020OptimizedQC}
O.~Daei, K.~Navi, and M.~Zomorodi-Moghadam, ``Optimized quantum circuit partitioning,'' \emph{International Journal of Theoretical Physics}, vol.~59, no.~12, pp. 3804--3820, 2020.

\bibitem{Caleffi}
D.~Cuomo, M.~Caleffi, K.~Krsulich, F.~Tramonto, G.~Agliardi, E.~Prati, and A.~S. Cacciapuoti, ``Optimized compiler for distributed quantum computing,'' \emph{ACM Transactions on Quantum Computing}, vol.~4, no.~2, pp. 1--29, 2023.

\bibitem{dqc-tqc}
R.~Sundaram, H.~Gupta, and C.~R. Ramakrishnan, ``{DQC-QR}: Distributing and routing quantum circuits with minimum execution time,'' \emph{ACM Transactions on Quantum Computing}, vol.~6, no.~4, pp. 1--26, 2025.

\bibitem{sundaram2025qcnc}
R.~G. Sundaram and H.~Gupta, ``Dynamic distribution of quantum circuits with minimum circuit-execution time,'' in \emph{2025 International Conference on Quantum Communications, Networking, and Computing (QCNC)}, 2025, pp. 238--246.

\bibitem{Li2016}
Y.~Li and S.~C. Benjamin, ``Hierarchical surface code for network quantum computing with modules of arbitrary size,'' \emph{Physical Review A}, vol.~94, no.~4, p. 042303, 2016.

\bibitem{Shahram25}
S.~Babaie and C.~Qiao, ``Towards distributed quantum error correction for distributed quantum computing,'' in \emph{2025 International Conference on Quantum Communications, Networking, and Computing (QCNC)}, 2025, pp. 66--73.

\bibitem{tqe-22}
M.~Ghaderibaneh, C.~Zhan, H.~Gupta, and C.~R. Ramakrishnan, ``Efficient quantum network communication using optimized entanglement swapping trees,'' \emph{IEEE Transactions on Quantum Engineering}, vol.~3, pp. 1--20, 2022.

\bibitem{ghaderibaneh2023generation}
M.~Ghaderibaneh, H.~Gupta, and C.~R. Ramakrishnan, ``Generation and distribution of {GHZ} states in quantum networks,'' in \emph{2023 IEEE International Conference on Quantum Computing and Engineering (QCE)}, 2023, pp. 1120--1131.

\bibitem{fan2025optimized}
X.~Fan, C.~Zhan, H.~Gupta, and C.~R. Ramakrishnan, ``Optimized distribution of entanglement graph states in quantum networks,'' \emph{IEEE Transactions on Quantum Engineering}, vol.~6, pp. 1--17, 2025.

\bibitem{eadqc_icdcs}
R.~G. Sundaram and H.~Gupta, ``Minimizing qubit overhead in error-aware distributed quantum computing,'' in \emph{2026 IEEE 46th International Conference on Distributed Computing Systems (ICDCS)}, 2026, pp. 1136--1146.

\bibitem{Nikahd_2021}
E.~Nikahd, N.~Mohammadzadeh, M.~Sedighi, and M.~S. Zamani, ``Automated window-based partitioning of quantum circuits,'' \emph{Physica Scripta}, vol.~96, no.~3, p. 035102, 2021.

\bibitem{MaoProbability}
Y.~Mao, Y.~Liu, and Y.~Yang, ``Probability-aware qubit-to-processor mapping in distributed quantum computing,'' in \emph{Proceedings of the 1st Workshop on Quantum Networks and Distributed Quantum Computing}, 2023, pp. 51--56.

\bibitem{Ferrari-etal-2021}
D.~Ferrari, A.~S. Cacciapuoti, M.~Amoretti, and M.~Caleffi, ``Compiler design for distributed quantum computing,'' \emph{IEEE Transactions on Quantum Engineering}, vol.~2, pp. 1--20, 2021.

\bibitem{gap1}
M.~Yagiura, T.~Ibaraki, and F.~Glover, ``An ejection chain approach for the generalized assignment problem,'' \emph{INFORMS Journal on Computing}, vol.~16, no.~2, pp. 133--151, 2004.

\bibitem{gap2}
G.~T. Ross and R.~M. Soland, ``A branch and bound algorithm for the generalized assignment problem,'' \emph{Mathematical Programming}, vol.~8, no.~1, pp. 91--103, 1975.

\bibitem{Siraichi}
M.~Y. Siraichi, V.~F. dos Santos, C.~Collange, and F.~M.~Q. Pereira, ``Qubit allocation as a combination of subgraph isomorphism and token swapping,'' \emph{Proceedings of the ACM on Programming Languages}, vol.~3, no. OOPSLA, pp. 1--29, 2019.

\bibitem{Cowtan2019}
A.~Cowtan, S.~Dilkes, R.~Duncan, A.~Krajenbrink, W.~Simmons, and S.~Sivarajah, ``On the qubit routing problem,'' in \emph{14th Conference on the Theory of Quantum Computation, Communication and Cryptography (TQC 2019)}, ser. Leibniz International Proceedings in Informatics (LIPIcs), vol. 135.\hskip 1em plus 0.5em minus 0.4em\relax Schloss Dagstuhl -- Leibniz-Zentrum f{\"u}r Informatik, 2019, pp. 5:1--5:32.

\bibitem{xiang2025adaptdqc}
D.~Xiang, L.~Lu, S.~Tan, X.~Jia, Z.~Zhou, G.~Sun, M.~Chen, and J.~Yin, ``{AdaptDQC}: Adaptive distributed quantum computing with quantitative performance analysis,'' \emph{IEEE Transactions on Computers}, vol.~74, no.~10, pp. 3277--3290, 2025.

\bibitem{molavi2025dascot}
A.~Molavi, A.~Xu, S.~Tannu, and A.~Albarghouthi, ``Dependency-aware compilation for surface code quantum architectures,'' \emph{Proceedings of the ACM on Programming Languages}, vol.~9, no. OOPSLA1, pp. 57--84, 2025.

\bibitem{sharma2026spacetime}
S.~Sharma and P.~Murali, ``Space-time optimisations for early fault-tolerant quantum computation,'' in \emph{2026 IEEE/ACM International Symposium on Code Generation and Optimization (CGO)}, 2026, pp. 281--294.

\bibitem{Kellerer2004SubsetSum}
H.~Kellerer, U.~Pferschy, and D.~Pisinger, ``The subset sum problem,'' in \emph{Knapsack Problems}.\hskip 1em plus 0.5em minus 0.4em\relax Berlin, Heidelberg: Springer, 2004, pp. 73--115.

\bibitem{PhysRevLett.104.050503}
\BIBentryALTinterwordspacing
S.~Bravyi, D.~Poulin, and B.~Terhal, ``Tradeoffs for reliable quantum information storage in 2d systems,'' \emph{Phys. Rev. Lett.}, vol. 104, p. 050503, Feb 2010. [Online]. Available: \url{https://link.aps.org/doi/10.1103/PhysRevLett.104.050503}
\BIBentrySTDinterwordspacing

\bibitem{Litinski2019gameofsurfacecodes}
D.~Litinski, ``A game of surface codes: Large-scale quantum computing with lattice surgery,'' \emph{Quantum}, vol.~3, p. 128, 2019.

\bibitem{leblond2023tiscc}
T.~LeBlond, J.~G. Lietz, C.~M. Seck, and R.~S. Bennink, ``{TISCC}: A surface code compiler and resource estimator for trapped-ion processors,'' in \emph{Proceedings of the SC '23 Workshops of the International Conference on High Performance Computing, Network, Storage, and Analysis}, 2023, pp. 1426--1435.

\bibitem{Quetschlich_2023}
N.~Quetschlich, L.~Burgholzer, and R.~Wille, ``{MQT} bench: Benchmarking software and design automation tools for quantum computing,'' \emph{Quantum}, vol.~7, p. 1062, 2023.

\bibitem{Waxman}
B.~Waxman, ``Routing of multipoint connections,'' \emph{IEEE Journal on Selected Areas in Communications}, vol.~6, no.~9, pp. 1617--1622, 1988.

\bibitem{shapley1953value}
L.~S. Shapley, ``A value for n-person games,'' in \emph{Contributions to the Theory of Games, Volume II}, H.~W. Kuhn and A.~W. Tucker, Eds.\hskip 1em plus 0.5em minus 0.4em\relax Princeton University Press, 1953, pp. 307--318.

\bibitem{GareyJohnson1979}
M.~R. Garey and D.~S. Johnson, \emph{Computers and Intractability: A Guide to the Theory of {NP}-Completeness}.\hskip 1em plus 0.5em minus 0.4em\relax W. H. Freeman, 1979.

\end{thebibliography}
